\documentclass[11pt,letterpaper]{article}
\usepackage[margin=1in]{geometry}

\usepackage[T1]{fontenc}
\usepackage{newtxtext}
\usepackage{mathtools,amsthm}
\usepackage{newtxmath}
\usepackage{comment}
\usepackage{booktabs,graphicx,enumitem,needspace}
\usepackage[dvipsnames]{xcolor}
\usepackage{tikz}
\usetikzlibrary{arrows.meta,decorations.pathreplacing}
\usepackage[backend=biber,style=alphabetic,sorting=none,maxbibnames=99,maxalphanames=4,minalphanames=3]{biblatex}
\AtBeginBibliography{\emergencystretch=3em}
\usepackage{hyperref}
\definecolor{LinkBlue}{HTML}{294D73}
\hypersetup{
    colorlinks=true,
    linkcolor=LinkBlue,
    filecolor=LinkBlue,
    citecolor=LinkBlue,
    urlcolor=LinkBlue
}
\theoremstyle{plain}
\newtheorem{theorem}{Theorem}
\newtheorem{lemma}[theorem]{Lemma}
\newtheorem{proposition}[theorem]{Proposition}
\newtheorem{corollary}[theorem]{Corollary}

\theoremstyle{definition}

\numberwithin{equation}{section}

\newcommand{\comments}[1]{}
\DeclareMathOperator{\Tr}{Tr}
\DeclareMathOperator{\rk}{rank}
\DeclareMathOperator{\supp}{supp}
\DeclareMathOperator{\im}{im}
\DeclareMathOperator{\ad}{ad}
\newcommand{\ket}[1]{\lvert#1\rangle}
\newcommand{\bra}[1]{\langle#1\rvert}
\newcommand{\ketbra}[2]{\ket{#1}\bra{#2}}
\setlist{leftmargin=1.8em,itemsep=4pt,topsep=5pt}
\allowdisplaybreaks[1]

\definecolor{ForestGreen}{rgb}{0.13,0.55,0.13}

\title{High-order unitary designs with optimal gate count and depth}
\author{%
  Zimu Li\textsuperscript{1},
  Zhengyi Han\textsuperscript{1},
  Hexuan Li\textsuperscript{1},
  Yiming Li\textsuperscript{1}, and
  Zi-Wen Liu\textsuperscript{1}\\[6pt]
  {\textsuperscript{1}\,Yau Mathematical Sciences Center, Tsinghua University}%
}
\date{}
\begin{document}
\maketitle

\begin{abstract}
We prove that ancilla-free circuits of continuous one- and two-qudit gates on $n$ qudits form multiplicative-error approximate unitary $t$-designs with simultaneously optimal gate count and circuit depth for all $t=n^{\Omega(1)}$. In particular, our construction achieves $\Theta(nt/\log n)$ gates and $\Theta(t/\log n)$ depth at polynomial orders, and $\Theta(t)$ gates and $\Theta(t/n)$ depth at exponential orders before complexity saturation. Under independent Haar-random local gates, high moments can be dominated by rare weakly entangling unitaries; our circuits instead couple multi-qudit blocks through correlated distributions that exclude them. Rather than relying on a single uniform spectral gap, we use quadratic Casimir operators on subsystems to obtain faster decay on irreducible representations with larger Casimir eigenvalues, overcoming the exponential dimension of the $t$-th moment space. Our results have strong implications for quantum circuit complexity and the fundamental cost of quantum circuit compilation.
\end{abstract}

{\small\tableofcontents}
\clearpage

\section{Introduction}\label{sec:intro}

Quantum circuits on an $n$-qudit system generate global unitary evolutions from sequences of local gates, serving as a central framework for studying both quantum computation and quantum many-body dynamics. \emph{Random quantum circuits} provide an analytically tractable setting for studying how global quantum randomness emerges from local unitary dynamics.
They are widely used to model information scrambling, operator spreading, entanglement growth, thermalization, and quantum chaos~\cite{HaydenPreskill2007,SekinoSusskind2008,Nahum2017entanglement,Nahum2018operator,vonKeyserlingk2018operator,Khemani2018operator,Chan2018solution,BrownSusskind2018,Fisher2023random,You_2018,Kuo2020,Huang22,Liu2024Mpemba,chang2024deep}, and they underlie quantum information protocols such as decoupling~\cite{Hayden2004randomizing,Hayden2008decoupling,Dupuis2014one}, randomized benchmarking and shadow tomography~\cite{Emerson2005scalable,Dankert2009exact,Magesan2011scalable,Huang2020predicting,Elben2023randomized}, quantum error correction~\cite{BrownFawzi2013short,Gullans2021quantum,Zhou2021newperspectives,kong2022near,liu2021approximate,SUd-k-Design2023Application}, and random circuit sampling~\cite{Boixo2018characterizing,Arute2019quantum,Bouland2019complexity}. While implementing a Haar-random unitary on $n$ qudits of local dimension $d$ requires $\Theta(d^{2n})$ gates and $\Theta(d^{2n}/n)$ depth~\cite{knill1995approximationquantumcircuits,Bullock2005qudit}, much smaller random circuits can already form \emph{(approximate) unitary $t$-designs}, i.e., distributions on $\mathrm U(d^n)$ that (approximately) reproduce the Haar moments up to order $t$~\cite{Emerson2003pseudo,Dankert2009exact,Gross2007evenly,HarrowLow2009,BHH16cmp}.
Much existing work has focused on small moments, which govern low-order diagnostics such as four-point out-of-time-ordered correlators and subsystem purities~\cite{Hosur2016chaos,RobertsYoshida2017,harrow2021separation,SUd-k-Design2023Application,Huang2019OTOC}.
More generally, a joint test on $k$ copies of the same random unitary can probe moments up to order $k$.
High-order unitary designs thus control indistinguishability from Haar randomness as the number of copies grows and play a central role in studying higher-order R\'enyi entanglement, multipoint fluctuations, and post-scrambling complexity growth~\cite{BrownViola2010,BHH16cmp,RobertsYoshida2017,Cotler2017chaos,PhysRevLett.120.130502,Liu_2018,Brandao2021complexity,Haferkamp2022linear,Haferkamp2024linear,Li2026,Huang20}.

A central question is how efficiently circuits of local gates can generate $\epsilon$-approximate unitary $t$-designs as $t$ grows. Early work showed that random circuits form low-order designs~\cite{Oliveira2007generic,Znidaric2008,HarrowLow2009,BrownViola2010}, and Brand\~ao, Harrow, and Horodecki proved that local random circuits generate approximate $t$-designs of polynomial order in polynomial size~\cite{BHH16cmp,BHH16prl}. Subsequent work established sharper spectral gap bounds for moment operators~\cite{HunterJones2019unitary,harrow2021separation,HaferkampHunterJones2021,Haferkamp2022,HarrowMehraban2023,SUd-k-Design2023,Haah2024Pauli,Haferkamp2024linear,LZL2411,KLL2411,BaerHaah2026,LiuHelsen2026}. 
For constant $t$, gluing designs on small overlapping subsystems achieves the optimal $\Theta(n)$ gate count and $\Theta(\log\log n)$ depth~\cite{Schuster2024lowDepth,Cui2025depth,DuChengMa2026}. At polynomial and exponential orders, however, the best known gate count and depth both still carry a growing overhead over the universal lower bounds.

This overhead stems from two main obstacles. First, conventional spectral gap and random walk analyses~\cite{Znidaric2008,HarrowLow2009,BrownViola2010,BHH16cmp,harrow2021separation,HaferkampHunterJones2021,HarrowMehraban2023,Haferkamp2024linear,LZL2411,KLL2411,BaerHaah2026,LiuHelsen2026} bound convergence using a single uniform spectral gap governed by the slowest-mixing nontrivial representation. Applying this worst-case decay rate to all nontrivial representations requires extra gates and depth to compensate for the exponentially large dimension of the $t$-th moment space. Second, standard random circuits draw each local gate independently from the Haar measure, which assigns positive probability to weakly entangling gates near the identity or other product unitaries. It is shown even for low orders that favoring strongly entangling gates can accelerate convergence to unitary designs~\cite{Suzuki2026more,KLL2411,LiangZhu2026matching,LiangZhu2026iSWAP}.  At high orders, this effect can be more pronounced, as rare circuit realizations that generate little entanglement across a cut can dominate certain moments.

In this paper, we overcome both obstacles and simultaneously achieve optimal gate count and circuit depth for approximate unitary $t$-designs. For any local dimension $d\ge 2$, constant $\gamma>0$, and multiplicative error $\epsilon\in(0,1)$, these optimal scalings hold uniformly for all integers $t\ge\lceil n^\gamma\rceil$. To establish this, we introduce \emph{clustered star circuits}, in which a central multi-qudit block interacts sequentially with partner blocks. We correlate the gates within each interaction to suppress rare realizations in which operators spread poorly across blocks. Using subsystem quadratic Casimir operators, we prove stronger contraction bounds for irreducible representations of higher degree, compensating for the exponentially large dimension of the $t$-th moment space. Our construction achieves $\Theta(nt/\log n)$ gates and $\Theta(t/\log n)$ depth at polynomial orders $t=\lfloor n^c\rfloor$ ($c>0$), and $\Theta(t)$ gates and $\Theta(t/n)$ depth at exponential orders $t=\lfloor d^{\alpha n}\rfloor$ ($0<\alpha<2$), before saturating for $\alpha>2$.

We further show two implications of the linear gate count at exponential orders.  First, it yields tight bounds on approximate circuit complexity~\cite{BrownSusskind2018,Haferkamp2024linear,Li2026}, showing that typical circuits from our ensemble are asymptotically incompressible even at constant accuracy ($\Theta(t)$ gates and $\Theta(t/n)$ depth). Second, we establish a trade-off between gate count and qubit count in adaptive circuit compilation~\cite{compilation}. For $G=\lfloor 2^{\alpha n}\rfloor$ ($0<\alpha<2$), compiling arbitrary $n$-qubit circuits of $G$ continuous gates to constant accuracy using $L$ discrete gates on $Q$ qubits requires $L\log Q=\Omega(G\log G)$. Thus, constant gate overhead $L=O(G)$ requires exponentially many ancilla qubits.

The remainder of the paper is organized as follows. Section~\ref{sec:main-result} presents our main results and  key applications, along with a detailed comparison with prior work. Section~\ref{sec:overview} introduces the clustered star circuit architecture, outlines the proof strategy, and reviews the mathematical preliminaries. Section~\ref{sec:exact-synthesis} gives an exact decomposition of the two-block unitaries in our construction into 1-qudit and 2-qudit gates. Section~\ref{sec:endpoint} establishes a scalar inverse-moment estimate for two-block interactions, from which Section~\ref{sec:transport} derives the subsystem Casimir operator inequality. In Section~\ref{sec:construction}, we complete the proof of Theorem~\ref{thm:main} and derive Corollaries~\ref{cor:incompressibility} and~\ref{cor:tradeoff}. Finally, Section~\ref{section:discussion} discusses open questions and directions for future work.

\section{Main results and comparisons}\label{sec:main-result}

Here, we establish the asymptotically optimal total gate count and circuit depth of high-order approximate unitary design generation. For a system of qudits with any given local dimension, we give an explicit circuit construction that attains both optima throughout this range using only 1-qudit and 2-qudit gates.

We consider a system of $n$ qudits with local Hilbert space $\mathbb C^d$, where $d\ge2$ is a fixed integer. The full Hilbert space dimension is $N=d^n$. For an integer $t\ge1$ and a probability measure $\mu$ on $\mathrm U(N)$, define
\begin{align}
	&\mathcal M_{\mu,t}(X)=\int U^{\otimes t}XU^{*\otimes t}\,d\mu(U),
	\quad E_t(X)=\int U^{\otimes t}XU^{*\otimes t}\,dU,
	\label{eq:moment-definition}
\end{align}
where $X\in\mathrm{End}((\mathbb C^N)^{\otimes t})$ and $dU$ is the Haar measure. We call $\mu$ an \emph{$\epsilon$-approximate unitary $t$-design} if its moment (super-)operator satisfies the multiplicative comparison in completely positive (CP) order~\cite{BHH16cmp,GaoRouze2022,Haferkamp2024linear,LiuHelsen2026}:
\begin{align}
	&(1-\epsilon)E_t\le_{\mathrm{CP}}\mathcal M_{\mu,t}
	\le_{\mathrm{CP}}(1+\epsilon)E_t,
	\quad 0<\epsilon<1.
	\label{eq:design-criterion}
\end{align}
Here $\Phi\le_{\mathrm{CP}}\Psi$ means that $\Psi-\Phi$ is completely positive, and~\eqref{eq:design-criterion} is called approximation with multiplicative (or relative) error $\epsilon$ in CP order. The comparison therefore holds for all positive semidefinite inputs after tensoring every map with the identity on any untouched reference system.

Our circuit model (see Section~\ref{sec:circuit-model}) acts unitarily on the original $n$ qudits throughout, without ancillary qudits, measurements, or postselection. We count the total number of gates, and circuit depth is the number of layers of gates with disjoint supports. Let $G_{d}(n,t,\epsilon)$ and $\Delta_{d}(n,t,\epsilon)$ be the \emph{minimum worst-case total gate count and depth}, respectively, among circuit ensembles satisfying~\eqref{eq:design-criterion}. Write
\begin{align}
	&H_{d}(n,t)=\log\binom{d^{2n}+t-1}{t}.
	\label{eq:entropy-definition}
\end{align}

\begin{theorem}\label{thm:main}
	Let $d\ge2$ be the local dimension, and let $\gamma>0$ and $\epsilon\in(0,1)$ be constants. Uniformly over all integers $t\ge\lceil n^\gamma\rceil$,
	\begin{equation}
		G_{d}(n,t,\epsilon)=\Theta_{d,\gamma,\epsilon}\!\left(\frac{H_{d}(n,t)}{\log[2n(t+1)]}\right),\quad
		\Delta_{d}(n,t,\epsilon)=\Theta_{d,\gamma,\epsilon}\!\left(\frac{H_{d}(n,t)}{n\log[2n(t+1)]}\right).
		\label{eq:main-optimal}
	\end{equation}
	Moreover, an explicit circuit ensemble using only 1-qudit and 2-qudit gates satisfies~\eqref{eq:design-criterion} and attains both optima simultaneously, from polynomial orders through exponentially high orders and beyond.
\end{theorem}

In Theorem~\ref{thm:main} the error $0<\epsilon<1$ is kept fixed as $n$ grows. When $\epsilon\in(0,1)$ also varies independently of $n$ and $t$, Eqs.~\eqref{eq:main-upper} and~\eqref{eq:poly-main-upper} state the explicit $\epsilon$ dependence directly. For instance, at exponential orders $t=\lfloor d^{\alpha n}\rfloor$ with $0<\alpha<2$, our ensemble uses $O_{d,\alpha}(t+nt^{5/16}\log(2/\epsilon))$ gates and $O_{d,\alpha}(t/n+t^{5/16}\log(2/\epsilon))$ depth. On the other hand, any gate on a larger constant number of qudits decomposes into a constant number of 1-qudit and 2-qudit gates, so replacing disjoint constant-locality gates in parallel changes the gate count and depth by at most constant factors and preserves the optimal scalings in~\eqref{eq:main-optimal}.

The following regimes illustrate the resource savings and the range of Theorem~\ref{thm:main}. For polynomial orders $t=\lfloor n^c\rfloor$ with any constant $c>0$,~\eqref{eq:main-optimal} gives $\Theta_{d,c,\epsilon}(nt/\log n)$ gates and $\Theta_{d,c,\epsilon}(t/\log n)$ depth. For exponential orders $t=\lfloor d^{\alpha n}\rfloor$, with $0<\alpha<2$, the scalings in~\eqref{eq:main-optimal} simplify to
\begin{equation}
	G_{d}(n,t,\epsilon)=\Theta_{d,\alpha,\epsilon}(t),
	\qquad \Delta_{d}(n,t,\epsilon)=\Theta_{d,\alpha,\epsilon}(t/n).
	\label{eq:exponential-optimal}
\end{equation}
Thus the necessary linear dependence on the design order is attained without any extra factor growing with $n$, improving upon both the $O(n^2t)$ uniform spectral gap bounds~\cite{BaerHaah2026,LiuHelsen2026} and the $\Theta(nt)$ gate count and $\Theta(t)$ depth of unstructured qubit random circuits~\cite{Li2026unstructured}. For any $t\ge N^4=d^{4n}$, the optima in~\eqref{eq:main-optimal} stabilize at $\Theta_{d,\epsilon}(N^2)$ gates and $\Theta_{d,\epsilon}(N^2/n)$ depth, which our circuit ensemble defined in Section~\ref{sec:circuit-model} achieves directly across this range.

\subsection{Implications}\label{sec:implications}

Our main result has direct implications for quantum circuit complexity and gate synthesis. The first concerns \emph{circuit incompressibility}. Motivated by black-hole dynamics and quantum chaos, the Brown--Susskind conjecture posits that the circuit complexity of generic quantum evolutions grows linearly with the number of applied gates for exponentially long times~\cite{BrownSusskind2018}. In the circuit model, this property is formulated as circuit incompressibility~\cite{BHH16prl,Brandao2021complexity,Haferkamp2022linear,Haferkamp2024linear,Li2026}: a typical circuit of $G$ continuous 1-qudit and 2-qudit gates cannot be approximated by any circuit of asymptotically smaller gate count or depth. Here approximation of a unitary $U$, acting as the channel $\mathcal U(X)=UXU^*$, by a quantum channel $\Phi$ is measured by the additive error $\tfrac12\|\Phi-\mathcal U\|_\diamond\le\varepsilon$ in the diamond norm, also called the diamond distance~\cite{watrous_2018,Haferkamp2024linear}. For an $n$-qudit unitary $U\in\mathrm U(d^n)$ and a given accuracy $\varepsilon\in(0,1)$, let $C_\varepsilon(U)$ and $\Delta_\varepsilon(U)$ denote the minimum gate count and depth among circuits of continuous 1-qudit and 2-qudit gates without ancillas that approximate $U$ within additive error $\varepsilon$.

\begin{corollary}\label{cor:incompressibility}
	Let $d\ge2$, $0<\alpha<2$, $0<\varepsilon<1$, and $G=\lfloor d^{\alpha n}\rfloor$. For the circuit ensemble $\mu$ of Theorem~\ref{thm:main} using at most $G$ continuous 1-qudit and 2-qudit gates and depth $O_{d,\alpha}(G/n)$, a sampled unitary $U\sim\mu$ is incompressible in both gate count and depth, satisfying
	\begin{equation}
		C_\varepsilon(U)=\Theta_{d,\alpha,\varepsilon}(G),
		\qquad
		\Delta_\varepsilon(U)=\Theta_{d,\alpha,\varepsilon}(G/n)
		\label{eq:incompressibility}
	\end{equation}
	with probability at least $1-d^{-\Omega_{d,\alpha,\varepsilon}(nG)}$.
\end{corollary}

Previously, design-based analyses established either sublinear growth~\cite{Brandao2021complexity,Haferkamp2022} or linear growth up to $\mathrm{poly}(n)$ losses~\cite{Haferkamp2024linear,BaerHaah2026,DuChengMa2026,LiuHelsen2026,Li2026unstructured}, while the direct geometric bound of Ref.~\cite{Li2026} still incurs a $\log G$ loss, which is $\Theta(n)$ at $G=\lfloor d^{\alpha n}\rfloor$. Corollary~\ref{cor:incompressibility} removes both losses and attains tight linear scaling in gate count and depth.

For the second implication, in quantum computation, we need to implement gates from a discrete universal set such as $\mathcal G=\{H,T,\mathrm{CNOT}\}$, so a target unitary prepared by $G$ continuous 1-qubit and 2-qubit gates is expected to be compiled into $\mathcal G$ within a given additive error $\varepsilon\in(0,1)$. We specialize here to qubits, $d=2$, where the matching discrete synthesis bounds~\cite{RossSelinger2016,compilation} are established. Decomposing each 2-qubit gate into $\mathrm{CNOT}$ gates and single-qubit Pauli rotations reduces this compilation to approximating $O(G)$ single-qubit rotations. Standard ancilla-free synthesis~\cite{RossSelinger2016} approximates each rotation separately on the $n$ system qubits and requires $L=O(G\log(G/\varepsilon))$ discrete gates, incurring a multiplicative $O(\log G)$ overhead even at constant error $\varepsilon$. Recently, Ref.~\cite{compilation} showed that adaptive $\mathcal G$-circuits, which act on the $n$ input qubits and $Q-n$ ancilla qubits initialized in $\ket 0$ through at most $L$ gates from $\mathcal G$ interleaved with computational-basis measurements, resets, and classical feedback, eliminate the $\log G$ factor and achieve $L=O(G)$ gates using $Q=G^{\Theta(1)}$ total qubits. Let $\mathcal C_{n,G}$ be the set of $n$-qubit unitaries implemented by at most $G$ continuous 1-qubit and 2-qubit gates without ancillas. For exponential circuit sizes $G=\lfloor 2^{\alpha n}\rfloor$, Theorem~\ref{thm:main} implies that this ancilla overhead is necessary, demonstrating an exponential separation in qubit count between ancilla-free compilation ($L=O(G\log G)$ on $n$ qubits) and constant-overhead compilation ($L=\Theta(G)$ on $Q=2^{\Theta(n)}$ qubits including ancillas).

\begin{corollary}\label{cor:tradeoff}
	Let $0<\alpha<2$, $0<\varepsilon<1$, and $G=\lfloor 2^{\alpha n}\rfloor$. If every $U\in\mathcal C_{n,G}$ can be approximated within additive error $\varepsilon$ by an $L$-gate adaptive $\mathcal G$-circuit on $Q$ qubits with $n\le Q\le G$, then
	\begin{equation}
		L\log Q\ge\Omega_{\alpha,\varepsilon}(nG)=\Omega_{\alpha,\varepsilon}(G\log G).
		\label{eq:lower}
	\end{equation}
	In particular, combined with Ref.~\cite{compilation}, achieving constant gate overhead $L=O(G)$ requires $Q=2^{\Theta_{\alpha,\varepsilon}(n)}=G^{\Theta_{\alpha,\varepsilon}(1)}$ qubits.
\end{corollary}

The optimal linear gate scaling $G_2(n,t,\epsilon)=\Theta_{\alpha,\epsilon}(t)$ in~\eqref{eq:exponential-optimal} is essential here: for a $t$-design of size $G$, setting $L=O(G)$ in $L\log Q\ge\Omega(nt)$ gives $\log Q\ge\Omega(nt/G)$, which yields $Q\ge 2^{\Omega(n)}$ when $t=\Theta(G)$, whereas prior $G=O(nt)$ and $O(n^2t)$ bounds~\cite{BaerHaah2026,LiuHelsen2026,Li2026unstructured} can only give at most a constant bound $\log Q\ge\Omega(1)$. We prove Corollaries~\ref{cor:incompressibility} and~\ref{cor:tradeoff} in Section~\ref{sec:implications-proofs}.

\subsection{Comparison with prior work}

At constant order $t\ge2$ and fixed multiplicative error $0<\epsilon<1$, designs already admit optimal $\Theta(n)$ gate count and $\Theta(\log\log n)$ depth~\cite{DuChengMa2026,Schuster2024lowDepth}. For growing orders, local random circuits first established polynomial gate bounds for approximate unitary designs on qudits~\cite{BHH16prl,BHH16cmp}. All-order spectral gap estimates now give $O(n^2t+n\log(1/\epsilon))$ gates and $O(nt+\log(1/\epsilon))$ depth with multiplicative error $\epsilon$ in CP order~\cite{BaerHaah2026}. For qubits with $d=2$, glued and 1-dimensional constructions reduce the cost to $\widetilde O(nt)$ gates and $\widetilde O(t)$ depth~\cite{DuChengMa2026,LiuHelsen2026,Liu2026nonClifford}, and unstructured random circuits achieve $\Theta(nt)$ gates and $\Theta(t)$ depth up to exponential orders~\cite{Li2026unstructured}. Theorem~\ref{thm:main} removes the remaining $\log n$ factor at polynomial orders and the factor of $n$ at exponential and higher orders, simultaneously attaining the optimal gate count and depth in~\eqref{eq:main-optimal} and~\eqref{eq:exponential-optimal} for every $d\ge2$.

Conventional analyses of random quantum circuits reduce design convergence to Markov chains on Pauli or operator spaces, representation theory of the compact group, and spectral gap bounds for local random walks~\cite{Znidaric2008,HarrowLow2009,BrownViola2010,BHH16cmp,harrow2021separation,HaferkampHunterJones2021,HarrowMehraban2023,Haferkamp2024linear,LZL2411,KLL2411,BaerHaah2026,LiuHelsen2026}. Much like Aldous's spectral gap conjecture for classical interchange processes~\cite{CaputoLiggettRichthammer2010} and its unitary analogues~\cite{Haferkamp2024linear,BaerHaah2026}, this paradigm focuses on establishing a uniform, order-independent spectral gap governed by the lowest nontrivial irreducible representation (irrep) level. Since every nontrivial irrep is then bounded by this single worst-case rate, controlling the exponentially large total dimension of the $t$-th mixed tensor product representation in CP order inevitably incurs extra polynomial factors in $n$, even when local designs are combined across overlapping patches via low-depth gluing~\cite{Schuster2024lowDepth,DuChengMa2026}. For unstructured circuits of independent Haar 2-qubit gates, local 2-qubit Haar projector estimates remove one factor of $n$, while such circuits still require $\Omega(nt)$ gates~\cite{Li2026unstructured}. To overcome this bottleneck and achieve the optimal gate count and depth simultaneously, we propose \emph{clustered star circuits} in Section~\ref{sec:circuit-model} and develop a high-moment analytical method in Sections~\ref{sec:endpoint}--\ref{sec:construction}. This method transfers scalar inverse-moment anti-concentration between coupled multi-qudit blocks to inverse-power decay of the subsystem quadratic Casimir operators of the $t$-th mixed tensor product representation. Rather than relying on a uniform spectral gap from the lowest nontrivial level, propagating this Casimir decay across the circuit controls all higher irrep levels individually, contracting each irrep at a rate that strengthens with its intrinsic degree and removing the extra polynomial factors in $n$. Since coupling blocks of $\Theta(\log t)$ qudits requires up to $\mathrm{poly}(t)$ gates, this Casimir decay randomizes the full $n$-qudit circuit directly across $\Theta(n)$-qudit blocks at exponentially high orders ($\log t=\Omega(n)$), whereas at lower orders ($\log t\ll n$) it randomizes parallel $\Theta(\log t)$-qudit clustered star subcircuits that glue together~\cite{Schuster2024lowDepth,DuChengMa2026} across all $n$ qudits. Finally, in Section~\ref{sec:exact-synthesis}, we compile the multi-qudit substructures of our circuit model into 1-qudit and 2-qudit gates via parallel diagonal and unitary synthesis~\cite{Bullock2005qudit,Sun2023depth,Yuan2024connectivity,Yang2025qudit,Xu2026diagonal} for any $d\ge2$.

\section{Overview and preliminaries}\label{sec:overview}

\subsection{Clustered star circuits}\label{sec:circuit-model}
\begin{figure}[ht]
	\centering
	\begin{tikzpicture}[x=1cm,y=1cm,>=Stealth,font=\small]
		\tikzset{active/.style={draw=blue!65!black,fill=blue!7,rounded corners=1pt,minimum width=.65cm,minimum height=.4cm},link/.style={blue!65!black,densely dashed,line width=.8pt}}
		\draw[->] (1,0.75)--(9.5,0.75) node[right]{time};
		\foreach \xx/\yy in {2/-1.05,4/-2.55,6/-3.85,8/-4.5}{\draw[link] (\xx,0)--(\xx,\yy);}
		\foreach \yy in {0,-1.05,-2.55,-3.5,-4.15,-4.8}{\draw[black,line width=.8pt] (.9,\yy)--(9.4,\yy);}
		\node[anchor=east] at (.75,0){$B_0$: $m$};
		\node[anchor=east] at (.75,-1.05){$B_1$: $m$};
		\node at (.35,-1.8){$\vdots$};\node at (3,-1.8){$\cdots$};
		\node[anchor=east] at (.75,-2.55){$B_{b-1}$: $m$};
		\node[anchor=east] at (.75,-3.5){$O$: $r$};
		\node[anchor=east] at (.75,-4.15){$P$: $m-r$};
		\node[anchor=east] at (.75,-4.8){$R_0$: $r$};
		\draw[decorate,decoration={brace,amplitude=4pt}] (-1.1,-4.35)--(-1.1,-3.3) node[midway,left=5pt]{$B_{b}$};
		\foreach \xx in {2,4,6,8}{\node[active] at (\xx,0){$W$};}
		\node[active] at (2,-1.05){$W$};\node[active] at (4,-2.55){$W$};
		\draw[draw=blue!65!black,fill=blue!7,rounded corners=1pt] (5.67,-4.38) rectangle (6.33,-3.27);\node at (6,-3.825){$W$};
		\draw[draw=blue!65!black,fill=blue!7,rounded corners=1pt] (7.67,-5.03) rectangle (8.33,-3.92);\node at (8,-4.475){$W$};
	\end{tikzpicture}
	\caption{One round of a clustered star circuit, with a nonzero remainder. Each horizontal line represents the indicated subset of qudits. The central block interacts with each partner and finally with $PR_0$. The same round is repeated across several independent rounds with fresh samples.}
	\label{fig:clustered-star}
\end{figure}
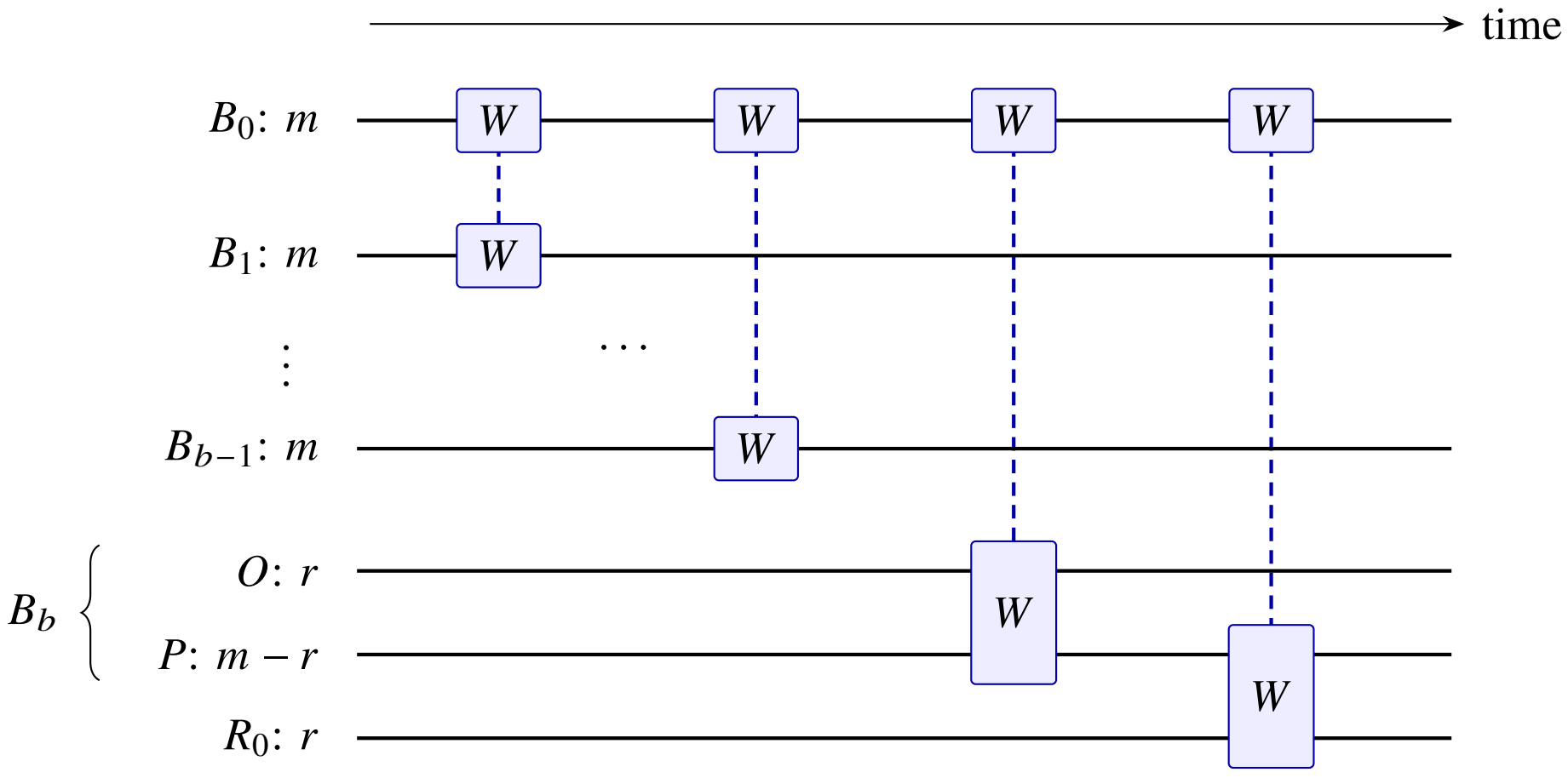

We now propose the \emph{clustered star circuit} architecture underlying our construction. Given a block width $m\ge1$ with $2m\le n$, write $n=(b+1)m+r$ with $b\ge1$, $0\le r<m$, and block dimension $q=d^m$. We partition the $n$ qudits into a central block $B_0$ of width $m$, partner blocks $B_1,\ldots,B_{b}$ each of width $m$, and a remainder $R_0$ of width $r$. Viewing the blocks as the vertices of a star graph centered at $B_0$ in one round of our circuit model, we couple $B_0$ successively to the partner blocks $B_1,\ldots,B_{b}$. If there are remaining qudits, i.e., $r>0$, we split the last partner as $B_{b}=OP$ with $|O|=r$ and $|P|=m-r$, and after coupling $B_0$ to $B_{b}=OP$, the round performs one final interaction between $B_0$ and the combined $m$-qudit block $PR_0$, as illustrated in Figure~\ref{fig:clustered-star}.

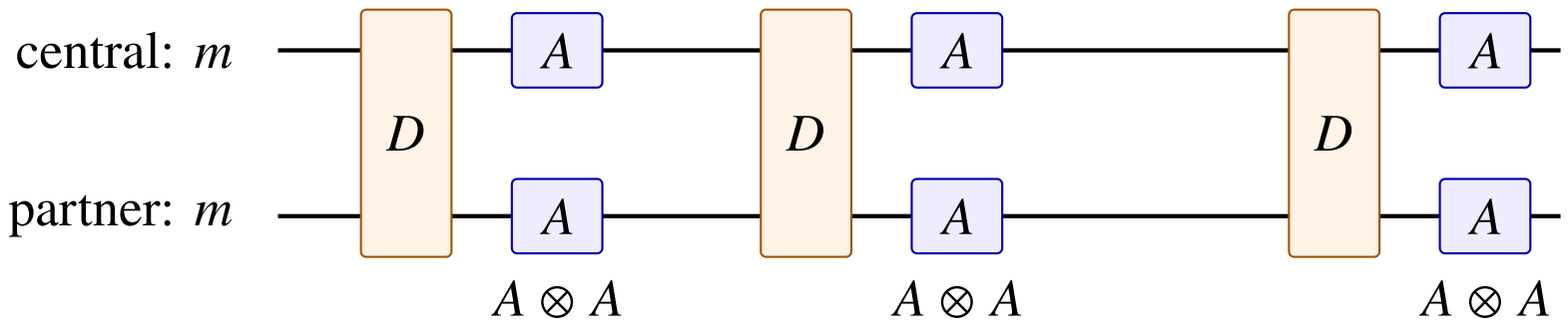
\begin{figure}[ht]
	\centering
	\begin{tikzpicture}[x=1cm,y=1cm,>=Stealth,font=\small]
		\tikzset{diag/.style={draw=orange!65!black,fill=orange!10,rounded corners=1pt},loc/.style={draw=blue!65!black,fill=blue!7,rounded corners=1pt,minimum width=.6cm,minimum height=.45cm}}
		\foreach \yy in {0,-1.1}{\draw[line width=.8pt] (.8,\yy)--(9.3,\yy);}
		\node[anchor=east] at (.65,0){central: $m$};\node[anchor=east] at (.65,-1.1){partner: $m$};
		\foreach \xx in {1.65,4.3,7.8}{\draw[diag] (\xx-.3,-1.37) rectangle (\xx+.3,.27);\node at (\xx,-.55){$D$};}
		\foreach \xx in {2.65,5.3,8.8}{\node[loc] at (\xx,0){$A$};\node[loc] at (\xx,-1.1){$A$};\node at (\xx,-1.65){$A\otimes A$};}
	\end{tikzpicture}
	\caption{The structure of every two-block interaction. Each subcircuit $D$ or $A$ is realized by an alternating nearest-neighbor brickwork circuit of 2-qudit gates whose gate distributions are induced by correlated block-level distributions specified in Proposition~\ref{lem:endpoint} and synthesized in Lemma~\ref{lem:native-attachment-synthesis}.}
	\label{fig:two-block-interaction}
\end{figure}

We now specify the coupling between the central block $B_0$ and a partner block, which we call a \emph{two-block interaction}. Each two-block interaction $W\in\mathrm U(q^2)=\mathrm U(d^{2m})$ acts on the central block $B_0$ and an $m$-qudit partner block through a constant number $s$ of alternating cells built from two-block diagonal subcircuits $D\in\mathrm U(q^2)$ and single-block subcircuits $A\in\mathrm U(q)$,
\begin{align}
	&D\ \longrightarrow\ A\otimes A\ \longrightarrow\ D\ \longrightarrow\ A\otimes A\
	\longrightarrow\cdots\longrightarrow\ D\ \longrightarrow\ A\otimes A
	\quad(s\text{ cells}),
	\label{eq:attachment-chronology}
\end{align}
as depicted in Figure~\ref{fig:two-block-interaction}. At the circuit level, both $D$ and $A\otimes A$ have the standard alternating nearest-neighbor brickwork layout of 2-qudit gates across the $2m$ qudits. Specifically, each brickwork subcircuit $D$ realizes a joint $2m$-qudit unitary in $\mathrm U(q^2)=\mathrm U(d^{2m})$ that is diagonal in the computational basis of the two blocks, while $A\otimes A$ consists of two independent random $m$-qudit brickwork subcircuits $A\in\mathrm U(q)$ acting separately on the two blocks. All $D$ subcircuits are drawn from one common diagonal distribution, all $A$ subcircuits are drawn from one common single-block distribution, and the draws are mutually independent across blocks and cells.

Notably, our choice of gate distributions departs significantly from standard brickwork random circuits, which sample each 2-qudit gate independently from the uniform 2-qudit Haar measure~\cite{BHH16cmp,harrow2021separation,HaferkampHunterJones2021,Schuster2024lowDepth}. A key insight is that because the Haar measure is uniform over the entire unitary group, it pays no special attention to unitaries with strong entangling or operator-spreading power, instead assigning nonnegligible probability to weakly entangling gates, such as those near the identity or $\mathrm{SWAP}$, and atypical unitaries with concentrated entries or canceling phases. Even for individual 2-qudit gates, tailoring non-Haar distributions to favor strongly entangling gates can significantly accelerate convergence to unitary designs~\cite{Suzuki2026more,KLL2411,LiangZhu2026matching,LiangZhu2026iSWAP}. Across multi-qudit blocks, sampling 2-qudit gates independently from local Haar overlooks their collective ability to spread operators across qudits and allows weakly mixing cuts to form with substantial probability, and even block-level uniform Haar sampling retains a rare tail of poorly spreading realizations. We therefore correlate the 2-qudit gates inside $D$ and $A$ using judiciously conditioned block-level distributions in Proposition~\ref{lem:endpoint} that cut off these unfavorable tails and concentrate weight on unitaries that spread operators evenly across all $2m$ qudits without phase cancellation, achieving strong high-moment anti-concentration across the two blocks simultaneously.

The full clustered star circuit executes several independent rounds of Figure~\ref{fig:clustered-star} with fresh samples. Since each round consists of $\Theta(n/m)$ two-block interactions, each using $O_d(q^2)$ gates and $O_d(q^2/m)$ depth under the block distributions of Proposition~\ref{lem:endpoint} and Lemma~\ref{lem:native-attachment-synthesis}, a round uses $O_d((n/m)q^2)$ gates and $O_d((n/m^2)q^2)$ depth. At exponential and higher orders ($\log t=\Omega(n)$), this clustered star circuit with $m=\Theta(n)$ achieves the optimal bounds. At lower orders ($\log t\ll n$), we arrange smaller clustered star subcircuits, each on $\Theta(\log t)$ qudits, in the two-layer gluing layout of Refs.~\cite{Schuster2024lowDepth,DuChengMa2026} to achieve the optimal bounds, for reasons explained in Section~\ref{sec:proof-strategy}, while Section~\ref{sec:construction} specifies the block parameters and the number of rounds across all orders $t\ge\lceil n^\gamma\rceil$.

\subsection{Proof strategy}\label{sec:proof-strategy}

The proof of Theorem~\ref{thm:main} combines simultaneous upper bounds on total gate count and circuit depth via clustered star circuits with matching universal lower bounds for arbitrary circuits. In the following, the first three stages establish the construction at exponential orders, while the fourth stage extends it across all orders and proves the lower bounds. In Section~\ref{sec:fourier}, we review the representation-theoretic framework for unitary designs: vectorizing the $t$-copy conjugation $X\mapsto U^{\otimes t}XU^{*\otimes t}$ in~\eqref{eq:moment-definition} yields the mixed tensor product representation $\rho_t(U)=U^{\otimes t}\otimes\overline U^{\otimes t}$, which decomposes into inequivalent irreps $\pi\in\mathcal I_t$ of $\mathrm U(N)$ of dimension $d_\pi$. Under this decomposition, the moment operator $\mathcal M_{\mu,t}$ acts as $\int\rho_t(U)\,d\mu(U)$ and restricts on each irrep $\pi$ to $\mathcal M_\pi=\int\pi(U)\,d\mu(U)$, and Lemma~\ref{lem:fourier-cp-comparison} bounds the CP approximation error in~\eqref{eq:design-criterion} by the dimension-weighted irrep sum $\sum_{\pi\ne\mathbf1}d_\pi^2\|\mathcal M_\pi\|$. With $H=H_d(n,t)$, both the upper and lower resource bounds in Theorem~\ref{thm:main} are governed by $e^H=\binom{N^2+t-1}{t} = \dim\mathrm{Sym}^t(\mathbb C^N\otimes\mathbb C^N)$, which counts the degree-$t$ monomials in the $N^2$ matrix entries of $U\in\mathrm U(N)$. For the upper bound, Lemma~\ref{lem:balanced-type-count} shows that the sum of squared dimensions $\sum_{\pi\in\mathcal I_t}d_\pi^2$ of the irreps of $\rho_t$, which equals the number of linearly independent Fourier coefficients of $\rho_t$ on $\mathrm U(N)$, is at most the number $e^{2H}$ of products of a degree-$t$ monomial in $U$ and a degree-$t$ monomial in $\overline U$. Contracting $\|\mathcal M_\pi\|$ below $\epsilon e^{-2H}$ on every nontrivial irrep therefore ensures $\sum_{\pi\ne\mathbf1}d_\pi^2\|\mathcal M_\pi\|\le\epsilon$. For the lower bound in Section~\ref{sec:lower-bound}, $e^H$ equals the exact rank of the Choi operator $J(E_t)$ of the Haar moment operator $E_t$, so the degree-$t$ polynomial span of any $G$-gate circuit ensemble satisfying~\eqref{eq:design-criterion} must have dimension at least $e^H$.

\paragraph{A two-block estimate.} The first step is to specify the diagonal distribution for the subcircuits $D$ and the single-block distribution for the subcircuits $A$ in the two-block interaction~\eqref{eq:attachment-chronology} shown in Figure~\ref{fig:two-block-interaction}. For a random two-block interaction $W$ sampled from the resulting two-block distribution, its conjugate action $Y\mapsto W^*YW$ on the two $m$-qudit blocks must satisfy
\begin{align}
	&\sup_{\substack{Y=Y^*,\ \Tr Y=0\\\|Y\|_{\mathrm{HS}}=1}}
	\mathbb E\!\left[\left(q\|\Tr_2(W^*YW)\|_{\mathrm{HS}}^2\right)^{-\kappa_dq^2}\right]
	\le e^{C_{*,d}\kappa_dq^2}.
	\label{eq:outline-endpoint}
\end{align}
Here $Y$ acts on $\mathbb C^q\otimes\mathbb C^q$ with $q = d^m$, $\Tr_2$ is the partial trace over the second factor, $\|Y\|_{\mathrm{HS}}=(\Tr(Y^*Y))^{1/2}$ is the Hilbert--Schmidt (HS) norm, or equivalently, the Schatten 2-norm, and $\kappa_d>0$, $C_{*,d}\ge0$ depend only on $d$. Since~\eqref{eq:outline-endpoint} bounds the expectation of an inverse power with large exponent $\kappa_d q^2$, it prevents the partial trace $\Tr_2(W^*YW)$ from nearly vanishing: if $q\|\Tr_2(W^*YW)\|_{\mathrm{HS}}^2$ were close to zero with substantial probability, its reciprocal raised to the power $\kappa_d q^2$ would exceed $e^{C_{*,d}\kappa_d q^2}$. By Markov's inequality, for every normalized traceless input $Y$, the probability that $q\|\Tr_2(W^*YW)\|_{\mathrm{HS}}^2\le\tau$ is at most $(e^{C_{*,d}} \cdot \tau)^{\kappa_d q^2}$, where the inverse-moment exponent $\Theta_d(q^2)$ matches the gate count of the interaction.

The main challenge in proving~\eqref{eq:outline-endpoint} is uniformity over every traceless input $Y$ under given block distributions: as noted in Section~\ref{sec:circuit-model}, the rare poorly spreading realizations present under unconditioned Haar sampling would make the $-\kappa_d q^2$ inverse power diverge for a worst-case $Y$. To exclude these bad tails, we condition the support of the single-block distribution so that the initial cells spread $Y$ across many matrix entries, even after any sparse set of coordinates is removed. A derivative and volume argument bounds the inverse moments of the squared Hilbert--Schmidt norm surviving every such removal, and subsequent local unitaries convert this squared norm into balanced coefficients with many independent phase variables and controlled matrix frames. A final diagonal draw of $W^*$ (reversing the initial $D$ layer of $W$ in Figure~\ref{fig:two-block-interaction}) then prevents cancellation in the partial trace without assuming independence among entries that share phase variables. We prove these scalar inverse-moment estimates in Section~\ref{sec:endpoint}.

\paragraph{From scalar moments to operator decay.} To track how randomization spreads in one round of a clustered star circuit as the central block $B_0$ interacts successively with the partner blocks $B_1,\ldots,B_{b}$, we pass from the scalar partial-trace estimate~\eqref{eq:outline-endpoint} to an operator inequality for normalized quadratic Casimir operators defined in Section~\ref{sec:fourier} and Section~\ref{sec:transport}. For any multi-qudit subsystem $C$, its Casimir $\mathbf J_C\ge 0$ in the representation $\rho_t$ is the sum of squares of the represented infinitesimal generators of $\mathrm U(C)$ divided by the dimension of the Hilbert space of $C$. The operator $\mathbf J_C$ measures nontrivial action on $C$: its kernel is the $\mathrm U(C)$-invariant subspace, while on any nontrivial irrep $\pi\in\mathcal I_t$ of the full $n$-qudit system, the global Casimir $\mathbf J_{\mathrm{full}}$ is a scalar multiple of the identity whose eigenvalue is at least the intrinsic degree $j(\pi)$ as shown in Section~\ref{sec:fourier}. After the first $i$ two-block interactions of a round have coupled $B_0$ to $B_1,\ldots,B_i$ to reach the subsystem $C_i=B_0\cup B_1\cup\cdots\cup B_i$, the $(i+1)$-th two-block interaction $W$ couples $B_0\subset C_i$ to the next partner block $B_{i+1}$ and merges it into $C_i$ to form $C_{i+1}=C_i\cup B_{i+1}$. Conjugating $\mathbf J_{C_i}$ by $\rho_t(W)$ then rotates the local generators on $B_0\cup B_{i+1}$ via $Y\mapsto W^*YW$, whose component on $B_0$ is the partial trace $\Tr_2(W^*YW)$ bounded in~\eqref{eq:outline-endpoint}. In Section~\ref{sec:transport}, we bound the higher commutators of the noncommuting Lie algebra generators to transfer~\eqref{eq:outline-endpoint} to the operator inequality
\begin{align}
	&\mathbb E \!\left[ \rho_t(W)(\mathbf J_{C_i}+S)^{-p}\rho_t(W)^* \right] \le e^{A_{\mathrm{tr}}p}(\mathbf J_{C_{i+1}}+S)^{-p}
	\label{eq:outline-transport}
\end{align}
for $p=\Theta_d(q^2)$ and an additive spectral shift $S=q^{O(1)}$ that is polynomial in the block dimension $q$ and independent of the design order $t$ and the dimension of the remaining subsystems. A related inverse-power inequality with a fixed exponent for nested subsystem Casimirs under a Haar-random 2-qubit gate appears in Ref.~\cite{Li2026unstructured}.

\paragraph{Two rounds give global Casimir decay.} Having established the step-by-step Casimir transfer~\eqref{eq:outline-transport} within a single round, the next task is to combine two successive rounds of the clustered star circuit to seed Casimir decay on $B_0$ and propagate it across the full system. For exponential orders $t\ge d^{\alpha n}$ with $0<\alpha<2$, we choose the block width $m=\Theta_{\alpha}(n)$ in Figure~\ref{fig:clustered-star} so that the number of partner blocks $b=\Theta(n/m)=O_{\alpha}(1)$ in a round is a bounded constant. Let $M = \mathbb E[\rho_t(U_{\mathrm{round}})]$ denote the moment operator averaged over one round of the clustered star circuit. In the first round, the terminal single-block subcircuit $A$ on $B_0$ smooths high eigenvalues of the central-block Casimir $\mathbf J_{B_0}$, giving $MM^* \le(2S)^p(\mathbf J_{B_0}+S)^{-p}$ for a shift $S=q^{O(1)}$ in~\eqref{eq:local-casimir-smoothing}. In the second independent round, applying the transfer inequality~\eqref{eq:outline-transport} successively across the $O_{\alpha}(1)$ partner blocks replaces $\mathbf J_{B_0}$ on the central block by the global Casimir $\mathbf J_{\mathrm{full}}$ on all $n$ qudits, giving $M^2(M^2)^*\le(KS)^p(\mathbf J_{\mathrm{full}}+S)^{-p}$ with $K=e^{O_{d,\alpha}(1)}$ in~\eqref{eq:two-round-casimir}.

We separate irreps $\pi\in\mathcal I_t$ by their intrinsic degree $j(\pi)$ defined in~\eqref{eq:intrinsic-degree} as the smallest order $j$ for which $\pi$ occurs in $\rho_j$, and choose the degree cutoff $T_0=\lfloor\min\{t,N^2\}^{1/64}\rfloor$. Since $\mathbf J_{\mathrm{full}}$ is invariant under global unitaries in $\mathrm U(N)$, it acts block-diagonally across the irrep decomposition~\eqref{eq:moment-representation} as a scalar $\lambda(\pi)I_{d_\pi}$ on each irrep $\pi\in\mathcal I_t$ with $\lambda(\pi)\ge j(\pi)$. Writing $M_\pi=\mathbb E[\pi(U_{\mathrm{round}})]$ for the single-round moment operator $M$ restricted to $\pi$, two independent rounds of the clustered star circuit act on $\pi$ as the square $M_\pi^2$, and restricting $M^2(M^2)^*\le(KS)^p(\mathbf J_{\mathrm{full}}+S)^{-p}$ to $\pi$ therefore gives $\|M_\pi^2\|\le(KS/(j(\pi)+S))^{p/2}$, which contracts $\pi$ faster as its degree $j(\pi)$ grows. Since the transferred shift $S=q^{O(1)}$ is much smaller than $T_0$, two rounds of the clustered star circuit contract every irrep with $j(\pi)>T_0$ by $\|M_\pi^2\|\le\exp[-\Omega_{d,\alpha}(q^2n)]$ as proved in~\eqref{eq:block-scale-bounds}--\eqref{eq:sweep-contraction}. When the full circuit executes $2\tau$ independent rounds with $\tau=O_{d,\alpha,\epsilon}(H/(q^2n))$ pairs of rounds, its full-circuit moment operator restricted to $\pi$ is the power $\mathcal M_\pi=M_\pi^{2\tau}=(M_\pi^2)^\tau$, so $\|\mathcal M_\pi\|\le\|M_\pi^2\|^\tau$ drives $\|\mathcal M_\pi\|$ below $\epsilon e^{-2H}$ across all $j(\pi)>T_0$. This overcomes the $e^{2H}$ total squared-dimension factor as discussed at the beginning of Section~\ref{sec:proof-strategy} and bounds the high-degree irrep sum within $O_{d,\alpha,\epsilon}(H/n)$ gates and $O_{d,\alpha,\epsilon}(H/n^2)$ depth in~\eqref{eq:repetitions}--\eqref{eq:sweep-total-cost}.

The same interactions also contract the nontrivial irreps of intrinsic degree at most $T_0$. Comparing the local gaps of singular values of their non-Hermitian moment operators with the 2-qudit Haar projectors along a 1-dimensional nearest-neighbor chain~\cite{HarrowLow2009,SUd-k-Design2023,LZL2411} and applying the bounded-degree spectral gap of Ref.~\cite{BHH16cmp} controls all low-degree irreps within the same repetition budget in~\eqref{eq:round-path-comparison}--\eqref{eq:ordinary-round-contraction}. For $t\ge N^2$, summing this Casimir decay of $M_\pi^2$ across two rounds of the clustered star circuit against the squared-dimension bound from Weyl's dimension formula over all irreps $\pi\in\mathcal I_t$ of degree $j(\pi)>T_0$ caps the cost at $O_{d,\epsilon}(N^2)$ gates and $O_{d,\epsilon}(N^2/n)$ depth in~\eqref{eq:weyl-degree-count}--\eqref{eq:all-degree-tail-sum}. Finite Schur orthogonality in Section~\ref{sec:fourier} then converts the dimension-weighted Fourier error $\sum_{\pi\ne\mathbf1}d_\pi^2\|\mathcal M_\pi\|$ into the two-sided CP bound~\eqref{eq:design-criterion}, and in Section~\ref{sec:construction} we combine both degree regimes to establish the bounds~\eqref{eq:whole-register-bounds} on the full $n$-qudit system.

\paragraph{The full order range and the lower bound.} The final step is to extend the construction to polynomial and sub-exponential orders and establish the matching universal lower bounds. Since a two-block interaction on blocks of width $m$ uses $\Theta_d(q^2)=\Theta_d(d^{2m})$ gates and carries the polynomial Casimir shift $S=q^{O(1)}=d^{O(m)}$ in~\eqref{eq:outline-transport}, both the target gate bound and direct Casimir contraction at order $t$ require block width $m=O(\log t)$. This width reaches all $n$ qudits when $\log t=\Omega(n)$ and restricts each clustered star subcircuit to $w=\Theta(\log t)\ll n$ qudits at lower orders ($\log t\ll n$). In this regime, we choose $w=\Theta_{d,\gamma}(\log t)$ in Section~\ref{sec:general-upper} so that each $w$-qudit clustered star subcircuit forms a local $t$-design in $O_{d,\gamma}(t)$ gates and $O_{d,\gamma}(t/\log t)$ depth by~\eqref{eq:whole-register-bounds}, and place $\Theta(n/\log t)$ such subcircuits into the double-layer-glued random circuit structure of Refs.~\cite{Schuster2024lowDepth,DuChengMa2026} to achieve $O_{d,\gamma,\epsilon}(nt/\log t)$ gates and $O_{d,\gamma,\epsilon}(t/\log t)$ depth. Finally, Section~\ref{sec:lower-bound} proves the universal lower bounds by comparing the rank $e^H$ of the Choi operator $J(E_t)$ of the Haar moment operator with the dimension of the polynomial span attainable by any $G$-gate circuit ensemble.

\subsection{Representation-theoretic preliminaries}\label{sec:fourier}

To analyze convergence in~\eqref{eq:design-criterion}, let $|\Omega\rangle=N^{-t/2}\sum_{x\in[N]^t}\ket{x}\otimes\ket{x}$ be the maximally entangled state on $(\mathbb C^N)^{\otimes t}\otimes(\mathbb C^N)^{\otimes t}$. The standard Choi--Jamio\l kowski operator of a superoperator $\Phi$ on $\mathrm{End}((\mathbb C^N)^{\otimes t})$ is $J(\Phi)=(\Phi\otimes\mathcal I)(|\Omega\rangle\!\langle\Omega|)$, so the CP ordering $\Phi\le_{\mathrm{CP}}\Psi$ in~\eqref{eq:design-criterion} is equivalent to the Hermitian operator inequality $J(\Phi)\le J(\Psi)$~\cite{watrous_2018}. In particular, $J(E_t)=(E_t\otimes\mathcal I)(|\Omega\rangle\!\langle\Omega|)$ is the Choi operator of the Haar moment operator $E_t$. Under the vectorization $X\mapsto(X\otimes I)|\Omega\rangle$, unitary conjugation $X\mapsto U^{\otimes t}XU^{*\otimes t}$ acts on $(\mathbb C^N)^{\otimes t}\otimes(\mathbb C^N)^{\otimes t}$ through the $t$-th mixed tensor product representation of $\mathrm U(N)$,
\begin{align}
	&\rho_t(U)=U^{\otimes t}\otimes\overline U^{\otimes t}
	\cong\bigoplus_{\pi\in\mathcal I_t}\pi(U)\otimes I_{m_\pi},
	\label{eq:moment-representation}
\end{align}
where $\mathcal I_t$ contains one representative of each distinct irrep of $\mathrm U(N)$ occurring in $\rho_t$, $d_\pi$ is its dimension, and $m_\pi$ is its multiplicity. Under~\eqref{eq:moment-representation}, the moment operator $\mathcal M_{\mu,t}$ acts as $\int\rho_t(U)\,d\mu(U)$ with restriction $\mathcal M_\pi=\int\pi(U)\,d\mu(U)$ on each irrep $\pi\in\mathcal I_t$, while the Haar moment operator $E_t$ projects onto the trivial irrep $\pi=\mathbf1$, namely the $\mathrm U(N)$-invariant subspace.

\begin{lemma}\label{lem:fourier-cp-comparison}
	For a probability measure $\mu$ on $\mathrm U(N)$, put $\mathcal M_\pi=\int\pi(U)\,d\mu(U)$. The real-valued function
	\begin{align}
		&f(U)=1+\sum_{\substack{\pi\in\mathcal I_t\\\pi\ne\mathbf1}}
		d_\pi\Tr\bigl(\mathcal M_\pi\pi(U)^*\bigr)
		\label{eq:finite-fourier-function}
	\end{align}
	has integral one, represents the moment operator with respect to the Haar measure $dU$ by
	\begin{align}
		&\mathcal M_{\mu,t}(X)=\int U^{\otimes t}XU^{*\otimes t}\,d\mu(U)=\int f(U)U^{\otimes t}XU^{*\otimes t}\,dU,
		\label{eq:fourier-moment-identity}
	\end{align}
	and satisfies
	\begin{align}
		&\|f-1\|_\infty
		\le\sum_{\substack{\pi\in\mathcal I_t\\\pi\ne\mathbf1}}d_\pi^2\|\mathcal M_\pi\|,
		\label{eq:fourier-cp-bound}
	\end{align}
	where $\|\mathcal M_\pi\|$ denotes the operator norm. If the right-hand side is at most $\epsilon$, then~\eqref{eq:design-criterion} holds.
\end{lemma}

\begin{proof}
	Schur orthogonality~\cite{Goodman2009} gives $\int f(U)\pi(U)\,dU=\mathcal M_\pi$ for every $\pi\in\mathcal I_t$. These identities also recover the identity on each multiplicity space and hence the whole moment operator. To see that $f$ is real, write $\Tr(\mathcal M_\pi\pi(U)^*)=\int\chi_\pi(VU^{-1})\,d\mu(V)$, where $\chi_\pi$ is the character. Since $\rho_t$ is equivalent to its complex conjugate, its irreps occur in conjugate pairs of equal dimension and self-conjugate characters are real. The norm bound follows from $|\Tr(\mathcal M_\pi\pi(U)^*)|\le d_\pi\|\mathcal M_\pi\|$. If $1-\epsilon\le f\le1+\epsilon$, integrating nonnegative weights against unitary conjugation channels proves both CP inequalities. The function $f$ represents only the order-$t$ moments and need not be a density of $\mu$.
\end{proof}

The irreps of $\mathrm U(N)$ are indexed by their highest weights, which are nonincreasing integer tuples $\lambda=(\lambda_1\ge\cdots\ge\lambda_N)\in\mathbb Z^N$~\cite{Goodman2009}. Every irrep in~\eqref{eq:moment-representation} is trivial on scalar matrices $e^{i\theta}I_N$, so its highest weight satisfies $\sum_i\lambda_i=0$. We define its \emph{intrinsic degree} by
\begin{align}
	&j(\pi)=\sum_{\lambda_i>0}\lambda_i=-\sum_{\lambda_i<0}\lambda_i.
	\label{eq:intrinsic-degree}
\end{align}
Every weight of $\rho_t$ is the difference of two nonnegative integer tuples whose entries each sum to $t$. Thus $0\le j(\pi)\le t$, with equality to zero only for the trivial representation $\pi=\mathbf1$, and equivalently, $j(\pi)$ is the smallest tensor-power order $j$ for which $\pi$ occurs in $\rho_j$.

For any multi-qudit subsystem $C$ with Hilbert space $\mathcal H_C$ of dimension $\dim C$, choose a Hermitian basis $\{E_a\}$ of $\mathrm{End}(\mathcal H_C)$ orthonormal with respect to the trace $\Tr(E_aE_b)=\delta_{ab}$. Restricting $\rho_t$ to the local unitary subgroup $\mathrm U(\mathcal H_C)$ acting as $U_C\otimes I$ on the full system induces the Lie algebra representation $d\rho_t$, defined on Hermitian operators $E$ on $\mathcal H_C$ by $\rho_t(e^{iuE}\otimes I)=e^{iu\,d\rho_t(E)}$, where $E$ is understood as $E\otimes I$ acting trivially outside $C$. The \emph{normalized quadratic Casimir operator} of $C$ is
\begin{align}
	&\mathbf J_C=\frac1{\dim C}\sum_a d\rho_t(E_a)^2.
	\label{eq:prelim-casimir}
\end{align}
This positive operator is independent of the choice of orthonormal Hermitian basis, and its kernel $\ker \mathbf J_C=\bigcap_a\ker d\rho_t(E_a)$ is the subspace invariant under all unitaries on $C$. On each irrep $\pi\in\mathcal I_t$ of the full $n$-qudit system, Schur's lemma implies that the global Casimir $\mathbf J_{\mathrm{full}}$ acts as a scalar $\lambda(\pi)I$ satisfying $j(\pi)\le\lambda(\pi)\le4j(\pi)^2$, as verified in~\eqref{eq:transport-degree}.

\begin{lemma}\label{lem:balanced-type-count}
	For $1\le T_0\le t$, 
	\begin{align}
		&\sum_{\substack{\pi\in\mathcal I_t\\1\le j(\pi)\le T_0}}d_\pi^2\le T_0(4N^4)^{T_0},
		\quad \sum_{\pi\in\mathcal I_t}d_\pi^2\le e^{2H_{d}(n,t)}.
		\label{eq:coefficient-count}
	\end{align}
\end{lemma}

\begin{proof}
	A highest weight of degree $j$ with $\sum_i\lambda_i=0$ is determined by two partitions of $j$. There are at most $4^j$ such pairs. Each representation occurs in $\rho_j$: tensor the representations corresponding to the positive and negative partitions, dualizing the latter, and take the highest-weight vector. The positive and negative positions are disjoint, so its weight is the required tuple. Consequently $d_\pi\le N^{2j}$, proving the first bound.
	
	Each coefficient of $\rho_t(U)$ is a product of a degree-$t$ monomial in the $N^2$ entries of $U$ and the conjugate of another such monomial. There are $\binom{N^2+t-1}{t}=e^{H_{d}(n,t)}$ monomials. Their products span a space of dimension at most $e^{2H_{d}(n,t)}$. Schur orthogonality identifies the dimension of the coefficient space with $\sum_{\pi\in\mathcal I_t}d_\pi^2$. Multiplicity copies contribute the same coefficient functions. This proves the second bound at every order $t$.
\end{proof}

\begin{lemma}\label{lem:path-low-degree}
	Let $T_0\ge1$, set $\ell=\max\{2,\lceil\tfrac52\log_d(4T_0)\rceil\}$, and suppose $n\ge2\ell$. Let $P_{i,i+1}$ be the order-$T_0$ Haar projector on the nearest-neighbor pair $(i,i+1)$ of a 1-dimensional chain of $n$ qudits, and put $H_{n,T_0}=\sum_{i=1}^{n-1}(I-P_{i,i+1})$. For any $t\ge T_0$ and every nontrivial irrep $\pi\in\mathcal I_t$ with $j(\pi)\le T_0$,
	\begin{align}
		&H_{n,T_0}\ge c_d(T_0)I,
		\quad c_d(T_0)=\frac1{4\ell^2e^\ell(d^2+1)^\ell}.
		\label{eq:path-hamiltonian-gap}
	\end{align}
\end{lemma}

\begin{proof}
	Every irrep $\pi\in\mathcal I_t$ of degree $j=j(\pi)\le T_0$ occurs in $\rho_j$ by Lemma~\ref{lem:balanced-type-count}. Tensoring with $T_0-j$ copies of a nonzero invariant vector of $U\otimes\overline U$ embeds it into $\rho_{T_0}$. The common kernel of the $I-P_{i,i+1}$ is the global Haar-invariant space. The finite-size comparison and local gap estimate of Ref.~\cite{BHH16cmp}, valid for the stated $d,\ell,n$, give
	\begin{align}
		&\mathrm{gap}(H_{n,T_0})\ge\frac{\mathrm{gap}(H_{\ell,T_0})}{4\ell},
		\quad
		\mathrm{gap}(H_{\ell,T_0})\ge\frac{e^{-\ell}(d^2+1)^{-\ell}}{\ell}.
		\label{eq:path-gap-comparison}
	\end{align}
	Their combination proves the asserted bound on every nontrivial irrep under consideration.
\end{proof}

\section{Exact synthesis of two-block unitaries}\label{sec:exact-synthesis}

The two-block interaction in~\eqref{eq:attachment-chronology} uses arbitrary unitaries $A$ on a single $m$-qudit block and joint diagonal unitaries $D$ on two $m$-qudit blocks. We first synthesize both exactly using 1-qudit and 2-qudit gates, with gate count and depth bounded simultaneously, and then arrange the entire interaction in a fixed alternating nearest-neighbor pattern on its $2m$ qudits. Since commuting 2-qudit diagonal gates generate only pairwise phases, synthesizing a general $2m$-qudit diagonal unitary $D\in\mathrm U(d^{2m})$ in optimal gate count and depth requires reversible 2-qudit modular additions and swaps. These reversible linear maps form linear combinations of all $2m$ computational basis indices, apply 1-qudit phase gates to them, and then uncompute the linear combinations.

\begin{lemma}\label{lem:qudit-synthesis}
	Fix the local dimension $d\ge2$. On $w\ge1$ $d$-dimensional qudits, every diagonal unitary has an exact circuit with $O_d(d^w)$ 1-qudit and 2-qudit gates and depth $O_d(d^w/w)$. For every unit vector $v\in(\mathbb C^d)^{\otimes w}$, a unitary $S_v$ satisfying $S_v\ket{0^w}=v$ has the same bounds. Every unitary in $\mathrm U(d^w)$ has an exact circuit with $O_d(d^{2w})$ gates and depth $O_d(d^{2w}/w)$.
	
	Each circuit implements the full unitary matrix on the $w$ qudits, and the gate and depth bounds hold simultaneously for the unitary and its inverse.
\end{lemma}

\begin{proof}
	We adapt the parallel diagonal and column preparation organization of Refs.~\cite{Sun2023depth,Yang2025qudit} to any given $d$. Fourier expansion reduces a diagonal to phases of linear forms in its computational basis indices. We place many such forms on distinct qudits and traverse their remaining coefficients in parallel. Uniformly controlled 1-qudit unitaries then prepare one column, and conjugated rank-one phases implement the full arbitrary unitary.
	
	Write $\mathsf R=\mathbb Z/d\mathbb Z$ and $d=\prod_{p\mid d}p^{a_p}$. A vector in $\mathsf R^u$ is primitive if its reduction modulo every prime $p\mid d$ is nonzero, equivalently if the greatest common divisor of its integer coordinates and $d$ is one. The Chinese remainder theorem identifies a computational basis index with its components modulo the $p^{a_p}$. Component exchanges, multiplication by a unit, and additions between two basis indices are invertible operations on one or two qudits. In particular, the modular SUM gate acts by $\ket{x}\ket{y}\mapsto\ket{x}\ket{y+x}$ for $x,y\in\mathsf R$.
	
	For $C\in\mathrm{GL}_u(\mathsf R)$, the operation $\ket{y}\mapsto\ket{Cy}$ uses $O_d(u^2)$ gates and depth $O_d(u^2)$. Gaussian elimination in each prime-power component has a unit pivot at every step because $C$ remains invertible modulo $p$. Its component exchanges, unit scalings, and row additions use $O(u^2)$ row operations, and the number of components depends only on $d$.
	
	A primitive linear form $f\cdot z$ on $w$ basis indices can be made the first output index with $O_d(w)$ row operations. In each prime-power component, choose a unit coefficient of $f$, exchange its component with that of the first index, scale it, and add the other components with the required coefficients. The pivot qudit may differ between components. Applying a 1-qudit diagonal to the first output qudit and undoing these operations implements $\exp(i\varphi(f\cdot z))$ for any real function $\varphi$ on $\mathsf R$, with $O_d(w)$ gates and depth.
	
	For every nonzero $\xi\in\mathsf R^w$, choose integer representatives and put $g=\gcd(\xi_1,\ldots,\xi_w,d)<d$ and $h=d/g$. There is a primitive $f\in\mathsf R^w$ with
	\begin{align}
		&\xi=gf\pmod d.
		\label{eq:synthesis-primitive-lift}
	\end{align}
	Indeed, the integer vector $\xi/g$ is primitive modulo $h$. Adding a multiple of $h$ to its first coordinate preserves this property at every prime dividing $h$. At each prime dividing $d$ but not $h$, choose that multiple to make the first coordinate nonzero, and combine the choices by the Chinese remainder theorem. The preceding circuit, with the phase function $a\mapsto\varphi(ga)$, therefore implements $\exp(i\varphi(\xi\cdot z))$ with the same cost.
	
	We cover the primitive vectors in $\mathsf R^u$ by $O_d(d^u/u)$ ordered bases. For $u\ge2$, put $k=\lfloor u/2\rfloor$. After $j<k$ rows have been chosen independently modulo every $p\mid d$, the vectors whose reduction modulo $p$ lies in their span number $d^up^{j-u}$. The union of the forbidden sets has size at most
	\begin{align}
		&R_u=d^u\sum_{p\mid d}p^{k-u}
		\le C_d d^u2^{-\lceil u/2\rceil}.
		\label{eq:synthesis-basis-remainder}
	\end{align}
	Whenever more than $R_u+k$ primitive vectors remain, choose and remove a batch of $k$ rows independent modulo every $p$. Extend their reductions to bases over each $\mathbb F_p$, lift the added rows modulo $p^{a_p}$, and combine the lifts by the Chinese remainder theorem. The resulting determinant is a unit in every component. Extend each of the at most $R_u+k$ remaining primitive vectors individually, so the number of bases is bounded by $d^u/k+1+R_u+k=O_d(d^u/u)$. For $u=1$, each primitive vector itself is a basis.
	
	Let $D\ket{z}=e^{i\beta(z)}\ket{z}$ on $w$ qudits, where $\beta\colon\mathsf R^w\to\mathbb R$ gives phase lifts, and put $\omega=e^{2\pi i/d}$. Its Fourier expansion is
	\begin{align}
		&\begin{aligned}
			&\widehat\beta(\xi)=d^{-w}\sum_{z\in\mathsf R^w}\beta(z)\omega^{-\xi\cdot z},
			\quad \widehat\beta(-\xi)=\overline{\widehat\beta(\xi)},\\
			&\beta(z)=\widehat\beta(0)+\sum_{\xi\ne0}\operatorname{Re}\bigl(\widehat\beta(\xi)\omega^{\xi\cdot z}\bigr).
		\end{aligned}
		\label{eq:synthesis-fourier}
	\end{align}
	Every nonconstant term is a real phase function of one linear form. The conjugacy relation makes the sum equal to the chosen real phase lift.
	
	For $w\ge2$, split the basis indices into $x\in\mathsf R^{w_+}$ and $y\in\mathsf R^{w_-}$, where $w_+=\lceil w/2\rceil$ and $w_-=\lfloor w/2\rfloor$. Cover the primitive suffix coefficients by the bases above, assigning each coefficient to its first occurrence. For a basis matrix $C$ with rows $f_0,\ldots,f_{w_--1}$, apply $\ket{y}\mapsto\ket{Cy}$, so suffix qudit $j$ holds $f_j\cdot y$.
	
	To enumerate the prefix coefficients, write each integer $0\le v<d^{w_+}$ in radix $d$. Denote its digits by $a_0(v),\ldots,a_{w_+-1}(v)$, least significant first, and set $a_{w_+}(v)=0$. Define the cyclic Gray sequence $g_i(v)=a_i(v)-a_{i+1}(v)\pmod d$ for $0\le i<w_+$. This triangular change of radix digits enumerates $\mathsf R^{w_+}$. At a radix carry, every changed digit increases by one modulo $d$, so the differences cancel except at the highest changed digit. Each update therefore adds one to exactly one Gray coordinate. The closing update has the same property at coordinate $w_+-1$.
	
	For suffix qudit $j$, define $c_j(v)$ by $c_j(v)_{(i+j)\bmod w_+}=g_i(v)$. When the Gray update changes coordinate $i$, add $x_{(i+j)\bmod w_+}$ to suffix qudit $j$ for every $0\le j<w_-$. The controls and targets are distinct because $w_-\le w_+$, so these SUM gates form one layer. At position $v$, the suffix index is $f_j\cdot y+c_j(v)\cdot x\pmod d$. For each row assigned to this basis occurrence, apply the 1-qudit phase with real function $a\mapsto\operatorname{Re}(\widehat\beta(c_j(v),f_j)\omega^a)$. Unassigned rows receive the identity. Apply the phases at $v=0$, then every ordinary update and its phase layer, and finally the closing update. Each assigned coefficient occurs once because $c_j(v)$ enumerates all prefixes. The closing update restores $f_j\cdot y$, and undoing $C$ restores the input basis indices.
	
	A basis stage uses $O_d(w_-d^{w_+}+w_-^2)$ gates and depth $O_d(d^{w_+}+w_-^2)$. Summing over the bases gives
	\begin{align}
		&\text{gate count}=O_d(d^w+w_-d^{w_-}),
		\quad \text{depth}=O_d(d^w/w_-+w_-d^{w_-}).
		\label{eq:synthesis-regular-cost}
	\end{align}
	A nonprimitive suffix vector vanishes modulo at least one $p\mid d$. There are at most $\sum_{p\mid d}(d/p)^{w_-}$ such vectors, including the zero suffix. Implement each corresponding nonzero full coefficient individually using~\eqref{eq:synthesis-primitive-lift}. Their gate count and depth are each bounded by
	\begin{align}
		&O_d\!\left(wd^{w_+}\sum_{p\mid d}(d/p)^{w_-}\right)
		=O_d(wd^w2^{-w_-}).
		\label{eq:synthesis-exceptional-cost}
	\end{align}
	The constant Fourier term is implemented by the scalar 1-qudit gate $e^{i\widehat\beta(0)}I_d$. The remainders $w_-d^{w_-}$ and $wd^w2^{-w_-}$ are both $O_d(d^w/w)$, so the diagonal has simultaneously $O_d(d^w)$ gates and depth $O_d(d^w/w)$. For $w=1$, a single 1-qudit diagonal suffices.
	
	To prepare a column, consider a uniformly controlled 1-qudit unitary on $i$ qudits,
	\begin{align}
		&T=\sum_{z\in\mathsf R^{i-1}}\ketbra{z}{z}\otimes W_z,
		\quad W_z\in\mathrm U(d).
		\label{eq:synthesis-uniform-table}
	\end{align}
	By standard Givens decomposition~\cite{Bullock2005qudit,Sun2023depth}, every $W_z\in\mathrm U(d)$ factors into $O_d(1)$ embedded two-level rotations and a diagonal, so combining the conditional phases across $z\in\mathsf R^{i-1}$ expresses $T$ as a product of $O_d(1)$ full $i$-qudit diagonals and unconditional 1-qudit unitaries using $O_d(d^i)$ gates and $O_d(d^i/i)$ depth. For a unit vector $v$, choosing $W_z$ at level $i$ to map $\ket{0}$ to the conditional amplitude vector on the $i$-th qudit given prefix $z$ and applying a final phase diagonal $D_v$ gives $S_v=D_vT_w\cdots T_1$ with $S_v\ket{0^w}=v$ in $\sum_{i=1}^w O_d(d^i)=O_d(d^w)$ gates and $\sum_{i=1}^w O_d(d^i/i)=O_d(d^w/w)$ depth~\cite{Sun2023depth}.
	
	Finally, let $v_1,\ldots,v_{d^w}$ be orthonormal eigenvectors of $V\in\mathrm U(d^w)$ with eigenvalues $e^{i\phi_1},\ldots,e^{i\phi_{d^w}}$. The spectral decomposition gives
	\begin{align}
		&\begin{aligned}
			&V=\prod_{j=1}^{d^w}\left[I+(e^{i\phi_j}-1)\ketbra{v_j}{v_j}\right],\\
			&I+(e^{i\phi_j}-1)\ketbra{v_j}{v_j}
			=S_{v_j}\left[I+(e^{i\phi_j}-1)\ketbra{0^w}{0^w}\right]S_{v_j}^*.
		\end{aligned}
		\label{eq:synthesis-rank-one-phase}
	\end{align}
	The middle factor is diagonal. Each conjugated rank-one phase has $O_d(d^w)$ gates and depth $O_d(d^w/w)$, so all $d^w$ factors have simultaneously $O_d(d^{2w})$ gates and depth $O_d(d^{2w}/w)$. Reversing a circuit and taking all gate adjoints preserves its resources.
\end{proof}

The depth saving in Lemma~\ref{lem:qudit-synthesis} comes from parallel shifted SUM matchings. We now implement those matchings on adjacent wires. A fixed folded ordering makes each required offset accessible by SWAPs, and the distribution of Gray carries pays for restoring the ordering after every update. The resulting guarantee concerns the complete two-block interaction on its $2m$ qudits. For a 1-dimensional chain of qubits, synthesis of diagonal and arbitrary unitaries with the same gate and depth scalings is proved in Ref.~\cite{Yuan2024connectivity}. In the following, we use the standard group-theoretic terms \emph{word} and \emph{subword} to denote an ordered product of unitary factors from a given set of building blocks and a contiguous subproduct, respectively.

\begin{lemma}\label{lem:native-attachment-synthesis}
	Fix integers $d\ge2$ and $K\ge1$. Put $q=d^m$ for $m\ge1$, and order the $2m$ qudits of a two-block interaction on a line. A word of at most $K$ factors, each either a diagonal $D$ on a subset of these qudits or an arbitrary unitary $A$ on at most $m$ of them, has an exact circuit with $O_{d,K}(q^2)$ 2-qudit gates and depth $O_{d,K}(q^2/m)$. Both bounds hold simultaneously. The support pattern consists of repetitions of the matchings
	\begin{align}
		&\begin{aligned}
			&\mathcal P_0=\{(1,2),(3,4),\ldots,(2m-1,2m)\},\\
			&\mathcal P_1=\{(2,3),(4,5),\ldots,(2m-2,2m-1)\},
		\end{aligned}
		\label{eq:native-alternating-matchings}
	\end{align}
	with $\mathcal P_1$ empty for $m=1$. The length and supports are fixed before the factors are sampled. Every unused position contains an identity gate counted in the bound. The gate parameters are measurable functions of the samples and keep their correlations.
\end{lemma}

\begin{proof}
	First consider a diagonal on an even interval of $w$ wires, so $w_+=w_-=w/2$. Use a fixed permutation of wires to place $x_{\sigma(k)}$ followed by $y_{\sigma(k)}$ in adjacent pair $k$, where $\sigma$ is defined on $\{0,\ldots,w_--1\}$ by $\sigma(2a)=a$ and $\sigma(2a+1)=w_--1-a$. An adjacent SWAP circuit arranges and later restores this ordering with $O(w^2)$ gates and depth. Call the first and second sites of each pair the upper and lower rows. On columns, let $\mathsf E=(0,1)(2,3)\cdots$ and $\mathsf O=(1,2)(3,4)\cdots$. In the folded coordinate $\rho=\sigma(k)\in\mathbb Z_{w_-}$, their action is the reflection identity of Ref.~\cite{Xu2026diagonal}:
	\begin{align}
		&\widehat{\mathsf E}(\rho)=-1-\rho,
		\quad \widehat{\mathsf O}(\rho)=-\rho\pmod {w_-}.
		\label{eq:native-folded-reflections}
	\end{align}
	The identities hold on every paired column and on the unmatched boundary columns for either parity of $w_-$. They describe wire positions, so their use here is independent of the local dimension $d$.
	
	Track the upper and lower wire indices as $\rho\mapsto\varepsilon\rho+c_x$ and $\rho\mapsto\varepsilon\rho+c_y$, initially with $\varepsilon=1$ and $c_x=c_y=0$, and set $\delta=c_y-c_x$. Let $\mathsf A$ use $\mathsf E$ on the upper row and $\mathsf O$ on the lower row, and let $\mathsf B$ interchange these two row matchings. The reflections give $\delta\mapsto\delta+\varepsilon$ under $\mathsf A$, $\delta\mapsto\delta-\varepsilon$ under $\mathsf B$, and $\varepsilon\mapsto-\varepsilon$ under both. Starting with $\mathsf B$ and alternating $\mathsf B,\mathsf A,\mathsf B,\mathsf A,\ldots$ reaches offset $-i$ after $i$ operations. A row SWAP exchanges the endpoints of a three-site interval. The adjacent swaps $(1,2),(2,3),(1,2)$ exchange those endpoints and restore the middle site. Distinct pairs within one row matching have disjoint three-site intervals, so each row matching takes three layers. Executing the upper and lower matchings successively realizes each $\mathsf A$ or $\mathsf B$ in at most six layers with $O(w_-)$ gates.
	
	At offset $-i$, an adjacent pair carries upper index $a$ and lower index $a-i$. Apply the SUMs from upper to lower in parallel and reverse the entire SWAP route. This realizes the parallel modular additions $x_{(i+j)\bmod w_-}\to y_j$ for $0\le j<w_-$, where the arrow denotes modular addition of the control index into the target. Its gate count is $O(w_-(i+1))$ and its depth is $O(i+1)$. Every wire returns to its previous position, including arbitrary states on the middle sites, so the next phase layer acts at the same suffix positions $f_j\cdot y+c_j(v)\cdot x\pmod d$ as in the proof of Lemma~\ref{lem:qudit-synthesis}.
	
	In the cyclic Gray sequence $g_i(v)=a_i(v)-a_{i+1}(v)\pmod d$, the carry index $i=i(v)$ is the number of trailing radix digits equal to $d-1$, with $i=w_--1$ for the closing update. Of the $d^{w_-}$ updates, exactly $d^{w_--j}$ have $i\ge j$ for $1\le j<w_-$: there are $d^{w_--j}-1$ ordinary updates and the closing update. Consequently
	\begin{align}
		&\sum_{v=0}^{d^{w_-}-1}(i(v)+1)
		=d^{w_-}+\sum_{j=1}^{w_--1}d^{w_--j}
		\le\frac{d}{d-1}d^{w_-}.
		\label{eq:native-gray-routing-cost}
	\end{align}
	Routing out and back after every update and applying all phase layers therefore costs $O_d(w_-d^{w_-})$ gates and depth $O_d(d^{w_-})$ per basis stage. Routing the basis change $C$, its inverse, and the exceptional terms from~\eqref{eq:synthesis-exceptional-cost} along the line adds $O_d(w_-^3)$ per basis stage and $O_d(w^2d^w2^{-w_-})$ in total, both of which are $O_d(d^w/w)$ since $w=2w_-$, so summing over the $O_d(d^{w_-}/w_-)$ bases gives $O_d(d^w)$ nearest-neighbor gates and $O_d(d^w/w)$ depth for any even-width diagonal. Gathering an arbitrary subset of qudits (extended by the identity $I_d$ on one remaining qudit when its width is odd) into a contiguous interval uses $O(m^2)$ adjacent SWAPs. Substituting this routed diagonal primitive into the uniformly controlled unitaries~\eqref{eq:synthesis-uniform-table}, column preparations $S_v$, and rank-one phases~\eqref{eq:synthesis-rank-one-phase} of Lemma~\ref{lem:qudit-synthesis} then yields $O_d(q^2)$ nearest-neighbor gates and $O_d(q^2/m)$ depth for each diagonal $D$ on at most $2m$ qudits and each unitary $A$ on at most $m$ qudits. Across all $K$ factors, this yields $O_{d,K}(q^2)$ gates and $O_{d,K}(q^2/m)$ depth.
	
	Fix the ordered basis covers, first-occurrence assignments, row reductions, primitive lifts, and Gray sequences independently of the requested matrices. Choose principal phase lifts and deterministic conventions for zero entries and unitary completions. In~\eqref{eq:synthesis-rank-one-phase}, order eigenvalues by principal argument and form each eigenspace basis by applying Gram--Schmidt to projections of the ordered computational basis. These choices are measurable. Keep every zero-angle position and every spectral factor. The schedule is then fixed, and its sample dependence enters only through 1-qudit diagonal gates, while all SUMs, basis changes, SWAPs, and other 1-qudit unitaries are predetermined.
	
	Finally split each adjacent 2-qudit layer by edge parity. A 1-qudit layer fits in one complete $\mathcal P_0$ layer by taking tensor products on its pairs. Assign a fixed number of complete $\mathcal P_0,\mathcal P_1$ cycles to each constructed layer and fill every unused position with the identity. Using $O_{d,K}(q^2/m)$ cycles of $2m-1$ gates each gives a padded gate count of $O_{d,K}(q^2)$. Thus the alternating support pattern and its length are fixed before sampling. The compiled gates preserve all repeated uses of each sample. Reversing the full circuit and taking gate adjoints implements the inverse word with the same padding bounds.
\end{proof}

\begin{corollary}\label{lem:endpoint-cost}
	Every two-block interaction of~\eqref{eq:attachment-chronology} and its adjoint has an exact implementation with $O_d(q^2)$ 2-qudit gates and depth $O_d(q^2/m)=O_d(q^2/\log q)$ on its $2m$ qudits, where $q=d^m$. Its alternating nearest-neighbor brickwork layout and padded length can be fixed before sampling.
\end{corollary}

This follows from Lemma~\ref{lem:native-attachment-synthesis} applied to the $3s=O_d(1)$ factors $D$, $A\otimes I_q$, and $I_q\otimes A$ across the $s$ cells in~\eqref{eq:attachment-chronology}.

\section{The two-block inverse-moment estimate}\label{sec:common-law-endpoint}\label{sec:endpoint}

We construct the two-block interaction used in the clustered star circuit and prove its scalar inverse-moment estimate. Fix the physical local dimension $d\ge2$. The block width is $m$ and the block Hilbert space dimension is $q=d^m$. Each single-block subcircuit $A$ acts on $m$ qudits, and $A\otimes A$ denotes two independent draws from the same distribution. We call the first factor visible and the second hidden because $\Tr_2$ is the partial trace over the second factor.

\begin{proposition}\label{lem:endpoint}\label{lem:endpoint-scalar}
	There are powers $C,S_c$ of $d$, constants $m_0,\kappa_d>0$, and $C_{*,d}<\infty$, depending only on $d$, with the following property. For every $m\ge m_0$, write $q=CS_cq_{\mathrm d}$ and choose probability distributions $\mu_q$ on $\mathrm U(q)$ and $\xi_q$ on the diagonal subgroup of $\mathrm U(q^2)$. Independently sample every local factor from $\mu_q$ and every diagonal from $\xi_q$ in
	\begin{align}
		&W^*=D_{\mathrm{out}}(A_2^{(0)}\otimes A_2^{(1)})D_\theta
		(A_1^{(0)}\otimes A_1^{(1)})D_\alpha\widehat G
		(A_0^{(0)}\otimes A_0^{(1)}),\label{eq:endpoint-forward-word}\\
		&\widehat G=(\widehat A_C^{(0)}\otimes\widehat A_C^{(1)})D_C\cdots(\widehat A_1^{(0)}\otimes\widehat A_1^{(1)})D_1.
		\label{eq:endpoint-preparation-word}
	\end{align}
	For $\beta=\kappa_d q^2\ge1$,
	\begin{align}
		&\sup_{\substack{Y=Y^*,\ \Tr Y=0\\\|Y\|_{\mathrm{HS}}=1}}
		\mathbb E\left[\bigl(q\|\Tr_2(W^*YW)\|_{\mathrm{HS}}^2\bigr)^{-\beta}\right]
		\le e^{C_{*,d}\beta}.
		\label{eq:endpoint-conclusion}
	\end{align}
	In the chronological order of the circuit, the two-block interaction $W$ consists of exactly $s=C+3$ cells, each applying $D$ followed by $A\otimes A$ as in~\eqref{eq:attachment-chronology}. Every diagonal subcircuit $D$ has distribution $\xi_q^\vee$, and every single-block subcircuit $A$ has distribution $\mu_q^\vee$, independently, where $\vee$ denotes pushforward under the adjoint. These distributions have the form
	\begin{align}
		&\nu_q=\operatorname{Haar}(\,\cdot\mid E_q),
		\quad \mu_q=\nu_q*\kappa_q,
		\quad \left\|\frac{d\mu_q}{d\operatorname{Haar}}\right\|_\infty
		\le e^{A_Eq^2},\label{eq:endpoint-law}\\
		&\mu_q^\vee=\kappa_q*\nu_q^\vee=\nu_q^\vee*\kappa_q,
		\quad \left\|\frac{d\xi_q}{d\operatorname{Haar}_{\mathrm{diag}}}\right\|_\infty
		\le e^{A_Dq^2}.
		\label{eq:endpoint-reflected-laws}
	\end{align}
	Here $E_q$ bounds selected block entries and the operator distance from one common unitary center, and we construct these bounds in Section~\ref{sec:endpoint-common-window}. The measure $\kappa_q$ is a smooth central inversion-invariant probability kernel supported within $r_*/\sqrt q$ of the identity, and $\xi_q$ has a single center with independent offsets uniform on a fixed symmetric arc. All constants are independent of $q$, $Y$, the design order, and the accuracy.
\end{proposition}

In~\eqref{eq:endpoint-law}--\eqref{eq:endpoint-reflected-laws}, conditioning on the window $E_q$ and restricting $\xi_q$ to a bounded phase arc remove the poorly spreading Haar tails discussed in Section~\ref{sec:circuit-model}, while convolving with the local kernel $\kappa_q$ restores smoothness on $\mathrm U(q)$ at scale $r_*/\sqrt q$. After establishing the Haar area estimates and coefficient frames in Section~\ref{sec:endpoint-tools}, we construct the common center, window $E_q$, and distributions $\mu_q,\xi_q$ in Section~\ref{sec:endpoint-common-window} so that every preparation unitary controls overlaps between vectors of small Schmidt rank as well as sparse coordinate removals. In Section~\ref{sec:endpoint-input-receiver}, the input local pair then creates an off-diagonal cut whose squared Hilbert--Schmidt norm survives such removals and balances into receiver coefficient maps with controlled Gram and frame bounds. Finally, in Section~\ref{sec:endpoint-phase-integration}, we estimate the resulting Gaussian matrix pencils and integrate successively over $D_\theta$ and $D_{\mathrm{out}}$ to control cancellation in the final partial trace and complete the proof of Proposition~\ref{lem:endpoint}.

\subsection{Haar estimates and coefficient frames}\label{sec:endpoint-tools}

The preparation depends quadratically on either input Haar matrix after the other has been fixed. We therefore use an area estimate that permits quadratic maps and requires a derivative bound only on the measurable subset whose probability is being estimated.

\begin{lemma}\label{lem:endpoint-haar-geometry}
	Let $U$ be Haar distributed in $\mathrm U(h)$, put $d_h=h^2$, and use the Euclidean metric induced by the embedding $X=\sqrt hU$. Let $\Phi:M_h(\mathbb C)\to\mathcal W$ be a real polynomial map of degree at most two, where $\mathcal W$ is a real Euclidean space of dimension at most $2d_h$. Fix $z\in\mathcal W$, $u\ge0$, $a>0$, and an integer $0\le \ell\le d_h$. If $\mathcal A$ is a measurable subset of $\{\|\Phi(U)-z\|\le u\}$ and, at every point of $\mathcal A$, the tangent derivative of $U\mapsto\Phi(U)$ has at least $\ell$ singular values at least $a/\sqrt{d_h}$ in this metric, then
	\begin{align}
		&\Pr[U\in\mathcal A]
		\le\min\{1,C_0^{d_h}(u/a)^\ell\}.
		\label{eq:endpoint-real-haar-area}
	\end{align}
	The constant is independent of the coefficients, center, and parameters.
\end{lemma}

\begin{proof}
	The embedded group has real dimension $d_h$, radius $\sqrt{d_h}$, and Riemannian volume
	\begin{align}
		&V_h=h^{h^2/2}\frac{(2\pi)^{h(h+1)/2}}
		{\prod_{j=1}^h\Gamma(j)},
		\quad 1\le V_h\le C_0^{h^2}.
		\label{eq:endpoint-haar-volume}
	\end{align}
	The fraction is the ordinary Frobenius volume~\cite{zyczkowski2003volume}, and scaling lengths by $\sqrt h$ gives the factor $h^{d_h/2}$. The identity $\prod_j\Gamma(j)=\prod_{k=1}^{h-1}k^{h-k}$ gives the lower bound by replacing every $k$ by $h$. For the upper bound, use
	\begin{align}
		&\frac h2\log h+
		\sum_{k=1}^{h-1}(h-k)\log(h/k)=O(h^2).
		\label{eq:endpoint-haar-volume-estimate}
	\end{align}
	Haar probability is normalized Riemannian volume for this bi-invariant metric.
	
	Choose orthonormal real coordinates in $\mathcal W$, and stack the derivative of $\Phi$ with the derivative of the ambient embedding $X$, which is an isometry on every tangent space. Cauchy--Binet, equivalently the coefficient of $s^\ell$ in $\det(I+sD\Phi^*D\Phi)$, shows that the sum of the squared intrinsic $d_h$-minors using $\ell$ output coordinates and $d_h-\ell$ ambient coordinates is at least $(a/\sqrt{d_h})^{2\ell}$. There are at most $2^{4d_h}$ selections, so one has intrinsic Jacobian at least $2^{-2d_h}(a/\sqrt{d_h})^\ell$. Partition $\mathcal A$ measurably by a maximizing selection, breaking ties in a fixed order.
	
	A fiber of the selected coordinate map satisfies $d_h$ real quadratic unitarity equations $X^*X=hI$, $\ell$ polynomial output equations of degree at most two, and $d_h-\ell$ linear ambient coordinate equations. The unitarity gradients have rank $d_h$ at every unitary point. The nonzero intrinsic Jacobian therefore makes the combined Jacobian in $2d_h$ real ambient variables nonsingular. After complexification, the B\'ezout bound for nonsingular isolated common zeros~\cite{bcss1998complexity} gives at most $2^{d_h+\ell}\le4^{d_h}$ points in each selected nonsingular fiber. This bound remains valid when other components of the same polynomial system have positive dimension.
	
	The selected output coordinates lie in a ball of radius $u$, and the remaining ambient coordinates lie in a ball of radius $\sqrt{d_h}$. The area formula, summed over the coordinate selections, gives
	\begin{align}
		&\operatorname{vol}(\mathcal A)
		\le C_0^{d_h}(\sqrt{d_h}/a)^\ell
		\operatorname{vol}(B_\ell(u))
		\operatorname{vol}(B_{d_h-\ell}(\sqrt{d_h}))
		\le C_1^{d_h}(u/a)^\ell.
		\label{eq:endpoint-haar-quadratic-volume}
	\end{align}
	The dimension factor in the ball volume formula is bounded by
	\begin{align}
		&\left(\frac {d_h}\ell\right)^{\ell/2}
		\left(\frac {d_h}{d_h-\ell}\right)^{(d_h-\ell)/2}
		\le2^{d_h/2},
		\label{eq:endpoint-haar-ball-dimensions}
	\end{align}
	with 0-dimensional factors interpreted as one. Division by $V_h\ge1$ proves~\eqref{eq:endpoint-real-haar-area}. The selected Jacobian is bounded below on each part of $\mathcal A$, so the area formula counts only the nonsingular portions of the fibers.
\end{proof}

The output space of a projected preparation can have dimension larger than $2q^2$. The following consequence reduces that dimension by an auxiliary Gaussian map while keeping the derivative hypothesis on the original measurable subset.

\begin{corollary}\label{cor:endpoint-two-haar-area}
	Let $H_A,H_B$ be independent Haar matrices in $\mathrm U(q)$, and let $F(H_A,H_B)$ take values in a finite-dimensional real Hilbert space. Suppose that, after either factor is fixed, $F$ is a real polynomial of degree at most two in the entries of the other factor. Let $\mathcal A\subset\{\|F\|\le u\}$ be measurable. Assume that, at every point of $\mathcal A$, at least one of the two factor derivatives has $\ell$ singular values at least $a/q$, measured in the embedding $\sqrt qH_A$ or $\sqrt qH_B$, where $1\le \ell\le q^2$. Then, for all sufficiently large $q$,
	\begin{align}
		&\Pr[(H_A,H_B)\in\mathcal A]
		\le\min\{1,C^{q^2}(u/a)^\ell\}.
		\label{eq:endpoint-two-haar-area}
	\end{align}
	The bound is uniform in the output dimension, coefficients, and measurable choices of the active factor and its derivative subspace.
\end{corollary}

\begin{proof}
	Introduce an independent Gaussian linear map $R$ from the output space into $\mathbb R^{2q^2}$, with entries of variance $1/(2q^2)$. At each point of $\mathcal A$, choose measurably an active factor and an $\ell$-dimensional subspace $V$ of the image of the active factor's derivative corresponding to the stated singular values. For every fixed $V$, there is an absolute $c_G>0$ for which
	\begin{align}
		&\Pr_R\!\left[s_{\min}(R|_{V})\ge c_G\right]
		\ge\frac34,
		\quad
		\Pr_R[\|RF\|\le2\|F\|]\ge\frac34.
		\label{eq:endpoint-gaussian-output-events}
	\end{align}
	For the first estimate, an $\varepsilon$-net on the unit sphere and Gaussian norm tails bound the operator norm from above, and a finer net gives a uniform positive lower bound on the smallest singular value. The target dimension $2q^2$ is at least twice the dimension of $V$, so the lower tail exponent dominates the net cardinality. The second estimate follows from $\mathbb E_R\|RF\|^2=\|F\|^2$. The two events hold jointly with probability at least $1/2$.
	
	Fubini therefore bounds $\Pr[\mathcal A]$ by twice the average, over $R$, of the probability of the corresponding good subset. Split this subset according to the active factor, and for each fixed $R$, condition on the other Haar matrix. The resulting polynomial map $RF$ has degree at most two, norm at most $2u$ on the good subset, and at least $\ell$ derivative singular values at least $c_Ga/q$ on each piece. Lemma~\ref{lem:endpoint-haar-geometry} therefore applies to that subset and yields~\eqref{eq:endpoint-two-haar-area} after summing the two factor choices and absorbing absolute constants. The active factor and tangent subspace only determine measurable subsets, while the derivative used in the area formula is the derivative of $RF$, without differentiating these choices.
\end{proof}

Put $n_0=\lfloor q_{\mathrm d}/10^3\rfloor$. We use one fixed matrix $U_0\in\mathrm U(q_{\mathrm d})$ such that $U_0$ and $U_0^*$ satisfy the estimates below. For a coordinate set $\mathcal J$, $R_{\mathcal J}$ means restriction to $\mathcal J$ followed by projection perpendicular to its constant vector. Define
\begin{align}
	&g_{ij}(h)=\sqrt{q_{\mathrm d}}\left(U_{0,hi}\overline{U}_{0,hj}-
	\frac{\delta_{ij}}{q_{\mathrm d}}\right).
	\label{eq:endpoint-data-centered-columns}
\end{align}

\begin{lemma}\label{lem:endpoint-mixers}
	There are constants $a_0,\kappa_0>0$ and $K,C_6<\infty$ such that, for every sufficiently large $q_{\mathrm d}$, a common $U_0,U_0^*$ can be chosen so that for every $x\in\mathbb C^{q_{\mathrm d}}$ with $|\supp x|\le n_0$, every $i\in[q_{\mathrm d}]$, every $\mathcal I,\mathcal J\subset[q_{\mathrm d}]$ with $s:=|\mathcal I|\le n_0$ and $|\mathcal J|\ge q_{\mathrm d}/8$, and every injection $j\mapsto i_j$ on $\mathcal I$ with $G_{\mathrm{inj}}=(g_{i_jj})_{j\in\mathcal I}$,
	\begin{align}
		&\|P_{\mathcal J}U_0x\|\ge\kappa_0\|x\|,
		\qquad \mathrm{Gram}(R_{\mathcal J}g_{ij}:j\in\mathcal I)\ge a_0^2I,
		\label{eq:endpoint-centered-columns}\\
		&\Tr[(G_{\mathrm{inj}}G_{\mathrm{inj}}^*)^2]\le Ks,
		\qquad q_{\mathrm d}^2\sum_h|U_{0,hi}|^6\le C_6.
		\label{eq:endpoint-all-injections}
	\end{align}
	The same conclusions hold after replacing $U_0$ by $U_0^*$. In particular, consider normalized arrays $w_{a,bj,i}$ indexed by subsets $\mathcal I_b\subset[q_{\mathrm d}]$ with $|\mathcal I_b|\le n_0$, $\sum_{a,i}|w_{a,bj,i}|^2=1$, and $\sum_{b,j}|w_{a,bj,i}|^2\le M$ with $M\ge1$. The matrices $E_{bj}[(a,b',h),(a',i)]=\delta_{aa'}\delta_{bb'}w_{a,bj,i}g_{ij}(h)$ have Gram matrix at least $a_0^2I_k$, individual squared Hilbert--Schmidt norms at most $K$, and left and right frame operators satisfying $\Tr[(\sum_{b,j}E_{bj}E_{bj}^*)^2]$, $\Tr[(\sum_{b,j}E_{bj}^*E_{bj})^2]\le KMk$, where $k=\sum_b|\mathcal I_b|$. The Gram conclusion also holds after any hidden restriction of at least $q_{\mathrm d}/8$ coordinates and its corresponding centering.
\end{lemma}

\begin{proof}
	For Haar $U_0$, a given sparse unit vector $x$ and set of $\lceil q_{\mathrm d}/8\rceil$ rows give a beta-distributed squared projected norm. Normalizing independent exponential coordinates and integrating its density gives
	\begin{align}
		&\Pr[\|P_{\mathcal J}U_0x\|\le u]\le(8eu^2)^{\lceil q_{\mathrm d}/8\rceil}.
		\label{eq:endpoint-sparse-mixer-tail}
	\end{align}
	A $\kappa_0$-net of a complex sphere on $n_0$ coordinates has at most $(1+2/\kappa_0)^{2n_0}$ points. Taking a union bound over supports and row restrictions bounds the failure probability by
	\begin{align}
		&2^{q_{\mathrm d}}(eq_{\mathrm d}/n_0)^{n_0}(1+2/\kappa_0)^{2n_0}
		(32e\kappa_0^2)^{\lceil q_{\mathrm d}/8\rceil}\le e^{-cq_{\mathrm d}}
		\label{eq:endpoint-sparse-mixer-net}
	\end{align}
	for one sufficiently small $\kappa_0$. Padding supports and restricting row sets proves the first conclusion.
	
	For the centered lower bound, fix $i$ and condition on $U_{0,i}=u$. Choose small constants $\tau_0,\ell_0>0$ and a large constant $M_0$. With failure probability at most $e^{-cq_{\mathrm d}}$, at most $q_{\mathrm d}/16$ coordinates fail $\tau_0\le\sqrt{q_{\mathrm d}}|u_h|\le M_0$, and every interval of length $\ell_0$ contains at most $q_{\mathrm d}/64$ values $q_{\mathrm d}|u_h|^2$ on good coordinates. Indeed, write $|u_h|^2=E_h/\sum_aE_a$ for independent exponential variables. The sum lies between $q_{\mathrm d}/2$ and $2q_{\mathrm d}$ with exponential probability. When each independent coordinate $E_h$ falls in a bad set of probability $p_0$, at least $s$ coordinates do so with probability at most $\binom{q_{\mathrm d}}s p_0^s\le(eq_{\mathrm d}p_0/s)^s$. On the sum event, an interval of length $\ell_0$ in the normalized values pulls back into an exponential interval of length at most $2\ell_0$. A fixed finite grid covers all such intervals on the range of good coordinates, and the exponential density is at most one, so the same count bound establishes the interval property after decreasing $\ell_0$.
	
	Every allowed row set contains a subset $\mathcal J_0$ of $m_0=\lfloor q_{\mathrm d}/16\rfloor$ good coordinates. Restricting a constant approximation shows that $R_{\mathcal J_0}$ is a contraction of $R_{\mathcal J}$. Put $D_0=P_{\mathcal J_0}\operatorname{diag}(\sqrt{q_{\mathrm d}}\,u)$ and $H_0=Q_{\mathcal J_0}D_0$, where $Q_{\mathcal J_0}$ removes constants. If $\bar y$ is the mean of $y_h=q_{\mathrm d}|u_h|^2$ on $\mathcal J_0$, the interval property yields
	\begin{align}
		&\|H_0\overline u\|^2=\frac1{q_{\mathrm d}}\sum_{h\in\mathcal J_0}(y_h-\bar y)^2\ge d_0^2
		\label{eq:endpoint-centered-diagonal-column}
	\end{align}
	for a fixed $d_0>0$. On $\overline u^\perp$, the operator $H_0$ has at least $m_0-2$ singular values at least $\tau_0$, as seen by restricting to vectors supported on $\mathcal J_0$, perpendicular to $\overline u$, and with $D_0v$ perpendicular to constants.
	
	For a fixed unit coefficient vector $x$ on $\mathcal I$, put $w_\perp=\|x_{\mathcal I\setminus\{i\}}\|$. Conditional on $u$, the remaining column combination divided by $w_\perp$ is uniform on the complex sphere of $\overline u^\perp$, whose first $m_0-2$ coordinates have density at most $(q_{\mathrm d}-1)^{m_0-2}/\pi^{m_0-2}$. Projecting onto the preceding singular directions and using the complex ball volume gives, uniformly in the offset from the diagonal column and for $\epsilon_0=\min(1/2,d_0/(4M_0))$,
	\begin{align}
		&\Pr\left[\left\|\sum_{j\in\mathcal I}x_jR_{\mathcal J_0}g_{ij}\right\|\le r\;\middle|\; U_{0,i}\right]
		\le(Br/(\tau_0\epsilon_0))^{2(m_0-2)},\quad w_\perp\ge\epsilon_0.
		\label{eq:endpoint-centered-affine-tail}
	\end{align}
	For $w_\perp<\epsilon_0$, the diagonal contribution in~\eqref{eq:endpoint-centered-diagonal-column} and the bound $\|H_0\|\le M_0$ give norm at least $d_0/2$. Taking nets of mesh $r/(2M_0)$ and applying a union bound over $\mathcal I$ and $\mathcal J_0$ costs at most $(eq_{\mathrm d}/n_0)^{n_0}2^{q_{\mathrm d}}(1+4M_0/r)^{2n_0}(Br/(\tau_0\epsilon_0))^{2(m_0-2)}$. Since $2n_0\le q_{\mathrm d}/500$ and $2(m_0-2)\ge q_{\mathrm d}/16$ for large $q_{\mathrm d}$, a small fixed $r=2a_0$ makes this bound at most $e^{-2q_{\mathrm d}}$, and taking a union bound over $i$ proves the conclusion for centered columns.
	
	For injections, the row moment identity
	\begin{align}
		&\mathbb E\prod_j|u_j|^{2b_j}
		=\frac{\prod_jb_j!}{q_{\mathrm d}(q_{\mathrm d}+1)\cdots(q_{\mathrm d}+\sum_jb_j-1)},
		\label{eq:endpoint-haar-row-moments}\\
		&\mathbb E\Tr[(G_{\mathrm{inj}}G_{\mathrm{inj}}^*)^2]\le Bs
		\label{eq:endpoint-injection-expectation}
	\end{align}
	follows because $\mathbb E\|g_{ij}\|^4\le24$ and, for $i\ne a$ and $j\ne b$, $\mathbb E|\langle g_{ij},g_{ab}\rangle|^2\le B/q_{\mathrm d}$. To verify the index coincidences, expand the inner product as $q_{\mathrm d}\sum_h\overline{U}_{0,hi}U_{0,hj}U_{0,ha}\overline{U}_{0,hb}-\delta_{ij}\delta_{ab}$. A column index occurring once can be conditioned on the other at most three columns, so its conditional second moment is at most the squared norm of the coefficient vector divided by $q_{\mathrm d}-3$, and the row identity makes that squared norm's expectation $O(q_{\mathrm d}^{-2})$. In the remaining off-diagonal case $(a,b)=(j,i)$, condition on $u=U_{0,i}$ and write $U_{0,j}=Wv$, where $v$ is a sphere vector in dimension $q_{\mathrm d}-1$. The term is then $q_{\mathrm d}v^TBv$ with $\|B\|_{\mathrm{HS}}^2\le\sum_h|u_h|^4$ and $\mathbb E|v^TBv|^2\le2\|B\|_{\mathrm{HS}}^2/[(q_{\mathrm d}-1)q_{\mathrm d}]$. For two distinct diagonal pairs, the conditional variance is at most $q_{\mathrm d}\sum_h|u_h|^4/(q_{\mathrm d}-1)$ and the centered conditional mean is $(1-q_{\mathrm d}\sum_h|u_h|^4)/(q_{\mathrm d}-1)$, establishing~\eqref{eq:endpoint-injection-expectation}.
	
	By Hilbert--Schmidt Haar concentration~\cite{Meckes2019}, an $L_f$-Lipschitz real function has either tail about its mean bounded by $\exp[-q_{\mathrm d}u^2/(12L_f^2)]$. On the event that every entry has modulus at most $L_0/\sqrt{q_{\mathrm d}}$ with $L_0^2=C_0\log q_{\mathrm d}$, the Schatten 4-norm $(\Tr[(G_{\mathrm{inj}}G_{\mathrm{inj}}^*)^2])^{1/4}$ is $2L_0$-Lipschitz and extends with the same Lipschitz constant. Markov's inequality in~\eqref{eq:endpoint-injection-expectation} and concentration bound its mean by a constant multiple of $s^{1/4}+L_0/\sqrt{q_{\mathrm d}}$, so exceeding a sufficiently large constant multiple of $s^{1/4}$ has probability at most $\exp[-cq_{\mathrm d}\sqrt s/\log q_{\mathrm d}]$. There are at most $q_{\mathrm d}^{2s}$ injections of size $s$, and $2s\log q_{\mathrm d}=o(q_{\mathrm d}\sqrt s/\log q_{\mathrm d})$ uniformly for $1\le s\le q_{\mathrm d}/10^3$, so their summed failure probabilities tend to zero with the maximum entry event counted once, giving~\eqref{eq:endpoint-all-injections}. Finally, $q_{\mathrm d}^{1/3}\|U_{0,i}\|_6$ is $q_{\mathrm d}^{1/3}$-Lipschitz with mean at most $6^{1/6}$ by~\eqref{eq:endpoint-haar-row-moments}, so a given upward deviation has probability at most $e^{-cq_{\mathrm d}^{1/3}}$ and taking a union bound over columns proves the second bound in~\eqref{eq:endpoint-all-injections}. Haar invariance under the adjoint permits a common choice for $U_0$ and $U_0^*$.
	
	For the direct-sum Gram bound, apply~\eqref{eq:endpoint-centered-columns} for each $(a,i)$ and sum using the unit squared column norms. For the left frame, fix $b$ and divide the weight array with columns $(b,j)$ and rows $(a,i)$ by $M\ge1$ to make it substochastic. Completing its row and column deficits to a doubly stochastic matrix, applying the matching decomposition, and restricting back express the original weights as $M$ times a convex combination of partial injections of average size $|\mathcal I_b|/M$. Each partial injection splits by $a$ into injections with distinct hidden indices, so~\eqref{eq:endpoint-all-injections}, orthogonal direct sums, and convexity of $X\mapsto\Tr(X^2)$ give $KM|\mathcal I_b|$ for block $b$. Summing over the orthogonal $b$-blocks gives $KMk$.
	
	The right frame permits repeated $j$. Put $H_j=q_{\mathrm d}U_0^*\operatorname{diag}(|U_{0,j}|^2)U_0$. For each $a$, let $K_j^a$ be the positive matrix formed by summing the weight outer products over $b$, with diagonal $w_{j,i}$ satisfying $\sum_jw_{j,i}\le M$. The uncentered right frame is $\sum_jH_j\circ K_j^a$, and Hölder's inequality together with~\eqref{eq:endpoint-all-injections} and weighted Cauchy--Schwarz gives
	\begin{align}
		&\sum_{i'}|(H_j)_{ii'}|^2=q_{\mathrm d}^2\sum_h|U_{0,hi}|^2|U_{0,hj}|^4\le C_6,
		\label{eq:endpoint-right-row-sixth}\\
		&\left|\sum_j(H_j)_{ii'}(K_j^a)_{ii'}\right|^2
		\le M\sum_j|(H_j)_{ii'}|^2\sqrt{w_{j,i}w_{j,i'}}.
		\label{eq:endpoint-right-frame-cauchy}
	\end{align}
	The nonnegative symmetric matrix $(|(H_j)_{ii'}|^2)_{ii'}$ has operator norm at most $C_6$ by its row sums, so summing~\eqref{eq:endpoint-right-frame-cauchy} gives $MC_6\sum_{a,j,i}w_{j,i}=MC_6k$. Centering decreases the positive right frame, and the individual bounds follow from the centered Gram vectors and the fourth column moments implied by~\eqref{eq:endpoint-all-injections}.
\end{proof}

\subsection{The common center and local distributions}\label{sec:endpoint-common-window}

For a unitary $E$ on two equal factors, define $\mathcal A_\ell(E)$ to be the supremum of $|\langle y,Ex\rangle|$ over unit vectors $x,y$ of Schmidt rank $\mathrm{SR}(x),\mathrm{SR}(y)$ at most $\ell$ across the two factors, meaning sums of at most $\ell$ tensor products. We construct a center whose preparation has both a small value of $\mathcal A_\ell$ and a separate sparse-coordinate bound. To use this same center at every step, we store a finite list of target operations in its matrix blocks and select them by alternating the center with diagonal controls. The selector and cyclic factors below organize this selection within the original local Hilbert spaces.

\begin{lemma}\label{lem:endpoint-common-center}
	There exist powers $C,S_c$ of $d$ and constants $\rho,\eta_{\mathrm{in}},\eta,\alpha_0>0$, depending only on $d$, such that for all sufficiently large $q_{\mathrm d}$ and $q=CS_cq_{\mathrm d}$, there are centers $K_q=(W_CS_C)\otimes K_0\in\mathrm U(q)$ and diagonal $\Delta_q\in\mathrm U(q^2)$ satisfying:
	\begin{align}
		&\mathcal A_{\lfloor\rho q\rfloor}(G)\le1/8,
		\qquad \sup_{\substack{\|x\|=1,\ \mathrm{SR}(x)\le\lfloor\rho q\rfloor\\|\Omega|\le\eta_{\mathrm{in}}q^2}}
		\|P_\Omega Gx\| < 1/4
		\label{eq:endpoint-actual-preparation-bounds}
	\end{align}
	for every $G=(A_1^{(0)}\otimes A_1^{(1)})D_\alpha\widehat G$ whose local and diagonal factors lie within operator distance $\eta$ of $K_q$ and $\Delta_q$. Moreover, for $\widetilde K_q=W_C\otimes K_0$, an orientation of outer-sector pairs equips every pair of input sectors in $[C]\times[S_c]$ with a common receiving sector on which both $q_{\mathrm d}\times q_{\mathrm d}$ submatrices are scalar multiples, of magnitude at least $\alpha_0$, of the same matrix $U_0$ or $U_0^*$ from Lemma~\ref{lem:endpoint-mixers}.
\end{lemma}

\begin{proof}
	\medskip\noindent\emph{Auxiliary selector matrix and target synthesis.} To construct this common center, we embed $U_0$ and the finite list of target unitaries $W_j$ into the off-diagonal blocks of a Hermitian matrix $H$ and set $K_0=e^{i\tau H}$ in~\eqref{eq:endpoint-dense-compiler}. Diagonal sign averaging then isolates any chosen edge of $H$ to synthesize the target operations, while the auxiliary columns ensure that every pair of input sectors shares a $U_0$-labeled path. Choose fixed powers $a_c\ge8$ and $r_c+1$ of $d$, with $r_c$ sufficiently large for the finite target list specified below, and a power $m_c>(r_c-1)(a_c-1)$. Put $S_c=a_cm_c(r_c+1)$. The left auxiliary indices are $(u,s)\in\mathbb Z_{a_c}\times\mathbb Z_{m_c}$, and the right indices are $(v,k,l)\in[r_c]\times\mathbb Z_{a_c}\times\mathbb Z_{m_c}$. Distinguish rows $0,1,2$ and write $\mathcal B=\{3,\ldots,a_c-1\}$. For a target $T_j=W_j\Lambda_jW_j^*$, assign labels $W_{uv}\in\mathrm U(q_{\mathrm d})$ to the base bipartite graph as follows. For each distinguished row $h\in\{0,1,2\}$, an exception column has $I$ in row $h$ and all rows in $\mathcal B$, and $U_0$ in the other distinguished rows. A tester column for an unordered pair $b,b'\in\mathcal B$, allowing repetitions, has $U_0$ in the distinguished rows and in $b,b'$, and $I$ elsewhere. A target column has $W_j$ in row $3$, $U_0$ in the distinguished rows, and $I$ in the other rows of $\mathcal B$, and unused columns have $U_0$ in the distinguished rows and $I$ in $\mathcal B$.

Every column has at least two $I$-rows in $\mathcal B$, every column pair shares a distinguished $U_0$-row, and every row pair shares a tester $U_0$-column. The $I$-edges form a connected graph because the exception columns join all rows of $\mathcal B$ to each distinguished row and every other column has an $I$-edge into $\mathcal B$. With $\omega_a=e^{2\pi i/a}$ and the bipartition sign $Z=\operatorname{diag}(I,-I)$, define
\begin{align}
	&\begin{aligned}
		&T_{(u,s),(v,k,l)}=\lambda\omega_{a_c}^{uk}\omega_{m_c}^{s(l+vu)}W_{uv},
		\quad \lambda=(a_cm_cr_c)^{-1/2},
		\quad TT^*=I,\\
		&H=\begin{pmatrix}0&T\\T^*&0\end{pmatrix},
		\quad H^3=H,
		\quad ZK_0Z=K_0^*,
		\quad K_0ZK_0Z=I,\\
		&K_0=e^{i\tau H}=I+(\cos\tau-1)H^2+i\sin\tau H.
	\end{aligned}
	\label{eq:endpoint-dense-compiler}
\end{align}
Summing over $k$ and $l$ proves $TT^*=I$. For $v'\ne v$, choose $l'=l+(v-v')u_0$ modulo $m_c$. The $s$-sum then selects $u=u_0$, since $|(v-v')(u-u_0)|<m_c$, and gives
\begin{align}
	&(T^*T)_{(v',k',l'),(v,k,l)}
	=\frac{\omega_{a_c}^{u_0(k-k')}}{a_cr_c}W_{u_0v'}^*W_{u_0v}.
	\label{eq:endpoint-dense-right-block}
\end{align}
Consequently every two input auxiliary sectors have a common output with submatrices $\alpha U_0^\epsilon,\alpha'U_0^\epsilon$, where $\epsilon\in\{1,-1\}$ and both scalars are nonzero. For two left inputs, use a common tester column, and for two right inputs, use a common distinguished row. For a left row $u$ and a right column $v$, choose $u_0\in\mathcal B\setminus\{u\}$ with $W_{u_0v}=I$ and then a tester $v'$ carrying $U_0$ at both $u$ and $u_0$. Eq.~\eqref{eq:endpoint-dense-right-block} gives $U_0^*$ from the right input and the cross-part block gives $U_0^*$ from the left, with scalar magnitudes $(1-\cos\tau)/(a_cr_c)$ and $\sin\tau/\sqrt{a_cm_cr_c}$, respectively.

We next realize the finite target list using this same matrix. Average $RHR$ over diagonal auxiliary sign matrices $R$ with equal endpoint signs on one selected edge so that every other edge cancels, and duplicate the list to a common even length $M_0$. Put $\tau=\pi/(2\lambda M_0\ell_c)$. The first-order terms in one averaging cycle match those of the isolated-edge exponential with error $O(\ell_c^{-2})$, so telescoping over $\ell_c$ unitary cycles gives $O(\ell_c^{-1})$ error uniformly in all stored matrices. Diagonal endpoint phases turn the isolated-edge rotation by $\pi/2$ into its labeled transposition, and connectedness of the lifted $I$-edge graph generates every sector permutation. Combining a $W_j$-labeled transposition with its $I$-labeled transposition gives $\operatorname{diag}(W_j,W_j^*)$ on the endpoints, conjugating $\operatorname{diag}(\Lambda_j,I)$ gives $\operatorname{diag}(T_j,I)$, and sector permutations move this operation to each sector to produce $I_{S_c}\otimes T_j$. Identity factors $K_0ZK_0Z=I$ in~\eqref{eq:endpoint-dense-compiler} pad the words, which refer to ordered products of unitary factors as introduced before Lemma~\ref{lem:native-attachment-synthesis}, to a common even length. Running each factor's word while the other acts as the identity then yields a paired word of length $M_c$ built entirely from $K_0\otimes K_0$ and diagonals.

This approximation also controls every microscopic cut. A partial isolated-edge word consists of complete averaging cycles and at most two incomplete cycles: the former approximate a partial isolated-edge evolution within $O(\ell_c^{-1})$, and the latter differ from the identity by at most $M_0\tau=O(\ell_c^{-1})$ after keeping their exposed diagonal signs. Fixing the identity routes and the edge for each subword before choosing its target ensures that every prefix or suffix of that subword is uniformly $O(\ell_c^{-1})$-close to a local operation depending only on that subword's target. Since a partial identity factor $K_0ZK_0Z=I$ contains at most one uncancelled $K_0$, an unrelated Haar target stored elsewhere in $K_0$ never enters the comparison operation at a cut.

\medskip\noindent\emph{Ideal cyclic word and sparse compression.} To estimate the ideal word, put $U_{0,A}=U_0\otimes I$ and $U_{0,B}=I\otimes U_0$. The sparse uncertainty bound in Lemma~\ref{lem:endpoint-mixers} gives $\|P_{\mathcal I}U_0P_{\mathcal I'}\|\le a<1$ for $|\mathcal I|,|\mathcal I'|\le n_0$. For arbitrary preceding phases, at least one of $x$, $U_{0,A}D_0x$, $U_{0,B}D_1U_{0,A}D_0x$, $U_{0,A}D_2U_{0,B}D_1U_{0,A}D_0x$ has $cq_{\mathrm d}^2$ coordinates of magnitude at least $c'/q_{\mathrm d}$. Indeed, suppose all four vectors could be truncated to $s_0=\lfloor n_0(n_0+1)/4\rfloor$ coordinates within a sufficiently small fixed error $\varepsilon_0$. Declaring a column exceptional when either truncation uses more than $n_0$ entries and applying $P_{\mathcal I'}+U_0^*P_{\mathcal I}U_0\le(1+a)I$ on the remaining columns would concentrate the first pair outside error $\varepsilon_1$ on at most $n_0/2$ common columns, and the last pair on at most $n_0/2$ other columns. The middle multiplication would then force $\sqrt{1-\varepsilon_1^2}\le a+\varepsilon_1$, a contradiction for small $\varepsilon_1$, whereas if fewer than $s_0$ entries exceeded $\varepsilon_0/q_{\mathrm d}$, removing them would leave error at most $\varepsilon_0$.

With four independent full diagonal phase factors, the first spreading stage depends only on preceding diagonal factors. Conditioning on all diagonal factors except the next one, a norm error $u$ forces at least half of the substantial coordinates to hit disks of radius $O(u/q_{\mathrm d})$, and a uniform circle hits each disk independently with probability at most $Bu$. Taking a union bound over these coordinate choices and the four stages gives
\begin{align}
	&\Pr[\|D_3U_{0,A}D_2U_{0,B}D_1U_{0,A}D_0x-y\|\le u]
	\le\min\{1,(Bu)^{cq_{\mathrm d}^2}\},
	\label{eq:endpoint-cyclic-seed}
\end{align}
uniformly after arbitrary independent surrounding operations. Netting both singular-vector isometries in operator norm and the vector of singular values in Euclidean norm so that each error costs its mesh in Hilbert--Schmidt norm gives a $\delta$-net of unit rank-$\ell$ matrices of cardinality at most $(B/\delta)^{5q_{\mathrm d}\ell}$. Two nets with sufficiently small fixed rank fractions give an overlap bound $\sigma_0<1$ except with probability $e^{-cq_{\mathrm d}^2}$.

For a Haar-random target unitary $U_{\mathrm{tar}}\in\mathrm U(q_{\mathrm d})$, two subwords $E_1,E_2$ independent of $U_{\mathrm{tar}}$ and with overlap at most $\sigma$ amplify this estimate. Viewing $E_1x$ and $E_2^*y$ as $q_{\mathrm d}\times q_{\mathrm d}$ matrices $X_1$ and $Y_1$, splitting their top-$\ell$ parts $X_{1,0},Y_{1,0}$, of norm at most $\sigma$, from their tails $X_{1,1},Y_{1,1}$, of operator norm at most $(\ell+1)^{-1/2}$, gives
\begin{align}
	&\begin{aligned}
		&\langle Y_1,U_{\mathrm{tar}}X_1\rangle
		=\langle Y_{1,0},U_{\mathrm{tar}}X_{1,0}\rangle+\langle Y_1,U_{\mathrm{tar}}X_{1,1}\rangle+\langle Y_{1,1},U_{\mathrm{tar}}X_{1,0}\rangle,\\
		&\Pr[\text{one remainder exceeds }\varepsilon/4]
		\le8e^{-cq_{\mathrm d}(\ell+1)\varepsilon^2},
		\quad \sigma_j=\frac{\sigma_{j-1}+\sigma_{j-1}^2}{2}.
	\end{aligned}
	\label{eq:endpoint-cyclic-amplification}
\end{align}
Here $|\langle Y_{1,0},U_{\mathrm{tar}}X_{1,0}\rangle|\le\sigma^2$, and each remainder is a mean-zero Haar linear functional with coefficient norm at most $(\ell+1)^{-1/2}$, so Haar concentration~\cite{Meckes2019} yields the tail bound. Taking nets of smaller rank and $\varepsilon=(\sigma-\sigma^2)/2$ gives $\sigma^2+\varepsilon=\sigma_j$ uniformly, so a fixed depth $k$ achieves $\sigma_k\le1/32$, $\sigma_{k-1}\le1/16$, and a positive rank fraction $\rho_k$.

Choose cyclic symbols $f_i\in\{I,U_0,U_{\mathrm{tar}}\}$ and $g_i\in\{I,U_0\}$ of length $n_{\mathrm{seq}}$ so that every interval of length $L_0=\lfloor n_{\mathrm{seq}}/8^k\rfloor$ contains a $U_{\mathrm{tar}}$ and the consecutive pattern $(U_0,I),(I,U_0),(U_0,I)$ with the next diagonal factor still inside the interval. For independent uniform symbols, disjoint four-position blocks each carry the pattern with probability $1/216$, so taking a union bound over intervals and offsets bounds the failure probability by
\begin{align}
	&n_{\mathrm{seq}}^2\left(e^{-L_0/3}+e^{-\lfloor L_0/4\rfloor/216}\right)<1
	\label{eq:endpoint-symbolic-existence}
\end{align}
for all sufficiently large $n_{\mathrm{seq}}$. Parsing an interval bounded by diagonal draws at a fresh $U_{\mathrm{tar},j}$ in its middle quarter via $W(l,u)=W(j+1,u)L_jW(l,j)$ produces two subintervals of length at least one eighth of the original length, and iterating $k$ times leaves intervals containing the four-diagonal seed. Since distinct nodes use distinct target occurrences and disjoint diagonal phase factors, conditioning on the two subwords preserves the pivot Haar distribution, and the seed and amplification estimates hold simultaneously across all cyclic cuts and subintervals since their count is fixed independently of $q_{\mathrm d}$.

Fix in order the depth $k$, a threshold $N_{\mathrm{seq}}$ satisfying~\eqref{eq:endpoint-symbolic-existence}, the target capacity $dN_{\mathrm{seq}}+1$, the base bipartite graph, and all error allowances, and then choose $\ell_c$ and determine $M_c$. Let $C$ be the smallest power of $d$ with $C\ge N_{\mathrm{seq}}M_c$ that also meets the orientation threshold below, increasing $N_{\mathrm{seq}}$ first if needed, and set $n_{\mathrm{seq}}=\lfloor C/M_c\rfloor\in[N_{\mathrm{seq}},dN_{\mathrm{seq}})$ and $r_{\mathrm{seq}}=C-n_{\mathrm{seq}}M_c<M_c$. Only then choose the symbol sequence and its targets, padding with identity factors $K_0ZK_0Z=I$ and, if $r_{\mathrm{seq}}$ is odd, one $K_0\otimes K_0$.

Write $\mathbb C^q=\mathbb C^C\otimes\mathbb C^{S_c}\otimes\mathbb C^{q_{\mathrm d}}$ and expand the subwords and their independent macro diagonal phase factors into $C$ diagonal factors $Q_{a,\delta}$ for every relative outer offset $\delta$. With $S_C|a\rangle=|a+1\rangle$ and the diagonal $\Delta_q|_{(a,b)}=Q_{a,b-a}$, the product $[(S_C\otimes K_0)^{\otimes 2}\Delta_q]^C$ ensures that every outer sector visits every diagonal factor once. A microscopic cyclic cut splits only a local subword, so separating merged diagonal factors and removing the exact local endpoint products preserves the Schmidt-rank classes and leaves all $n_{\mathrm{seq}}$ macro diagonal factors and $n_{\mathrm{seq}}-1$ complete ideal targets. Approximating the kept left endpoint by the local operation for that subword's target makes a root pivot distinct from that target independent of the comparison suffix and subword.

For the sparse output bound, let $S_c$ be the auxiliary multiplicity on the first factor and split a depth-$(k-1)$ subword's output matrix into a top-$\ell$ part of norm at most $1/16$ and a tail $M_1$ of operator norm at most $(\ell+1)^{-1/2}$ whose rows are partitioned into $S_c$ blocks. Haar twirling on a fresh pivot unitary in $\mathrm U(q_{\mathrm d})$ gives $I/q_{\mathrm d}\otimes T_1$ with $\|T_1\|\le S_c/(\ell+1)$ by Cauchy--Schwarz on those row blocks, so for any rank-$h$ output mask and arbitrary independent suffix the tail norm $f$ satisfies
\begin{align}
	&\mathbb Ef\le\sqrt{\frac{hS_c}{q_{\mathrm d}(\ell+1)}},
	\quad \mathrm{Lip}(f)\le\sqrt{\frac{S_c}{\ell+1}},
	\quad \Pr[f>\mathbb Ef+u]\le e^{-q_{\mathrm d}(\ell+1)u^2/(12S_c)}.
	\label{eq:endpoint-sparse-pivot}
\end{align}
Choosing a constant fraction of masked coordinates with mean at most $1/64$ and mask entropy below one quarter of the concentration exponent at $u=1/64$, together with a smaller input rank fraction bounding the low-rank net entropy and a $1/64$ input net, gives sparse compression at most $1/16+3/64=7/64$ uniformly across the finitely many suffixes. Since projection onto local auxiliary or outer sectors does not increase Schmidt rank and Cauchy--Schwarz sums overlaps across sectors without dimension factors, both bounds hold for arbitrary coherent inputs.

\medskip\noindent\emph{Perturbation bounds and sector orientation.} Choose $W_C=I+(e^{i\delta_C}-1)|C^{-1/2}\mathbf1\rangle\langle C^{-1/2}\mathbf1|$ with a sufficiently small $\delta_C\ne0$, so every entry of $W_C$ is nonzero, and put $K_q=(W_CS_C)\otimes K_0$. With $\zeta=\|W_C-I\|$, $\eta=1/(48C)$, and $O(\ell_c^{-1})$ bounds on the complete word and boundary errors $e_c,e_b$, we may choose parameters so that for $G=(A_1^{(0)}\otimes A_1^{(1)})D_\alpha\widehat G$ and suitable constants $\rho,\eta_{\mathrm{in}}>0$,
\begin{align}
	&\begin{aligned}
		&e_c+e_b+2\|K_0-I\|\le1/64,
		\quad (2C+2)\zeta\le1/64, \\
		&\mathcal A_{\lfloor\rho q\rfloor}(G)\le3/64+2C\zeta+(3C+1)\eta\le1/8,\\
		&\sup_{\substack{\|x\|=1,\ \mathrm{SR}(x)\le\lfloor\rho q\rfloor\\|\Omega|\le\eta_{\mathrm{in}}q^2}}
		\|P_\Omega Gx\|
		\le7/64+1/64+1/64+1/12 < 1/4.
	\end{aligned}
	\label{eq:endpoint-perturbation-bounds}
\end{align}
These bounds hold whenever each local draw lies within operator radius $\eta$ of $K_q$ and each preparation diagonal within radius $\eta$ of $\Delta_q$, proving~\eqref{eq:endpoint-actual-preparation-bounds}. For sparse masks, $S_C\otimes S_C$ permutes masks, diagonals preserve coordinate magnitudes, and telescoping contributes $2C\zeta+(3C+2)\eta$ with $(3C+2)\eta\le1/12$. For the overlap bound, an extra terminal macro diagonal factor affects only the boundary and leaves internal seed diagonal factors and pivots conditionally independent.

Orient the pairs of outer sectors so that every input pair shares a common receiving sector. Since each of the other $C-2$ vertices receives a given distinct pair with probability $1/4$, independent orientations fail with probability at most $\binom C2(3/4)^{C-2}<1$. Fixing such a directed complete graph and relabeling input outer sectors by $S_C^*$ turns the local center into $\widetilde K_q=W_C\otimes K_0$, and the selector construction supplies common $U_0$ or $U_0^*$ submatrices of positive minimum amplitude $\alpha_0$ within the oriented outer-sector submatrices for every pair of full input sectors.
\end{proof}

We next specify the local window $E_q$ around $K_q$ and the smoothing kernel $\kappa_q$ whose derivative bounds control large Casimir eigenvalues in Section~\ref{sec:two-block-contraction}. Let $\lambda_q$ be the Haar measure on $\mathrm U(q)$ and $B_\eta=\{V:\|V-I\|\le\eta\}$. For error tolerances $\delta_A,\epsilon_B>0$, take the full window around $K_q$ within the preparation margin $\eta$ of Lemma~\ref{lem:endpoint-common-center} and directed block tolerances $\delta_A$ and $\epsilon_B/\sqrt{q_{\mathrm d}}$ relative to $\widetilde K_q$, let $E_q$ be the inner window with half the full operator and entry radii, and choose $r_*>0$ within both margins. Set $h_0(x)=e^{-1/x}\mathbf1_{x>0}$, $\psi(u)=h_0(u)h_0(1-u)$, and $c_\psi=\int_0^1\psi(u)\,du$, and define
\begin{align}
	&r_q=r_*/\sqrt q,
	\quad \varepsilon_q=(10q^2)^{-1},
	\quad \ell_q=\left\lceil\frac{\log(2q)}{-2\log(1-\varepsilon_q)}\right\rceil,
	\label{eq:endpoint-kernel-parameters}\\
	&g_q(V)=\Tr\!\left[\left(\frac{(V-I)^*(V-I)}{r_q^2}\right)^{\ell_q}\right],
	\label{eq:endpoint-kernel-argument}\\
	&\chi(x)=\begin{cases}
		1,&x\le1/2,\\
		1-c_\psi^{-1}\int_0^{2x-1}\psi(u)\,du,&1/2<x<1,\\
		0,&x\ge1,
	\end{cases}
	\label{eq:endpoint-kernel-cutoff}\\
	&F_q(V)=\chi(g_q(V)),
	\quad z_q=\int F_q\,d\lambda_q,
	\quad d\kappa_q=\frac{F_q}{z_q}\,d\lambda_q.
	\label{eq:endpoint-smoothing-kernel}
\end{align}
Define $\nu_q=\operatorname{Haar}(\,\cdot\mid E_q)$, $\mu_q=\nu_q*\kappa_q$, and let $\xi_q$ apply independent uniform phase offsets on $[-\eta_D,\eta_D]$ around $\Delta_q$ within the preparation margin $\eta$.

\begin{lemma}\label{lem:endpoint-local-laws}
	For any $\delta_A,\epsilon_B>0$ and sufficiently large $q_{\mathrm d}$, there exist constants $A_E,A_D,\eta_D,r_*,C_\chi>0$, depending only on $d,\delta_A,\epsilon_B$, such that $\lambda_q(E_q)\ge e^{-A_Eq^2}$, the kernel $\kappa_q$ is central and inversion invariant with $F_q=1$ on $B_{(1-\varepsilon_q)r_q}$ and $F_q=0$ outside $B_{r_q}$, the bounds
	\begin{align}
		&|h_0^{(v)}(x)|\le v!(2/x)^ve^{-2/(9x)}
		\le C_\chi^v(v!)^2,
		\quad \|\chi^{(v)}\|_\infty\le(C_\chi v)^{2v},
		\label{eq:endpoint-cutoff-derivatives}\\
		&\ell_q\le5q^2\log(2q)+1\le Cq^3,
		\quad q(1-\varepsilon_q)^{2\ell_q}\le1/2
		\label{eq:endpoint-kernel-support}
	\end{align}
	hold for every $x>0$ and $v\ge1$, and $\mu_q,\xi_q$ are supported inside the full window and preparation margins and satisfy~\eqref{eq:endpoint-law}--\eqref{eq:endpoint-reflected-laws}.
\end{lemma}

\begin{proof}
	For an arbitrary block matrix $X$, let $\mathcal L(X)$ have selected blocks $-iX_{ab}$, reverse blocks their adjoints, and zero diagonal blocks, and let $\mathcal D(H)$ keep the diagonal blocks. By Cauchy--Schwarz in each selected block row and Hermitian completion, $\|\mathcal L(X)\|_{\mathrm{HS}}\le\sqrt2\|X\|_{\mathrm{HS}}$ and $\|\mathcal L(X)\|\le2\sqrt C\|X\|$. Setting $F(H)=\mathcal D(H)+\mathcal L((W_C\otimes I)(e^{iH}-I))$ and using $\mathcal D(H)+\mathcal L(iH)=H$ for Hermitian $H$, differentiation of the exponential gives $\|DF-I\|\le1/4$ in both norms on a small ball $\|H\|\le r_0$, after decreasing $\zeta$ if needed, so contraction inversion yields $H(B)$ for $\|B\|\le r_0/2$ satisfying
	\begin{align}
		&\begin{aligned}
			&|\det DH(B)|\ge(4/5)^{q^2},
			\quad U(B)=\widetilde K_q e^{iH(B)},\\
			&(U(B)-\widetilde K_q)_{ab}=iK_0B_{ab}\quad\text{on selected blocks}.
		\end{aligned}
		\label{eq:endpoint-window-exact-entries}
	\end{align}
	Since the last identity is exact, the entry window requires no estimates on nonlinear matrix powers.

	Give the real Hilbert--Schmidt coordinates of Hermitian $B$ independent Gaussian variance $\sigma^2/q$ with $\sigma=r_0/16$, rotate by $iK_0$ on selected blocks, and truncate every real and imaginary entry to a fixed multiple of $q^{-1/2}$. This truncation event has probability at least $a^{q^2}$ for a constant $a>0$, and conditionally the coordinates remain independent symmetric truncated Gaussians with moment generating functions dominated by the original ones, giving $\Pr[|x^*Bx|>u]\le2e^{-qu^2/(2\sigma^2)}$ for every unit $x$. A $1/4$-net of $9^{2q}$ points shows that $\|B\|\le r_0/2$ holds conditionally with probability at least $1/2$, and since the Gaussian density is at most $(q/(2\pi\sigma^2))^{q^2/2}$, this parameter set has Euclidean volume at least $(c/\sqrt q)^{q^2}$. Together with the exponential Jacobian bound in terms of the eigenvalues $\lambda_1,\ldots,\lambda_q$ of $H(B)$,
	\begin{align}
		&\prod_{1\le u<v\le q}\mathrm{sinc}^2\!\left(\frac{\lambda_u-\lambda_v}{2}\right)\ge c_0^{q^2},
		\label{eq:endpoint-exp-jacobian}
	\end{align}
	the unscaled Hilbert--Schmidt group volume bound $(C_0/\sqrt q)^{q^2}$ from~\eqref{eq:endpoint-haar-volume}~\cite{zyczkowski2003volume}, and~\eqref{eq:endpoint-window-exact-entries}, this shows that the inner window $E_q$, taken with half the full operator and entry radii, has Haar measure at least $e^{-A_Eq^2}$. Here the full operator radius is chosen inside the margin of~\eqref{eq:endpoint-actual-preparation-bounds}, and the directed entry radius is chosen to give hidden normalized entry error at most $\epsilon_B/\sqrt{q_{\mathrm d}}$ and visible normalized operator error at most $\delta_A$.

	Since $h_0$ is flat at zero, Cauchy's estimate on $|z-x|=x/2$, maximization of $x^{-v}e^{-2/(9x)}$, and Leibniz's rule on the cutoff integral give~\eqref{eq:endpoint-cutoff-derivatives} for $v\ge1$, while the definition of $\ell_q$ in~\eqref{eq:endpoint-kernel-parameters} gives~\eqref{eq:endpoint-kernel-support}. Consequently $F_q=1$ on $B_{(1-\varepsilon_q)r_q}$, where every eigenvalue in~\eqref{eq:endpoint-kernel-argument} contributes at most $(1-\varepsilon_q)^{2\ell_q}$, and $F_q=0$ outside $B_{r_q}$, where at least one eigenvalue exceeds one. The eigenangle formula shows that $\kappa_q$ is central and inversion invariant, so $\mu_q=\nu_q*\kappa_q$ has density at most $e^{A_Eq^2}$, remains inside the full window, and satisfies the reflected convolution identity in~\eqref{eq:endpoint-reflected-laws}. For the diagonal distribution, independent uniform offsets on $[-\eta_D,\eta_D]$ about $\Delta_q$ within the preparation margin have density $(\pi/\eta_D)^{q^2}$, giving $A_D=\log(\pi/\eta_D)$.
\end{proof}

\subsection{Input cuts and receiver coefficient maps}\label{sec:endpoint-input-receiver}

Let $\Pi_{\mathrm{off}}$ delete the visible diagonal blocks $P_bZP_b$ where $P_b=|b\rangle\langle b|\otimes I$, and put $Q_\Omega=I-P_\Omega$. For any nonnegative random variable $X$ and $0<P<L$, layer-cake integration gives
\begin{align}
	&\Pr[X\le au]\le\min\{1,(Bu)^L\}
	\ \Longrightarrow\
	\mathbb EX^{-P}\le(B/a)^P\frac{L}{L-P}.
	\label{eq:endpoint-layer-cake}
\end{align}

\begin{lemma}\label{lem:endpoint-input-cut}
    \emergencystretch=1em
    Let $G$ satisfy~\eqref{eq:endpoint-actual-preparation-bounds} and let $Y$ be traceless Hermitian with $\|Y\|_{\mathrm{HS}}=1$. 
For $Y_{\mathrm{in}}=G(A_0^{(0)}\otimes A_0^{(1)})Y(A_0^{(0)}\otimes A_0^{(1)})^*G^*$ with independent draws from $\mu_q$ in Lemma~\ref{lem:endpoint-local-laws}, the cut minimum $v=\min_{|\Omega|\le\eta_{\mathrm{in}}q^2}\|\Pi_{\mathrm{off}}(Q_\Omega Y_{\mathrm{in}}Q_\Omega)\|_{\mathrm{HS}}$ satisfies
	\begin{align}
		&\mathbb E[v^{-P}\mid G]\le C_v^P,\qquad 0<P\le c_vq^2,
		\label{eq:endpoint-tail-integration}
	\end{align}
	for constants $C_v,c_v>0$ depending only on $d$ and $A_E$ and all sufficiently large $q_{\mathrm d}$.
\end{lemma}

\begin{proof}
	Let $H_A,H_B\in\mathrm U(q)$ be independent Haar matrices and put $T=G(H_A\otimes H_B)Y(H_A\otimes H_B)^*G^*$. For a scalar coordinate mask $P=P_\Omega$ of size at most $\eta_{\mathrm{in}}q^2$ and $Q=I-P$, define the orthogonal projection $\mathcal R_Q(Z)=ZQ-\Tr(QZ)Q/\rk Q$ and set
	\begin{align}
		&\begin{aligned}
			&c=\frac{\Tr(QT)}{\rk Q},
			\quad C_0=(T-cI)Q,
			\quad v_0=\|C_0\|_{\mathrm{HS}},\\
			&T_P=P(T-cI)P,
			\quad E_P=(T-cI)-T_P,
			\quad \|E_P\|_{\mathrm{HS}}^2\le2v_0^2,
			\quad \|T_P\|_{\mathrm{HS}}^2\ge1-2v_0^2.
		\end{aligned}
		\label{eq:endpoint-input-centered-cut}
	\end{align}
	where Hermiticity and orthogonality of the four $P,Q$ blocks give the bound on $\|E_P\|_{\mathrm{HS}}^2$ and $\Tr T=0$ gives $\|T-cI\|_{\mathrm{HS}}^2=1+c^2q^2$.

	Choose $\ell=\lfloor\theta q\rfloor$ and $h=q-\ell$ with $0<\theta\le\min(\rho/2,10^{-3})$. For $j=1,2$, let $R_j$ be a top-$\ell$ spectral projection of $\Tr_{3-j}(X^2)$ on input factor $j$ for $X=G^*TG$, extended by the identity on the other factor, and set $R_j^\perp=I-R_j$. For Hermitian orthonormal generators $L_\mu$ supported on this tail, extend $L_\mu$ by the identity on the other factor and put $A_\mu=GL_\mu G^*$. Sparse compression gives $\|R_jG^*T_P\|_{\mathrm{HS}}\le\alpha\|T_P\|_{\mathrm{HS}}$ with $\alpha\le1/4$, and since $T_PQ=QT_P=0$ its centered comparison derivative is $-iT_PA_\mu Q$. Let $K_T$ be the real tangent map of $(H_A,H_B)\mapsto\mathcal R_Q(T)$ restricted to the tail generators $L_\mu$, with factor components $K_{T,1},K_{T,2}$, and let $K_{T_P}$ be the comparison map sending $L_\mu$ to $-iT_PA_\mu Q$. Matrix unit completeness and sparse compression on each product matrix unit image then give
	\begin{align}
		&\begin{aligned}
			&\sum_{j,\mu}\|T_PA_\mu Q\|_{\mathrm{HS}}^2
			\ge2h(1-\alpha^2)^2\|T_P\|_{\mathrm{HS}}^2,
			\quad \|K_T-K_{T_P}\|_{\mathrm{HS}}^2\le16qv_0^2,\\
			&\|K_T\|_{\mathrm{HS}}^2\ge q\quad(v_0\le1/32),
			\quad \|K_{T,j}\|^2\le4/(\ell+1).
		\end{aligned}
		\label{eq:endpoint-input-absolute-derivative}
	\end{align}
	Here $\sum_\mu\|\mathcal R_Q i[A_\mu,E_P]\|_{\mathrm{HS}}^2\le4h\|E_P\|_{\mathrm{HS}}^2$ per factor by completeness, and the bound on $\|K_{T,j}\|$ uses $\|L_jX\|_{\mathrm{HS}}\le\|L\|_{\mathrm{HS}}/\sqrt{\ell+1}$ on the spectral tail. One factor thus satisfies $\|K_{T,j}\|_{\mathrm{HS}}^2\ge q/2$, so at least $q(\ell+1)/16$ singular values are at least $1/(2\sqrt q)$, hence at least $1/(2q)$ in the scaled Haar embedding, and Corollary~\ref{cor:endpoint-two-haar-area} applied on $\{v_0\le1/32\}$ gives a tail bound $\Pr[v_0\le u]\le(Bu)^{cq^2}$ for a constant $B$.

	Put $E_{\mathrm{off}}=\Pi_{\mathrm{off}}(QTQ)$, $u=\|E_{\mathrm{off}}\|_{\mathrm{HS}}$, and $F=C_0-E_{\mathrm{off}}$, so that $FQ=F$, $\Tr F=0$, and $\|F\|_{\mathrm{HS}}^2=v_0^2-u^2=:w^2$. Since each column of $F$ lies in $P+QP_b$, the sparse compression and overlap estimates in~\eqref{eq:endpoint-actual-preparation-bounds} bound the cosine of its angle with every prepared rank-$\ell$ vector by $\gamma$, where $\gamma^2=\alpha^2+\sigma^2\le5/64$ and $\sigma\le1/8$. Replacing $R_j$ by a top-$\ell$ spectral projection of $\Tr_{3-j}(X_CX_C^*)$ for $X_C=G^*C_0G$ and setting $R_j^\perp=I-R_j$ and $B_\mu=QA_\mu F$, matrix unit completeness and cyclic removal of $Q$ give
	\begin{align}
		&\sum_\mu\|B_\mu\|_{\mathrm{HS}}^2
		\ge h(1-\alpha^2)(1-\gamma^2)w^2,
		\quad \sum_\mu\Tr(B_\mu^2)=\Tr[\Tr_j(R_j^\perp G^*FGR_j^\perp)^2].
		\label{eq:endpoint-input-relative-completeness}
	\end{align}
	Since the two single-factor conditional expectations have orthogonal images on traceless matrices, the squared norms of their partial traces sum to at most $qw^2$, and removing the rank-$\ell$ part changes either norm by at most $\sqrt\ell\gamma w$, leaving direct-sum norm at most $\sqrt q(1+\sqrt{2\theta}\gamma)w$. Visible diagonal deletion costs at most $4h\sigma^2w^2$ per factor, so $\|B-B^*\|_{\mathrm{HS}}^2=2\|B\|_{\mathrm{HS}}^2-2\operatorname{Re}\Tr(B^2)$ yields, for the tangent map $K_F$ sending $L_\mu$ to $\Pi_{\mathrm{off}}i(QA_\mu F-F^*A_\mu Q)$,
	\begin{align}
		&\|K_F\|_{\mathrm{HS}}^2\ge q\lambda_F w^2,
		\quad \lambda_F=4(1-\theta)(1-\alpha^2)(1-\gamma^2)-2\bigl(1+\sqrt{2\theta}\,\gamma\bigr)^2-8(1-\theta)\sigma^2\ge1.
		\label{eq:endpoint-input-relative-trace}
	\end{align}

	Let $\widetilde K_T$ denote the tangent map of the actual derivative $\Pi_{\mathrm{off}}i(QA_\mu C_0-C_0^*A_\mu Q)$, with factor components $\widetilde K_{T,j}$. Replacing $C_0$ by $F$ changes its Hilbert--Schmidt norm by at most $\sqrt{8h}\,u$, leaving $\|\widetilde K_T\|_{\mathrm{HS}}^2\ge qv_0^2/2$ when $u\le v_0/16$, while the spectral tails of $C_0$ give $\|\widetilde K_{T,j}\|^2\le4v_0^2/(\ell+1)$. One factor therefore has $cq^2$ scaled singular values at least $cv_0/q$, and Corollary~\ref{cor:endpoint-two-haar-area} applied on $\{u\le u_0,v_0\ge w_0\}$ for $u_0\le w_0/16$, with $w_0=\sqrt{u_0}$ and a union bound over the at most $2^{q^2}$ masks, gives
	\begin{align}
		&\begin{aligned}
			&\Pr[u\le u_0,v_0\ge w_0]
			\le B^{q^2}(Bu_0/w_0)^{cq^2},\\
			&\Pr\left[\min_{|\Omega|\le\eta_{\mathrm{in}}q^2}
			\|\Pi_{\mathrm{off}}(Q_\Omega TQ_\Omega)\|_{\mathrm{HS}}\le u_0\right]
			\le\min\{1,(B_vu_0)^{c_v' q^2}\}.
		\end{aligned}
		\label{eq:endpoint-input-cut-tail}
	\end{align}
	Here the tail projections only restrict tangent directions pointwise and are never differentiated. Transferring~\eqref{eq:endpoint-input-cut-tail} to the independent actual input pair via its density bound $e^{2A_Eq^2}$ and applying~\eqref{eq:endpoint-layer-cake} establishes~\eqref{eq:endpoint-tail-integration}.
\end{proof}

For a receiver deletion fraction $\eta_{\mathrm{rec}}>0$, let $P_\Gamma$ delete a symmetric set $\Gamma$ of at most $\eta_{\mathrm{rec}}q^2$ visible pairs at every hidden coordinate and let $\mathcal D_\Omega$ delete entries incident to a set $\Omega$ of at most $\eta_{\mathrm{rec}}q^2$ coordinate pairs. Given $(A_2^{(0)},A_2^{(1)})$ in the full window of Lemma~\ref{lem:endpoint-local-laws} with error parameters $\delta_A,\epsilon_B$ and normalized hidden operator error $\delta_B$, put $T_{\mathrm{loc}}^2=2(1+\delta_A)^4\epsilon_B^2(2+\delta_B)^2+2C_4\delta_A^2(2+\delta_A)^2$.

\begin{lemma}\label{lem:endpoint-receiver-frames}
	Let $Y_{\mathrm{in}}$ be Hermitian with $\|Y_{\mathrm{in}}\|_{\mathrm{HS}}=1$ and cut minimum $v>0$. For sufficiently small $\eta_{\mathrm{rec}},\delta_A,\epsilon_B>0$ and large $q_{\mathrm d}$, there exist receiving sectors $z_A,z_B$, disjoint visible subsets $\mathcal U,\mathcal V$, $k\ge cq^2$ selected columns with weights $cv^5q^{-3/2}\le c_y\le Bq^{-3/2}$, and ideal real coefficient maps $F_1,\ldots,F_{2k}$ depending only on $Y_{\mathrm{in}}$ and the common center such that, for every allowed mask pair $(\Gamma,\Omega)$, the actual masked coefficient maps $\widetilde F_\ell=F_\ell+\Delta_\ell$ induced by $(A_2^{(0)},A_2^{(1)})$ satisfy
	\begin{align}
		&\mathrm{Gram}_{\mathbb R}(F_1,\ldots,F_{2k})\ge4a_0^2I_{2k},
		\qquad \Tr_{\mathbb R}\!\left[\left(\sum_{\ell=1}^{2k}F_\ell F_\ell^*\right)^2\right],\;
		\Tr_{\mathbb R}\!\left[\left(\sum_{\ell=1}^{2k}F_\ell^*F_\ell\right)^2\right]
		\le Bk,
		\label{eq:endpoint-real-receiver-frames}\\
		&\sum_{\ell=1}^{2k}\|\Delta_\ell\|_{\mathrm{HS}}^2
		\le B\bigl(\sqrt{\eta_{\mathrm{rec}}}+q_{\mathrm d}^{-1/2}+T_{\mathrm{loc}}^2\bigr)k,
		\label{eq:endpoint-actual-real-coefficient-error}
	\end{align}
	for constants $a_0,c,B>0$ depending only on $d$.
\end{lemma}

\begin{proof}
	Write $x=(a,i)$ and $y=(b,j)$ for the visible and hidden coordinates of $Y_{\mathrm{in}}$, so deleting at most $\eta_{\mathrm{in}}q^2$ scalar coordinates leaves off-diagonal squared Hilbert--Schmidt norm at least $v^2$. All choices below depend only on $Y_{\mathrm{in}}$ and the common centers before $D_\theta$ is sampled. Putting $a_{xy}=|(Y_{\mathrm{in}})_{xy}|^2\mathbf1_{a\ne b}$, the max-flow min-cut theorem on the finite network with vertex capacities $\tau$ and edge capacities $a_{xy}$ gives a reference flow $b_{xy}$ satisfying
	\begin{align}
		&0\le b_{xy}\le a_{xy},
		\quad \sum_{x,y}b_{xy}\ge v^2,
		\quad \sum_yb_{xy},\ \sum_xb_{xy}\le\tau,
		\quad \tau=\frac{2v^2}{\eta_{\mathrm{in}}q^2},
		\label{eq:endpoint-capped-flow}
	\end{align}
	since any cut severing at least $\eta_{\mathrm{in}}q^2/2$ vertex edges costs at least $v^2$ and any smaller vertex cut leaves surviving edges of cost at least $v^2$ by the robust cut bound.

	Fix a partition of the visible indices into disjoint subsets $\mathcal U,\mathcal V$ keeping at least $v^2/4$ of the reference flow, choose a sector tuple $(x_A,y_A,x_B,y_B)$ across the $CS_c$ local sectors keeping at least $v^2/(4(CS_c)^4)$, and for each visible column in $\mathcal V\cap y_A$ keep the $n_0=\lfloor q_{\mathrm d}/10^3\rfloor$ hidden columns of $y_B$ of largest reference column sum. For large $q_{\mathrm d}$ this leaves total flow at least $\mu v^2$ with $\mu=(10^4(CS_c)^4)^{-1}$ and $C_{\mathrm{in}}=4/(\mu\eta_{\mathrm{in}})$ while preserving the caps in~\eqref{eq:endpoint-capped-flow}. For each kept column $y$, put $s_y=\sum_xb_{xy}$ and $d_y=\sum_xa_{xy}$. Discarding columns with $d_y>C_{\mathrm{in}}/q^2$ or $s_y<\mu v^2/(4q^2)$ loses at most $3\mu v^2/4$ of the reference flow, leaving $k_0\ge\mu\eta_{\mathrm{in}}q^2/8$ columns with $\mu v^2/(4q^2)\le s_y\le d_y\le C_{\mathrm{in}}/q^2$. On these columns, the actual and reference column-stochastic arrays $\pi^{\mathrm{act}}_{xy}=a_{xy}/d_y$ and $\pi^{\mathrm{ref}}_{xy}=b_{xy}/s_y$ have reference row sums at most $M_0=8/(\mu\eta_{\mathrm{in}})$ and ratio $\pi^{\mathrm{ref}}_{xy}/\pi^{\mathrm{act}}_{xy}\le A_{\mathrm{ent}}/v^2$ where $A_{\mathrm{ent}}=4C_{\mathrm{in}}/\mu$, so their total relative entropy satisfies
	\begin{align}
		&\mathcal E:=\sum_{x,y}\pi^{\mathrm{ref}}_{xy}\log\frac{\pi^{\mathrm{ref}}_{xy}}{\pi^{\mathrm{act}}_{xy}}\le k_0\log\frac{A_{\mathrm{ent}}}{v^2}.
		\label{eq:endpoint-column-relative-entropy}
	\end{align}

	Setting $M=2M_0$ and minimizing over $\xi_x\ge0$ the convex objective
	\begin{align}
		&f(\xi)=\sum_y\log\!\left(\sum_x\pi^{\mathrm{act}}_{xy}e^{-\xi_x}\right)+M\sum_x\xi_x,
		\label{eq:endpoint-sinkhorn-objective}
	\end{align}
	Jensen's inequality with $\pi^{\mathrm{ref}}$ gives $f(\xi)\ge(M-M_0)\sum_x\xi_x-\mathcal E$, ensuring a minimizer with $\rho_y=\sum_x\pi^{\mathrm{act}}_{xy}e^{-\xi_x}$, normalized row sums $\sum_y\pi^{\mathrm{act}}_{xy}e^{-\xi_x}/\rho_y\le M$, $\sum_x\xi_x\le\mathcal E/M_0$, and $\sum_y\log\rho_y\ge-2\mathcal E$. Keeping the at least $k\ge\mu\eta_{\mathrm{in}}q^2/16$ columns with $\rho_y\ge(v^2/A_{\mathrm{ent}})^4$ gives
	\begin{align}
		&w_{x,y}:=\frac{e^{-\xi_x/2}(Y_{\mathrm{in}})_{xy}}{\sqrt{d_y\rho_y}},
		\quad \sum_x|w_{x,y}|^2=1,
		\quad \sum_y|w_{x,y}|^2\le M,
		\quad \frac{\mu v^{10}}{4A_{\mathrm{ent}}^4q^2}\le d_y\rho_y\le\frac{C_{\mathrm{in}}}{q^2},
		\label{eq:endpoint-sinkhorn-weights}
	\end{align}
	with at most $n_0$ selected hidden indices $\mathcal I_b$ for each visible index $b$. By Lemma~\ref{lem:endpoint-common-center}, there exist receiving sectors $z_A,z_B$ and matrices $U_{0,A},U_{0,B}\in\{U_0,U_0^*\}$ from Lemma~\ref{lem:endpoint-mixers} on which the two visible and two hidden input submatrices are nonzero scalar multiples of $U_{0,A}$ and $U_{0,B}$. Hence the selected physical coefficient weights $c_y$, given by these scalar factors times $\sqrt{d_y\rho_y/q_{\mathrm d}}$, satisfy $cv^5q^{-3/2}\le c_y\le Bq^{-3/2}$. Moreover, multiplying input $x$ by $e^{-\xi_x/2}$ is a contraction and can only decrease singular values.

	Interpreting $a,b,i,j,h\in[q_{\mathrm d}]$ as indices within the selected sectors, index the $k$ selected pairs $y=(b,j)$ by $[k]$ and define the uncentered complex coefficient map $E_y^0$ and its centered version $E_y=\mathcal CE_y^0$, together with the $2k$ real coefficient maps $F_y,F_{k+y}$ under the real inner product $\operatorname{Re}\Tr(X^*Y)$. Here $\mathcal C$ projects perpendicular to constants along the hidden index $h\in z_B$, $\mathcal V_A(B)_h=U_{0,A}B_hU_{0,A}^*$, and $\mathcal H(B)=B+B^*$:
	\begin{align}
		&E_y^0[(a,b',h),(a',i)]
		=\delta_{aa'}\delta_{bb'}w_{a,y,i}\sqrt{q_{\mathrm d}}\,U_{0,B,hi}\overline{U}_{0,B,hj},
		\quad F_y=\mathcal H\mathcal V_AE_y,
		\quad F_{k+y}=\mathcal H\mathcal V_A(iE_y).
		\label{eq:endpoint-receiver-maps-def}
	\end{align}
	The Gram and frame bounds~\eqref{eq:endpoint-real-receiver-frames} follow from $\|B+B^*\|_{\mathrm{HS}}^2+\|iB-iB^*\|_{\mathrm{HS}}^2=4\|B\|_{\mathrm{HS}}^2$ summed over the real input basis $e_{ai},ie_{ai}$ together with Lemma~\ref{lem:endpoint-mixers} and $\|\mathcal H\mathcal V_A\|\le2$. The physical contraction on the uncentered family is $\mathcal C \mathcal D_\Omega P_\Gamma \Pi_{\mathrm{off}}\mathcal H\mathcal V_AE^0$, and we estimate the deletions before applying $\mathcal C$.

	The sixth-moment bound in Lemma~\ref{lem:endpoint-mixers} and the fourth-moment column bound $\|P_a\|\le B/\sqrt{q_{\mathrm d}}$ for $P_a(u)=|U_{0,A,ua}|^2$ give
	\begin{align}
		&\begin{aligned}
			&d_{ij}^0=q_{\mathrm d}\sum_h|U_{0,B,hi}|^2|U_{0,B,hj}|^2\le C_4,
			\quad \sum_y\|E_y^0\|_{\mathrm{HS}}^2\le C_4k,\\
			&\Lambda_{uv}=\sum_{y=(b,j),a,i}|w_{a,y,i}|^2d_{ij}^0P_a(u)P_b(v),
			\quad \|\Lambda\|_{\mathrm{HS}}\le\frac{Bk}{q_{\mathrm d}}.
		\end{aligned}
		\label{eq:endpoint-uncentered-receiver-energy}
	\end{align}
	Deleting $|\Gamma|\le\eta_{\mathrm{rec}}q^2$ visible pairs therefore costs at most $Bk\sqrt{\eta_{\mathrm{rec}}}$ total squared Hilbert--Schmidt norm of the complex coefficients, and deleting the $q_{\mathrm d}$ visible diagonal pairs costs at most $Bk/\sqrt{q_{\mathrm d}}$. Similarly, with $s_i(h)=|U_{0,B,hi}|^2$, the column sixth moments and Hölder's inequality give
	\begin{align}
		&\begin{aligned}
			&\mathsf L^0_{a,h}=\sum_{b,j,i}|w_{a,bj,i}|^2q_{\mathrm d}s_i(h)s_j(h),
			\quad \mathsf R^0_{b,h}=\sum_{a,j,i}|w_{a,bj,i}|^2q_{\mathrm d}s_i(h)s_j(h),\\
			&q_{\mathrm d}^2\sum_hs_i(h)s_j(h)^2\le C_6,
			\quad \sum_{a,h}(\mathsf L^0_{a,h})^2\le MC_6k,
			\quad \sum_{b,h}(\mathsf R^0_{b,h})^2\le C_6k,
		\end{aligned}
		\label{eq:endpoint-uncentered-scalar-loads}
	\end{align}
	for the uncentered left and right marginal sums $\mathsf L^0_{a,h}$ and $\mathsf R^0_{b,h}$, by weighted Cauchy--Schwarz with $W_a(i,j)=\allowbreak\sum_b|w_{a,bj,i}|^2$, which satisfies $\sum_jW_a(i,j)\le M$, and $W_b(i,j)=\allowbreak\sum_a|w_{a,bj,i}|^2$, which satisfies $\sum_{i,j}W_b(i,j)s_j(h)\le1$. Since the doubly stochastic matrix $(P_a(u))$ contracts these squared sums under visible mixing, Cauchy--Schwarz on $\Omega$ bounds scalar deletion by $Bk\sqrt{\eta_{\mathrm{rec}}}$.

	Finally, let $U_A,V_A,Q_B,R_B$ be the normalized actual visible and hidden submatrices after extracting their center scalars, so $\|U_A-U_{0,A}\|,\|V_A-U_{0,A}\|\le\delta_A$, hidden entry errors are at most $\epsilon_B/\sqrt{q_{\mathrm d}}$, and $\|Q_B\|,\|R_B\|\le1+\delta_B$. Splitting the hidden product difference and using~\eqref{eq:endpoint-uncentered-receiver-energy} bounds the total complex local error before $\mathcal C\mathcal D_\Omega P_\Gamma \Pi_{\mathrm{off}}$ by $T_{\mathrm{loc}}^2k$, so the actual real coefficients $\widetilde F_\ell=F_\ell+\Delta_\ell$ satisfy~\eqref{eq:endpoint-actual-real-coefficient-error} for sufficiently small $\eta_{\mathrm{rec}},\delta_A,\epsilon_B$ and large $q_{\mathrm d}$.
\end{proof}

\subsection{Gaussian pencil and final phase integration}\label{sec:endpoint-phase-integration}

\begin{lemma}\label{lem:endpoint-gaussian-pencil}
	Let $F_1,\ldots,F_{N_c}$ be real rectangular matrices with Gram matrix at least $a^2I$ and $\Tr[(\sum_jF_jF_j^*)^2],\allowbreak\Tr[(\sum_jF_j^*F_j)^2]\le KN_c$. Let $\widetilde F_j=F_j+\Delta_j$ with $\sum_j\|\Delta_j\|_{\mathrm{HS}}^2\le\epsilon N_c$, and suppose the smaller matrix dimension is at most $\gamma N_c$. For sufficiently small fixed $\epsilon,\rho>0$ depending only on $a,K,\gamma$ and $N_c\ge1/\rho$, independent standard real Gaussians $g_j$ satisfy, uniformly in the matrix offset $B$ and weights $c_j\ge c_{\min}>0$,
	\begin{align}
		&\Pr\left[s_{\lfloor\rho N_c\rfloor}
		\left(B+\sum_jc_jg_j\widetilde F_j\right)\le u\right]
		\le\min\{1,(C u/c_{\min})^{cN_c}\}.
		\label{eq:endpoint-gaussian-pencil}
	\end{align}
\end{lemma}

\begin{proof}
	Applying Cauchy--Schwarz to $\Tr(\sum_jF_jF_j^*)\ge a^2N_c$ and $\Tr[(\sum_jF_jF_j^*)^2]\le KN_c$, and similarly for $\sum_jF_j^*F_j$, implies that both matrix dimensions are at least $a^4N_c/K$, so a small $\rho$ gives an admissible rank. Let $\Phi$ and $\Phi_F$ be the actual and good coefficient maps. Deleting the at most $4\epsilon N_c/a^2$ singular directions of $\Phi-\Phi_F$ with singular value above $a/2$ leaves $m_*\ge N_c-4\epsilon N_c/a^2$ singular values of $\Phi$ at least $a/2$ with an isometry $\Psi:\mathbb R^{m_*}\to\im\Phi$ onto the span of those $m_*$ left singular vectors. For support projections $P_U,P_V$ of rank at most $R$ and $\mathcal T=\{X:(I-P_U)X(I-P_V)=0\}$, the frame bounds and $\|P_{\mathcal T}F_j\|_{\mathrm{HS}}^2\le\|P_UF_j\|_{\mathrm{HS}}^2+\|F_jP_V\|_{\mathrm{HS}}^2$ give
	\begin{align}
		&\sum_j\|P_{\mathcal T}\widetilde F_j\|_{\mathrm{HS}}^2
		\le B\sqrt{N_cR}+2\epsilon N_c,
		\quad \Tr(\Psi^*P_{\mathcal T}\Psi)
		\le B_a\bigl(\sqrt{N_cR}+\epsilon N_c\bigr).
		\label{eq:endpoint-pencil-tangent-trace}
	\end{align}
	Since $\Phi\operatorname{diag}(c_j^2)\Phi^*\ge(ac_{\min}/2)^2\Psi\Psi^*$, we may write the Gaussian matrix as $\sigma\Psi g_0$ with $\sigma=ac_{\min}/2$ plus an independent Gaussian offset absorbed into $B$.
	
	For $\lambda>0$ and a singular value decomposition $X=U\operatorname{diag}(s_j(X))V^*$, define
	\begin{align}
		&\begin{aligned}
			&S_\lambda(X)=U\operatorname{diag}((s_j(X)-\lambda)_+)V^*,\\
			&R_\lambda(X)=X-S_\lambda(X),
			\quad \|R_\lambda(X)\|_{\mathrm{HS}}\le\lambda\sqrt{\gamma N_c}.
		\end{aligned}
		\label{eq:endpoint-pencil-soft-threshold}
	\end{align}
	 Here $S_\lambda$ is the proximal map of $\lambda$ times the nuclear norm~\cite{cai2010singular} and $R_\lambda$ is its residual, so $S_\lambda$ and $R_\lambda$ are firmly nonexpansive, smooth outside singular values equal to $\lambda$, and satisfy $0\le DS_\lambda\le P_{\mathcal T}$ whenever $\rk S_\lambda\le R$. By~\eqref{eq:endpoint-pencil-tangent-trace}, at most $h_R=\lceil B_a'(\sqrt{N_cR}+\epsilon N_c)\rceil$ eigenvalues of $\Psi^*DS_\lambda\Psi$ exceed $1/2$, so we fix $R=\lfloor\rho N_c\rfloor$ and choose $\epsilon,\rho$ so that $m_*-h_R\ge cN_c$. For almost every $\lambda\in(u,2u)$ and $0<\delta\le1/2$, the map $y\mapsto\delta y+\Psi^*R_\lambda(B+\Psi y)$ is injective by monotonicity of $R_\lambda$ and, on $s_R(B+\Psi y)\le u<\lambda$, has Jacobian at least $2^{-(m_*-h_R)}\delta^{h_R}$. On the shell $(j-1)\sigma\sqrt{m_*}<\|y\|\le j\sigma\sqrt{m_*}$, taking $\delta=\lambda/(j\sigma)$ for $u\le\sigma/4$ sends the shell into a ball of radius $(1+\sqrt{\gamma N_c/m_*})\lambda\sqrt{m_*}$ and volume at most $(B_\gamma\lambda)^{m_*}$ by~\eqref{eq:endpoint-pencil-soft-threshold}. Applying the area formula and shell summation $\sum_{j\ge1}j^{h_R}e^{-(j-1)^2m_*/2}\le B^{N_c}$ gives $\Pr[s_R(B+\sigma\Psi g_0)\le u]\le B^{N_c}(u/\sigma)^{m_*-h_R}$, proving~\eqref{eq:endpoint-gaussian-pencil}.
\end{proof}

Similarly, a fixed real map $\Phi$ with at least $R$ singular values at least $s$ sends a standard Gaussian vector $g$ to a distribution whose projection onto those $R$ directions has density at most $(2\pi s^2)^{-R/2}$ uniformly in any offset $b$, so layer-cake integration gives
\begin{align}
	&\mathbb E_g\|\Phi g+b\|^{-P}
	\le\left(\frac{C}{s\sqrt R}\right)^P,
	\quad 0<P\le R/2.
	\label{eq:endpoint-gaussian-input-integration}
\end{align}

\begin{lemma}\label{lem:endpoint-phase-comparison}
	Let $X,Y$ be independent random vectors with $M$ total active complex coordinates, each independently uniform on the unit circle, and let $F(x,y)=F_0+F_X(x)+F_Y(y)+\mathcal B(x,y)$ with $\mathcal B$ real bilinear. Then for independent standard circular Gaussian vectors $g,h$ and every $u>0$,
	\begin{align}
		&\Pr[\|F(X,Y)\|\le u]^{36}
		\le C_0^M\Pr[\|\mathcal B(g,h)\|\le36u]
		\label{eq:endpoint-phase-gaussian-comparison}
	\end{align}
	for an absolute constant $C_0$.
\end{lemma}

\begin{proof}
	Let $f(X,Y)=\mathbf1_{\{\|F(X,Y)\|\le u\}}$ with $\varpi=\mathbb Ef$. For six independent copies of each vector, two applications of Jensen's inequality give $\mathbb E\prod_{i,j=1}^6f(X_i,Y_j)\ge\varpi^{36}$. Setting $\varepsilon=(1,1,1,-1,-1,-1)$, $\chi=\sum_i\varepsilon_iX_i$, and $\psi=\sum_j\varepsilon_jY_j$, the single-variable and offset terms cancel:
	\begin{align}
		&\begin{aligned}
			&\sum_{i,j=1}^6\varepsilon_i\varepsilon_jF(X_i,Y_j)
			=\mathcal B(\chi,\psi),\\
			&\Pr[\|F(X,Y)\|\le u]^{36}
			\le\Pr[\|\mathcal B(\chi,\psi)\|\le36u].
		\end{aligned}
		\label{eq:endpoint-signed-rectangle}
	\end{align}
	For independent coordinates uniform on the unit circle, stationary-phase integration by parts bounds the circle Fourier transform by $|\varphi(\varrho)|\le B\min\{1,\varrho^{-1/2}\}$, so $\int_{\mathbb R^2}|\varphi(|z|)|^6\,dz<\infty$ and each coordinate of $\chi,\psi$ has a bounded continuous density on the disk of radius six, dominated by $C_0$ times the standard circular Gaussian density $\pi^{-1}e^{-|z|^2}$. Tensorizing over the $M$ active complex coordinates yields~\eqref{eq:endpoint-phase-gaussian-comparison}.
\end{proof}

\begin{proof}[Proof of Proposition~\ref{lem:endpoint}]
	Let $\mu_q,\mu_q^\vee,\xi_q$ be the distributions from Lemma~\ref{lem:endpoint-local-laws}, which satisfy~\eqref{eq:endpoint-law}--\eqref{eq:endpoint-reflected-laws} and ensure that every preparation unitary $G$ satisfies~\eqref{eq:endpoint-actual-preparation-bounds} by Lemma~\ref{lem:endpoint-common-center}. Fix $Y_{\mathrm{in}},A_2^{(0)},A_2^{(1)}$ before sampling $D_\theta$, put $R=(A_2^{(0)}\otimes A_2^{(1)})D_\theta Y_{\mathrm{in}}D_\theta^*(A_2^{(0)}\otimes A_2^{(1)})^*$, and set $(T_h)_{ab}=R_{(a,h),(b,h)}$ for $a,b\in z_A$ and $h\in z_B$, extended by zero to $\mathbb C^q$. Define the joint receiver robustness
	\begin{align}
		&\omega=\sqrt q\min_{\substack{|\Omega|\le\eta_{\mathrm{rec}}q^2\\
				|\Gamma|\le\eta_{\mathrm{rec}}q^2}}
		\left\|\mathcal D_\Omega P_\Gamma\operatorname{offdiag}(T_h)_{h\in z_B}\right\|_{\mathrm{HS}}.
		\label{eq:endpoint-joint-robustness-variable}
	\end{align}
	For each mask pair, freezing phases outside the two disjoint input groups puts the centered masked family in the bilinear form of Lemma~\ref{lem:endpoint-phase-comparison}, whose real bilinear cross term has the coefficient matrices of Lemma~\ref{lem:endpoint-receiver-frames} and~\eqref{eq:endpoint-actual-real-coefficient-error} with $N_c=2k\ge cq^2$ and $c_{\min}\ge cv^5q^{-3/2}$. Conditioning on the coordinates of $h$ outside the selected set and applying Lemma~\ref{lem:endpoint-gaussian-pencil} together with~\eqref{eq:endpoint-gaussian-input-integration} gives $\mathbb E_{g,h}\|\mathcal B(g,h)\|^{-P}\le(C\sqrt q/v^5)^P$ for $0<P\le cq^2$. Applying Markov's inequality,~\eqref{eq:endpoint-phase-gaussian-comparison} from Lemma~\ref{lem:endpoint-phase-comparison}, a union bound over the at most $2^{2q^2}$ mask pairs, the phase density factor $e^{A_Dq^2}$, and~\eqref{eq:endpoint-layer-cake} yields
	\begin{align}
		&\begin{aligned}
			&\Pr_\theta[\omega\le uv^5\mid Y_{\mathrm{in}},A_2^{(0)},A_2^{(1)}]
			\le\min\{1,(C_ru)^{a_rq^2}\},\\
			&\mathbb E_\theta[\omega^{-P}\mid Y_{\mathrm{in}},A_2^{(0)},A_2^{(1)}]
			\le(C_r/v^5)^P,\quad 0<P\le c_rq^2.
		\end{aligned}
		\label{eq:endpoint-receiver-inverse-moments}
	\end{align}

	Fixing the matrix family before the final diagonal,~\eqref{eq:endpoint-joint-robustness-variable} leaves total sum at least $E_0=\omega^2/q$ for $a_{a,b,h}=|(T_h)_{ab}|^2\mathbf1_{a\ne b}$ after any allowed deletion. Minimizing over nonnegative multipliers with $\tau=4E_0/(\eta_{\mathrm{rec}}q^2)$ the convex objective
	\begin{align}
		&\begin{aligned}
			&f(\xi,s,u)=\sum_{a,b,h}a_{a,b,h}e^{-\xi_{a,h}-s_{b,h}-u_{ab}}+\tau\!\left(\sum_{a,h}\xi_{a,h}+\sum_{b,h}s_{b,h}+\sum_{a,b}u_{ab}\right),\\
			&b_{a,b,h}:=a_{a,b,h}e^{-\xi_{a,h}-s_{b,h}-u_{ab}},
		\end{aligned}
		\label{eq:endpoint-three-marginal-balancing}
	\end{align}
	yields a minimizer $(\xi,s,u)$ whose induced array $b_{a,b,h}$ has each of its three marginals capped by $\tau$ and total sum $E_1=\sum b_{a,b,h}\ge E_0$, since otherwise the active multiplier sets would fit within the deletion budgets of~\eqref{eq:endpoint-joint-robustness-variable} and contradict robustness. Choose disjoint visible subsets $\mathcal U_f,\mathcal V_f$ keeping total sum at least $E_1/4$, and select the $k\ge\eta_{\mathrm{rec}}q^2/32$ indices $y=(b,h)$ with $b\in\mathcal V_f$ and $E_0/(8q^2)\le d_y=\sum_{a\in\mathcal U_f}b_{a,b,h}\le\tau$. Then the complex coefficient matrices $F_y$ defined below have $\mathrm{Gram}(F_y)=I_k$ and diagonal frames $\sum_yF_y^*F_y,\sum_yF_yF_y^*\le(32/\eta_{\mathrm{rec}})I$. After applying the contractions that multiply inputs $(a,h)$ by $e^{-\xi_{a,h}/2}$ and output pairs $(a,b)$ by $e^{-u_{ab}/2}$, the physical bilinear map sending $z$ to the matrix with $[(a,b),(a',h)]$ entry $\delta_{aa'}(T_h)_{ab}\overline{z}_{b,h}$ has selected coefficients $c_yF_y$, where
	\begin{align}
		&\begin{aligned}
			&F_y[(a',b'),(a,h')]=\delta_{a'a}\delta_{b'b}\delta_{h'h}
			\frac{e^{-(\xi_{a,h}+s_{b,h}+u_{ab})/2}(T_h)_{ab}}{\sqrt{d_y}},\\
			&c_y=e^{s_{b,h}/2}\sqrt{d_y}\ge\sqrt{\frac{E_0}{8q^2}},\\
			&\mathbb E_{g,h}\|\mathcal B_f(g,h)\|^{-P}
			\le\left(\frac{C}{\sqrt{E_0}}\right)^P,\quad 0<P\le cq^2,
		\end{aligned}
		\label{eq:endpoint-final-gaussian-integration}
	\end{align}
	where the Gaussian integral for the physical bilinear block $\mathcal B_f$ on $\mathcal U_f\times\mathcal V_f$ follows by viewing $F_y,iF_y$ as real linear maps and applying Lemma~\ref{lem:endpoint-gaussian-pencil} and~\eqref{eq:endpoint-gaussian-input-integration}.

	Restricting the output $Z=P_{z_A}\Tr_2(D_{\mathrm{out}}RD_{\mathrm{out}}^*)P_{z_A}$ to $\mathcal U_f\times\mathcal V_f$ with final phases outside $z_B$ frozen into an offset $Z_0$, the entries $Z_{ab}=(Z_0)_{ab}+\sum_{h\in z_B}(T_h)_{ab}z_{a,h}\overline{z}_{b,h}$ depend on independent phases in the two disjoint subsets. Applying~\eqref{eq:endpoint-signed-rectangle},~\eqref{eq:endpoint-phase-gaussian-comparison},~\eqref{eq:endpoint-final-gaussian-integration}, the phase density factor $e^{A_Dq^2}$, and~\eqref{eq:endpoint-layer-cake} bounds the conditional expectation over the final phases. Integrating successively over $D_\theta$ by~\eqref{eq:endpoint-receiver-inverse-moments} and over the input pair by Lemma~\ref{lem:endpoint-input-cut} and~\eqref{eq:endpoint-tail-integration} then yields, uniformly in normalized traceless Hermitian $Y$,
	\begin{align}
		&\begin{aligned}
			&\mathbb E_{\mathrm{out}}\!\left[\bigl(\sqrt q\|\Tr_2(W^*YW)\|_{\mathrm{HS}}\bigr)^{-P}\;\middle|\; R,z_A,z_B\right]
			\le(C_f/\omega)^P,
			\quad 0<P\le c_fq^2,\\
			&\mathbb E\!\left[\bigl(\sqrt q\|\Tr_2(W^*YW)\|_{\mathrm{HS}}\bigr)^{-P}\right]
			\le(C_fC_rC_v^5)^P,\\
			&\quad 0<P\le\min\{c_f,c_r,c_v/5\}q^2.
		\end{aligned}
		\label{eq:endpoint-complete-integration}
	\end{align}
	Taking $\kappa_d>0$ with $2\kappa_d\le\min\{c_f,c_r,c_v/5\}$, $P=2\beta=2\kappa_dq^2$, and $C_{*,d}=2\log\max\{1,C_fC_rC_v^5\}$, and increasing $m_0$ so that $\beta\ge1$ and all thresholds for large dimension hold establishes~\eqref{eq:endpoint-conclusion}.
\end{proof}

\section{Operator inequality for quadratic Casimir}\label{sec:transport}

We transfer the scalar inverse moments in Proposition~\ref{lem:endpoint} to an operator inequality for a two-block interaction with an arbitrary common bath. On each global irrep, normalized quadratic generators give a positive scalar Gram matrix in every state. Gaussian Fourier localization forms conditional states in which these generators have small fluctuations, while higher commutators control the disturbance of the original spectral projections. These two estimates give a shift independent of the moment order and the bath dimension.

Let $\mathcal A=\mathbb C^q$, let $\mathcal L=\mathcal A\otimes\mathcal A$, and distinguish its two factors as $\mathcal A_1$ and $\mathcal A_2$. For a bath $R$ of arbitrary dimension $d_R\ge1$, put $C=R\otimes\mathcal A_1$ and $C'=R\otimes\mathcal L$. Let $\rho_t$ be the mixed tensor product representation of order $t$ on $C'$. For a Hermitian matrix $E$ on a subsystem $V$, its represented Hermitian generator $d\rho_t(E)$ is defined by $\rho_t(e^{iuE}\otimes I)=e^{iu\,d\rho_t(E)}$, where $E$ is understood as $E\otimes I$ acting trivially outside $V$. With a Hermitian basis $\{E_k\}$ orthonormal with respect to the trace $\Tr(E_jE_k)=\delta_{jk}$, define
\begin{align}
	&\mathbf J_V=\frac1{\dim V}\sum_k d\rho_t(E_k)^2,
	\label{eq:transport-Casimir-definition}
\end{align}
matching~\eqref{eq:prelim-casimir}.

\begin{proposition}\label{lem:transport}
	Let $\kappa_d>0$ and $C_*=C_{*,d}\ge0$ be the constants in Proposition~\ref{lem:endpoint}, and put $\beta=\kappa_d q^2\ge1$. Let $W$ be a random unitary on $\mathcal L$ whose conjugate action satisfies
	\begin{align}
		&\sup_{\substack{Y=Y^*,\ \Tr Y=0\\\|Y\|_{\mathrm{HS}}=1}}
		\mathbb E\!\left[\left(q\|\Tr_{\mathcal A_2}(W^*YW)\|_{\mathrm{HS}}^2\right)^{-\beta}\right]
		\le e^{C_*\beta}.
		\label{eq:transport-endpoint-input}
	\end{align}
	In particular,~\eqref{eq:transport-endpoint-input} holds for the two-block interaction of Proposition~\ref{lem:endpoint}. There is a transfer threshold $S_{\mathrm{tr}}(q)\ge1$, depending only on $q$, $\kappa_d$, $C_*$, and absolute constants, such that for $p=\beta/8$ and every $S\ge S_{\mathrm{tr}}(q)$,
	\begin{align}
		&\mathbb E\,\rho_t(W)(\mathbf J_C+S)^{-p}\rho_t(W)^*
		\le e^{A_{\mathrm{tr}}p}(\mathbf J_{C'}+S)^{-p},
		\quad A_{\mathrm{tr}}=C_*+5,
		\label{eq:transport}\\
		&S_{\mathrm{tr}}(q)\le C_{\mathrm{tr}}q^{32}.
		\label{eq:transport-threshold}
	\end{align}
	Here $C_{\mathrm{tr}}$ depends only on $\kappa_d$ and $C_*$. The same threshold works for every bath dimension and moment order.
\end{proposition}

\begin{proof}
	\medskip\noindent\emph{Normalization and positive coefficients.} Decompose the mixed tensor product representation into irreps of $\mathrm U(d_{C'})$, where $d_{C'}=d_Rq^2$. On a nontrivial irrep, write its highest weight as $v_1\ge\cdots\ge v_{d_{C'}}$, with $\sum_i v_i=0$, and its intrinsic degree as $j=\sum_{v_i>0}v_i\ge1$. With this trace normalization, the global Casimir eigenvalue is $\Lambda_{\mathrm{Cas}}=\sum_i v_i^2+\sum_{i<k}(v_i-v_k)$: on a highest-weight vector, diagonal generators contribute the first sum, and each raising and lowering pair contributes $v_i-v_k$. The pairs joining positive, zero and negative entries give $\sum_{i<k}(v_i-v_k)\ge d_{C'}j$. Since $\sum_i v_i^2\le2j^2$ and $\sum_{i<k}(v_i-v_k)\le2d_{C'}j$, the normalized eigenvalue satisfies
	\begin{align}
		&\lambda=\frac{\Lambda_{\mathrm{Cas}}}{d_{C'}},
		\quad j\le\lambda\le2j+\frac{2j^2}{d_{C'}}\le4j^2.
		\label{eq:transport-degree}
	\end{align}
	The component of degree zero is trivial and will be handled at the end.
	
	Choose an orthonormal Hermitian basis $F_0,\ldots,F_{d_R^2-1}$ on $R$, with $F_0=I_R/\sqrt{d_R}$ and $F_a$ traceless for $a\ge1$. Let $Y_\alpha$, $1\le\alpha\le q^4-1$, be an orthonormal basis of traceless Hermitian matrices on $\mathcal L$. Write $T_{a\alpha}=d\rho_t(F_a\otimes Y_\alpha)$ for the represented global generators. The traceless global Lie algebra is the orthogonal sum of $F_a\otimes I_{\mathcal L}/q$ for $a\ge1$ and $F_a\otimes Y_\alpha$ for $a\ge0$. Define
	\begin{align}
		&X_0=\frac1{\Lambda_{\mathrm{Cas}}}\sum_{a=1}^{d_R^2-1}d\rho_t(F_a\otimes I_{\mathcal L}/q)^2,
		\quad H_{\alpha\gamma}=\frac1{2\Lambda_{\mathrm{Cas}}}\sum_{a=0}^{d_R^2-1}
		\bigl(T_{a\alpha}T_{a\gamma}+T_{a\gamma}T_{a\alpha}\bigr).
		\label{eq:transport-quadratic-coefficients}
	\end{align}
	The sum for $X_0$ is empty when $d_R=1$. Global Casimir normalization gives, for every $z\in\mathbb R^{q^4-1}$,
	\begin{align}
		&X_0\ge0,\quad X_0+\sum_\alpha H_{\alpha\alpha}=I,\quad
		\sum_{\alpha,\gamma}z_\alpha z_\gamma H_{\alpha\gamma}
		=\frac1{\Lambda_{\mathrm{Cas}}}\sum_{a=0}^{d_R^2-1}
		\left(\sum_\alpha z_\alpha T_{a\alpha}\right)^2\ge0.
		\label{eq:transport-Gram}
	\end{align}
	In particular, $X_0$ and every $H_{\alpha\gamma}$ are Hermitian contractions. For an off-diagonal entry, the positive Gram matrix in each vector state bounds its absolute expectation by the sum of the diagonal expectations.
	
	Let $\mathsf P$ project the traceless Hermitian matrix space on $\mathcal L$ onto the traceless $\mathcal A_1$ matrices tensored with $I_{\mathcal A_2}/\sqrt q$. Its rank is $q^2-1$, and the adjoint action has real orthogonal matrix $(O_W)_{\alpha\gamma}=\Tr(Y_\alpha W^*Y_\gamma W)$. A generator orthonormal on $C$ is $\sqrt q$ times its globally normalized embedding, so the sum of squares on $C$ is $q$ times the corresponding partial global sum and dividing by $\dim C=d_{C'}/q$ gives, on the fixed component,
	\begin{align}
		&\begin{aligned}X(W)&=\frac{\rho_t(W)\mathbf J_C\rho_t(W)^*}{\lambda}=q^2\left[X_0+\Tr_{\mathrm{ind}}(\mathsf P O_WHO_W^*)\right],\\ &0\le X(W)\le q^2I.\end{aligned}
		\label{eq:transport-orbit}
	\end{align}
	Here $\Tr_{\mathrm{ind}}$ contracts the Lie algebra indices on $\mathcal L$ and leaves an operator on the represented space, while conjugation rotates the subspace on $\mathcal L$ to the projector $O_W^*\mathsf P O_W$ and gives the stated contraction. For $\varsigma>0$, put
	\begin{align}
		&B(W)=\frac{X(W)+\varsigma I}{1+\varsigma},
		\quad \frac{\varsigma}{1+\varsigma}I\le B(W)\le q^2I,
		\label{eq:transport-B}
	\end{align}
	where the lower bound follows directly from $X(W)\ge0$. We will take $\varsigma=S/\lambda$.
	
	For a density matrix $\sigma$, define $x_0=\Tr(\sigma X_0)$ and $\Gamma_{\alpha\gamma}=\Tr(\sigma H_{\alpha\gamma})$. Eq.~\eqref{eq:transport-Gram} implies that $x_0\ge0$, $\Gamma$ is a positive real matrix, and $x_0+\Tr\Gamma=1$. Diagonalize $\Gamma=\sum_k\theta_kz_kz_k^{\mathsf T}$ with real orthonormal $z_k$, and put $Y_k=\sum_\alpha(z_k)_\alpha Y_\alpha$. Each $Y_k$ is traceless Hermitian with Hilbert--Schmidt norm one. Since $\|\mathsf P Y\|_{\mathrm{HS}}^2=q^{-1}\|\Tr_{\mathcal A_2}Y\|_{\mathrm{HS}}^2$ for traceless $Y$,
	\begin{align}
		&\Tr(\sigma X(W))
		=q^2x_0+\sum_k\theta_kq\|\Tr_{\mathcal A_2}(W^*Y_kW)\|_{\mathrm{HS}}^2.
		\label{eq:transport-scalar-Gram}
	\end{align}
	Convexity of $z\mapsto z^{-\beta}$, the weights $x_0+\sum_k\theta_k=1$, and~\eqref{eq:transport-endpoint-input} give $\mathbb E[(\Tr(\sigma X(W)))^{-\beta}]\le e^{C_*\beta}$. A nonnegative ratio preserves this estimate because $((z+\varsigma)/(1+\varsigma))^{-\beta}\le(z^{-\beta}+\varsigma)/(1+\varsigma)$ for $z>0$, so every state satisfies $\mathbb E[(\Tr(\sigma B(W)))^{-\beta}]\le e^{C_*\beta}$ uniformly in $\varsigma$. 
	
	\medskip\noindent\emph{Higher commutators.} Let $E_b$ be an orthonormal basis of traceless Hermitian matrices on $C'$, and let $T_b=d\rho_t(E_b)$. Then $\sum_bT_b^2=\Lambda_{\mathrm{Cas}} I$. Put $Q_b=T_b/\sqrt{\Lambda_{\mathrm{Cas}}}$. For a tuple $\mathbf X=(X_b)_{b=1}^{d_{C'}^2-1}$ of operators on the represented space indexed by this generator basis, use the row and column norm
	\begin{align}
		&\|\mathbf X\|_{\mathrm{rc}}=
		\max\left\{\left\|\sum_bX_b^*X_b\right\|^{1/2},
		\left\|\sum_bX_bX_b^*\right\|^{1/2}\right\}.
		\label{eq:transport-row-column-norm}
	\end{align}
	Thus $\|\mathbf Q\|_{\mathrm{rc}}=1$. A normalized partial Casimir has the form $X_{\mathsf B}=\sum_{b,c}\mathsf B_{bc}Q_bQ_c$ for an orthogonal projection $\mathsf B$ on the generator index space, and each coefficient in~\eqref{eq:transport-Gram} has the same form with a real symmetric contraction $\mathsf B$. For $H_{\alpha\gamma}$ with $\alpha\ne\gamma$, that contraction has entries $1/2$ between the two directions on $\mathcal L$ at every bath index.
	
	Write $[T_b,T_c]=i\sum_ef_{bce}T_e$. Completeness of the orthonormal basis, $\sum_b(E_b)_{uv}(E_b)_{xy}=\delta_{uy}\delta_{vx}-d_{C'}^{-1}\delta_{uv}\delta_{xy}$, gives $\sum_{b,c}f_{bce}f_{bcf}=2d_{C'}\delta_{ef}$. For a real symmetric contraction $\mathsf B$, operator Cauchy--Schwarz and the adjoint Casimir identity give
	\begin{align}
		&\begin{aligned}
			\mathcal F_{\mathsf B}(\mathbf X,\mathbf Y)_b&:=\sum_{c,e}f_{cbe}\bigl((\mathsf B\mathbf X)_cY_e+Y_e(\mathsf B\mathbf X)_c\bigr),\\
			\|\mathcal F_{\mathsf B}(\mathbf X,\mathbf Y)\|_{\mathrm{rc}}
			&\le2\sqrt{2d_{C'}}\,\|\mathbf X\|_{\mathrm{rc}}\|\mathbf Y\|_{\mathrm{rc}}.
		\end{aligned}
		\label{eq:transport-frame}
	\end{align}
	Indeed, the operator matrix $\mathcal Z(\mathbf Y)_{bc}=\sum_ef_{cbe}Y_e$ has norm at most $\sqrt{2d_{C'}}\|\mathbf Y\|_{\mathrm{rc}}$, which bounds the column of products $\sum_c\mathcal Z(\mathbf Y)_{bc}(\mathsf B\mathbf X)_c$. For reversed products, $\sum_{b,c}\mathcal Z(\mathbf Y)_{bc}^*\mathcal Z(\mathbf Y)_{bc}=2d_{C'}\sum_eY_e^*Y_e$, so applying the row of $\mathsf B\mathbf X$ in each $b$ fiber and taking adjoints gives the row estimate.
	
	Direct expansion gives $i[X_{\mathsf B},\mathbf Q]=-\Lambda_{\mathrm{Cas}}^{-1/2}\mathcal F_{\mathsf B}(\mathbf Q,\mathbf Q)$. Each additional derivation replaces one leaf $\mathbf Q$ by this bilinear expression: starting from $\mathbf Q$ produces $r!$ terms after $r$ derivations, and starting from the scalar bilinear form $X_{\mathsf B}$ produces $(r+1)!$ terms. Since $\|\sum_{b,c}\mathsf B_{bc}X_bY_c\|\le\|\mathbf X\|_{\mathrm{rc}}\|\mathbf Y\|_{\mathrm{rc}}$ and $\Lambda_{\mathrm{Cas}}/d_{C'}=\lambda$, multilinearity gives, for arbitrary real symmetric matrices $\mathsf A_0,\ldots,\mathsf A_r$ on the generator index space,
	\begin{align}
		&\|\ad_{X_{\mathsf A_r}}\cdots
		\ad_{X_{\mathsf A_1}}X_{\mathsf A_0}\|
		\le(r+1)!(K\lambda^{-1/2})^r\prod_{i=0}^r\|\mathsf A_i\|,
		\quad K=2\sqrt2.
		\label{eq:transport-hierarchy}
	\end{align}
	List $X_0$ and the independent symmetric entries of $H$ as $H_1,\ldots,H_{N_{\mathrm C}}$, with $H_1=X_0$ and $d_0=q^4-1$. For $y\in\mathbb R^{N_{\mathrm C}}$, define $H(y)=\sum_{i=1}^{N_{\mathrm C}}y_iH_i$. Then $H(y)=X_{\mathsf A(y)}$ for a block-diagonal real symmetric matrix $\mathsf A(y)$ acting as $y_1I$ on the bath-only directions and as $I_{d_R^2}\otimes\mathsf S(y)$ on the remaining indices, where $\mathsf S(y)$ has diagonal entries $y_{\alpha\alpha}$ and off-diagonal entries $y_{\alpha\gamma}/2$. Comparing operator and Hilbert--Schmidt norms of $\mathsf S(y)$ gives
	\begin{align}
		&N_{\mathrm C}=1+\frac{d_0(d_0+1)}2\le q^8,
		\quad H(y)=X_{\mathsf A(y)},
		\quad \|\mathsf A(y)\|\le\|y\|,
		\label{eq:transport-list}
	\end{align}
	uniformly in $d_R$. Next, write $B(W)=c_0I+\widetilde B$, where $c_0=\varsigma/(1+\varsigma)$ and $\widetilde B=X(W)/(1+\varsigma)=\sum_{i=1}^{N_{\mathrm C}}c_iH_i$. Putting $\Pi=O_W^*\mathsf P O_W$ and $b=q^2/(1+\varsigma)\le q^2$, the representation~\eqref{eq:transport-orbit} identifies $\mathsf A(c)=b\Pi_W$, where $\Pi_W$ is the orthogonal projection equal to the identity on the bath-only directions and to $I_{d_R^2}\otimes\Pi$ on the remaining indices. In coordinates, $c_1=b$, $c_{\alpha\alpha}=b\Pi_{\alpha\alpha}$, and $c_{\alpha\gamma}=2b\Pi_{\alpha\gamma}$ for $\alpha<\gamma$. Since $\Pi$ is an orthogonal projection of rank $q^2-1$, its squared Hilbert--Schmidt norm equals $q^2-1$, so
	\begin{align}
		&\begin{aligned}
			&\widetilde B=bX_{\Pi_W},\quad \|\mathsf A(c)\|=b\le q^2,\\
			&\|c\|^2=b^2\left[1+\sum_\alpha\Pi_{\alpha\alpha}^2+4\sum_{\alpha<\gamma}\Pi_{\alpha\gamma}^2\right]
			\le b^2\bigl[1+2(q^2-1)\bigr]\le2q^2b^2.
		\end{aligned}
		\label{eq:transport-coefficients}
	\end{align}
	Thus $\|\mathsf A(c)\|\le q^2$ while $\|c\|\le\sqrt2\,q^3$, both independently of $W$, $\varsigma$, and $d_R$.
	
	\medskip\noindent\emph{Gaussian Fourier localization and spectral disturbance.} Let $\mathcal H$ be the represented Hilbert space. Set $\eta=\lambda^{-1/4}\le1$ and $g_\eta(u)=(2\pi\eta^2)^{-1/4}e^{-u^2/(4\eta^2)}$, and use the unitary Fourier transform with kernel $(2\pi)^{-N_{\mathrm C}/2}e^{-ix\cdot\xi}$ on $\mathbb R^{N_{\mathrm C}}$. Define the operator-valued kernel $V_x$ on $\mathcal H$ through its Fourier transform
	\begin{align}
		&\widehat V(\xi)=\left(\prod_{i=1}^{N_{\mathrm C}}\widehat g_\eta(\xi_i)\right)U(\xi),
		\quad U(\xi)=e^{-iH(\xi)},
		\quad(V\psi)(x)=V_x\psi.
		\label{eq:transport-Gaussian-isometry}
	\end{align}
	Since $U(\xi)$ is unitary and $\|\widehat g_\eta\|_{L^2}=1$, Plancherel's theorem gives $\int V_x^*V_x\,dx=I$, so $V:\mathcal H\to L^2(\mathbb R^{N_{\mathrm C}};\mathcal H)$ is an isometry independent of $W$. For $B=c_0I+\widetilde B$ and $b(x)=c_0+c\cdot x$, we show that an absolute constant $C_0\ge1$ and
	\begin{align}
		&F_\nu=C_0\bigl[q^6(\nu+1)+q^3(\nu+1)^{3/2}\bigr]
		\label{eq:transport-Fnu}
	\end{align}
	satisfy, for every integer $\nu\ge1$,
	\begin{align}
		&\|(B-b)^\nu V\|\le F_\nu^\nu\eta^\nu,
		\quad\|\ad_B^\nu V\|\le F_\nu^\nu\eta^\nu.
		\label{eq:transport-Gaussian}
	\end{align}
	Here $B$ acts in every output fiber, $\ad_BV=B_{\mathrm{out}}V-VB$, and the norms are operator norms.

	In Fourier variables, multiplication by $B-b(x)=\widetilde B-c\cdot x$ becomes $\widetilde B-i\partial_c$, where $\partial_c=\sum_{i=1}^{N_{\mathrm C}}c_i\partial_{\xi_i}$. Since $\partial_c H(\xi)=\widetilde B$, Duhamel differentiation of $U(\xi)=e^{-iH(\xi)}$ yields $U(\xi)^*(\widetilde B-i\partial_c)U(\xi)=-i\partial_c+E(\xi)$, where integration by parts in $s$ gives
	\begin{align}
		&\begin{aligned}
			E(\xi)&=e^{iH(\xi)}\widetilde Be^{-iH(\xi)}
			-\int_0^1e^{isH(\xi)}\widetilde Be^{-isH(\xi)}\,ds\\
			&=i\int_0^1s\,e^{isH(\xi)}[H(\xi),\widetilde B]e^{-isH(\xi)}\,ds.
		\end{aligned}
		\label{eq:transport-Fourier-error}
	\end{align}
	After rescaling $y=\eta\xi$, write $\partial_c=\sum_ic_i\partial_{y_i}$. By Plancherel's theorem and unitarity of $U(\xi)$, $\|(B-b)^\nu V\|$ is at most $\eta^\nu$ times the $L^2$ norm of $\|\mathscr D^\nu(\phi I)\|$, where
	\begin{align}
		&\mathscr D=-i\partial_c+e(y),\quad e(y)=E(y/\eta)/\eta,\quad
		\phi(y)=(2/\pi)^{N_{\mathrm C}/4}e^{-\|y\|^2},\quad\|\phi\|_{L^2}=1.
		\label{eq:transport-rescaled-differential}
	\end{align}
	From~\eqref{eq:transport-hierarchy},~\eqref{eq:transport-list},~\eqref{eq:transport-coefficients}, and the second line of~\eqref{eq:transport-Fourier-error}, we obtain the global bound $\|e(y)\|\le Kq^2\|y\|$, since $\lambda^{-1/2}=\eta^2$. On the region $K\eta\|y\|\le1/4$, expanding the conjugation series in~\eqref{eq:transport-Fourier-error} gives $E(\xi)=\sum_{r\ge1}\frac{r}{(r+1)!}\ad_{iH(\xi)}^r\widetilde B$. Each directional derivative $\partial_c$ replaces one factor of $\mathsf A(y)$ by $\mathsf A(c)$, whose norm is at most $q^2$. Applying~\eqref{eq:transport-hierarchy} termwise and summing via the $k$-th derivative of $z/(1-z)^2$ yield, for $k\ge1$ on $K\eta\|y\|\le1/4$,
	\begin{align}
		&\|\partial_c^k e(y)\|
		\le K^kq^{2(k+1)}\eta^{k-1}(k+1)!(1-K\eta\|y\|)^{-k-2}
		\le(Cq^2)^{k+1}(k+1)!.
		\label{eq:transport-local-derivatives}
	\end{align}
	On all of $\mathbb R^{N_{\mathrm C}}$, iterated Duhamel differentiation of the two unitary conjugations in the first line of~\eqref{eq:transport-Fourier-error} gives $\|\partial_c^k e(y)\|\le(2q^2/\eta)^{k+1}$ for every $k\ge0$. Outside $K\eta\|y\|\le1/4$, the inequality $\eta^{-1}<4K\|y\|$ absorbs the inverse powers of $\eta$ and yields $\|\partial_c^k e(y)\|\le(8Kq^2\|y\|)^{k+1}$. Next, put $z_c=\langle c,y\rangle/\|c\|$ when $c\ne0$ and $z_c=0$ otherwise. Differentiating the 1-dimensional Gaussian factor along $c$ and applying~\eqref{eq:transport-coefficients} give $|\partial_c^k\phi(y)|\le k!(C\|c\|)^k(1+|z_c|)^k\phi(y)\le k!(Cq^3)^k(1+|z_c|)^k\phi(y)$. Define $\omega(y)=1+\|y\|+q(1+|z_c|)$ and $L(y)=C_1q^2\omega(y)$ for a sufficiently large absolute constant $C_1$. Combining the preceding estimates gives, at every $y\in\mathbb R^{N_{\mathrm C}}$ and for every $k\ge0$,
	\begin{align}
		&\|\partial_c^k e(y)\|\le(k+1)!L(y)^{k+1},
		\quad |\partial_c^k\phi(y)|\le k!L(y)^k\phi(y).
		\label{eq:transport-pointwise-bounds}
	\end{align}
	Induction on $r\ge0$ then proves the pointwise bound
	\begin{align}
		&\|\partial_c^k\mathscr D^r(\phi(y)I)\|
		\le(r+k)!6^r2^kL(y)^{r+k}\phi(y)
		\label{eq:transport-global-Gaussian-bound}
	\end{align}
	for all $r,k\ge0$. Indeed, the case $r=0$ is immediate from~\eqref{eq:transport-pointwise-bounds}. For the step from $r$ to $r+1$, Leibniz's rule on $\partial_c^k\mathscr D^{r+1}(\phi I)=-i\partial_c^{k+1}\mathscr D^r(\phi I)+\sum_{j=0}^k\binom{k}{j}(\partial_c^je)\partial_c^{k-j}\mathscr D^r(\phi I)$ contributes a factor $2$ from the derivative term and at most $\sum_{j=0}^k(j+1)2^{-j}<4$ from the multiplication sum, since $\binom{k}{j}(j+1)!(r+k-j)!\le(j+1)(r+k)!$. Under the probability measure $\phi(y)^2\,dy$, the coordinates of $y$ are independent centered Gaussians of variance $1/4$. The radial moment identity $\mathbb E_{\phi^2}\|y\|^{2\nu}=4^{-\nu}\prod_{a=0}^{\nu-1}(N_{\mathrm C}+2a)$ and the 1-dimensional Gaussian moments of $z_c$ give $\|\omega\|_{L^{2\nu}(\phi^2)}\le C(\sqrt{N_{\mathrm C}}+q\sqrt{\nu+1})\le C(q^4+q\sqrt{\nu+1})$. Setting $k=0$ and $r=\nu$ in~\eqref{eq:transport-global-Gaussian-bound}, taking the $L^2(\mathbb R^{N_{\mathrm C}},dy)$ norm, and using $\nu!\le(\nu+1)^\nu$ prove the first inequality in~\eqref{eq:transport-Gaussian}.

	For the disturbance estimate,~\eqref{eq:transport-hierarchy},~\eqref{eq:transport-list}, and~\eqref{eq:transport-coefficients} give $\|\ad_B^kH(\xi)\|\le(k+1)!(Kq^2\eta^2)^k\|\xi\|$ for every $k\ge1$. Iterated Duhamel expansion of $U(\xi)=e^{-iH(\xi)}$ with $h$ ordered insertions of positive orders $k_1+\cdots+k_h=\nu$ yields
	\begin{align}
		&\|\ad_B^\nu U(\xi)\|
		\le\nu!(Kq^2\eta^2)^\nu\sum_{h=1}^\nu\frac{\|\xi\|^h}{h!}
		\sum_{\substack{k_1+\cdots+k_h=\nu\\k_i\ge1}}\prod_{i=1}^h(k_i+1)
		\le\nu!(2Kq^2\eta^2)^\nu(1+\|\xi\|)^\nu.
		\label{eq:transport-Duhamel}
	\end{align}
	The second inequality uses $k_i+1\le2^{k_i}$ and the $\binom{\nu-1}{h-1}$ compositions of $\nu$. Taking the $L^2$ norm with respect to $\prod_{i=1}^{N_{\mathrm C}}|\widehat g_\eta(\xi_i)|^2\,d\xi=\phi(y)^2\,dy$ with $y=\eta\xi$ and $\eta\le1$ gives at most $\bigl[Cq^2(\nu+1)(\sqrt{N_{\mathrm C}}+\sqrt{\nu+1})\bigr]^\nu\eta^\nu$. Enlarging $C_0$ therefore establishes the second inequality in~\eqref{eq:transport-Gaussian} with the same $F_\nu$.

	For a density matrix $\sigma$, define $w(x)=\Tr(V_x\sigma V_x^*)$ and $\sigma_x=V_x\sigma V_x^*/w(x)$ whenever $w(x)>0$. The first estimate in~\eqref{eq:transport-Gaussian} gives the uncentered $2\nu$-th spectral moment around $b(x)$. Jensen's inequality bounds $|\Tr(\sigma_xB)-b(x)|^{2\nu}$ by the same uncentered moment, and $|u+v|^{2\nu}\le2^{2\nu-1}(|u|^{2\nu}+|v|^{2\nu})$ therefore yields
	\begin{align}
		&\int w(x)\Tr\left(\sigma_x|B-\Tr(\sigma_xB)|^{2\nu}\right)\,dx
		\le2^{2\nu}F_\nu^{2\nu}\eta^{2\nu}.
		\label{eq:transport-centered}
	\end{align}
	To control the original spectral projection, let $P_\tau=\mathbf 1_{B\le\tau}$ on the input space and $Q_\tau=\mathbf 1_{B_{\mathrm{out}}\le2\tau}$ on the direct integral. Between the complementary output range and the input range, the Sylvester map $X\mapsto B_{\mathrm{out}}X-XB$ has inverse of norm at most $\tau^{-1}$, represented by $\int_0^\infty e^{-uB_{\mathrm{out}}}Xe^{uB}\,du$. Applying this inverse $\nu$ times to the second estimate in~\eqref{eq:transport-Gaussian} gives $\|(I-Q_\tau)VP_\tau\|\le F_\nu^\nu(\eta/\tau)^\nu$. For every $\psi$, write $\|P_\tau\psi\|^2=\langle VP_\tau\psi,V\psi\rangle$ and split the inner product at $Q_\tau$. Cauchy--Schwarz gives $\|P_\tau\psi\|\le\|Q_\tau V\psi\|+\|(I-Q_\tau)VP_\tau\|\|\psi\|$, and squaring yields the positive comparison
	\begin{align}
		&P_\tau\le2V^*Q_\tau V+2F_\nu^{2\nu}(\eta/\tau)^{2\nu}I.
		\label{eq:transport-disturbance}
	\end{align}
	
	\medskip\noindent\emph{Inverse moments and the common shift.} Apply~\eqref{eq:transport-centered} and~\eqref{eq:transport-disturbance} to $B(W)$ in~\eqref{eq:transport-B}. The conditional states $\sigma_x$ are independent of $W$, and their expectations of $X_0$ and $H$ satisfy~\eqref{eq:transport-Gram}, so~\eqref{eq:transport-scalar-Gram} and~\eqref{eq:transport-endpoint-input} give $\mathbb E[(\Tr(\sigma_xB(W)))^{-\beta}]\le e^{C_*\beta}$. If $\Tr(\sigma_xB(W))>4\tau$, the output event $B(W)\le2\tau$ has centered distance at least $2\tau$. Scalar Markov's inequality,~\eqref{eq:transport-centered}, and~\eqref{eq:transport-disturbance}, after an absolute enlargement of $C_0$ with $F_\nu\ge1$, give
	\begin{align}
		&L(\tau):=\mathbb E\Tr\bigl(\sigma\mathbf 1_{B(W)\le\tau}\bigr)
		\le K_\beta\tau^\beta+F_\nu^{2\nu}\lambda^{-\nu/2}\tau^{-2\nu},
		\quad K_\beta=2\cdot4^\beta e^{C_*\beta},
		\label{eq:transport-tail}
	\end{align}
	uniformly over every initial state $\sigma$ and $\varsigma>0$.

	Choose $\nu=\lceil\beta\rceil$ and $p=\beta/8$, and set
	\begin{align}
		&T=F_\nu^{2\nu}\lambda^{-\nu/2},
		\quad \tau_c=(T/K_\beta)^{1/(\beta+2\nu)},
		\quad Q=K_\beta^{2\nu/(\beta+2\nu)}T^{\beta/(\beta+2\nu)}.
		\label{eq:transport-tail-balance}
	\end{align}
	At $\tau=\tau_c$, both terms on the right-hand side of~\eqref{eq:transport-tail} equal $Q$. Monotonicity of $L$ gives $L(\tau)\le2Q$ for $\tau\le\tau_c$, while for $\tau>\tau_c$ the second term in~\eqref{eq:transport-tail} is at most $Q$. Hence $L(\tau)\le\min\{1,K_\beta\tau^\beta\}+2Q$ for every $\tau>0$. Take $\varsigma=S/\lambda$, so~\eqref{eq:transport-B} gives $B(W)\ge m_SI$ with $m_S=S/(S+\lambda)$. Layer-cake integration in the state $\sigma$, using $u^{-p}\le1+p\int_{m_S}^1\tau^{-p-1}\mathbf 1_{u\le\tau}\,d\tau$ for $u\ge m_S$, yields
	\begin{align}
		&1+p\int_0^1\tau^{-p-1}\min\{1,K_\beta\tau^\beta\}\,d\tau
		=\frac{K_\beta^{p/\beta}}{1-p/\beta}
		\le e^{(C_*+4)p},
		\label{eq:transport-scalar-tail-integral}
	\end{align}
	where the last inequality holds because $p=\beta/8$ and $\beta\ge1$ give $p^{-1}\log[K_\beta^{p/\beta}/(1-p/\beta)]\le C_*+\log8+8\log(8/7)<C_*+4$. Integrating the constant $2Q$ over $[m_S,1]$ adds at most $2Qm_S^{-p}$. Since $\sigma$ is arbitrary, this gives the operator bound
	\begin{align}
		&\mathbb EB(W)^{-p}\le\left(e^{(C_*+4)p}+2Qm_S^{-p}\right)I.
		\label{eq:transport-inverse}
	\end{align}

	Put $d_1=\nu\beta/[2(\beta+2\nu)]$ and $a_1=2\nu/(\beta+2\nu)=4d_1/\beta$, so $d_1\ge\beta/6>p$ and $a_1<1$. For $\lambda\ge S$, we have $m_S^{-p}\le2^p(\lambda/S)^p$ and $(\lambda/S)^{p-d_1}\le1$, whence $2Qm_S^{-p}\le2\cdot2^pK_\beta^{a_1}(F_\nu^4/S)^{d_1}$. Set $S_{\mathrm{tr}}(q)=\lceil e^{4(C_*+12)}F_{\lceil\beta\rceil}^4\rceil$. For every $S\ge S_{\mathrm{tr}}(q)$ and $\lambda\ge S$, using $K_\beta^{a_1}\le2e^{4(C_*+\log4)d_1}$, $\log2<1$, and $\log4<2$ gives
	\begin{align}
		&2Qm_S^{-p}\le4\exp\bigl[p\log2-4(12-\log4)d_1\bigr]\le4e^{-6\beta}<\frac1{32}.
		\label{eq:transport-error-bound}
	\end{align}
	Meanwhile, the margin $e^{(C_*+5)p}-e^{(C_*+4)p}$ is at least $p\ge1/8$, so~\eqref{eq:transport-inverse} yields $\mathbb EB(W)^{-p}\le e^{A_{\mathrm{tr}}p}I$. For $\lambda<S$, positivity of $X(W)$ with $\varsigma=S/\lambda$ gives $B(W)^{-p}\le(1+\lambda/S)^pI\le2^pI\le e^{A_{\mathrm{tr}}p}I$ directly. On each nontrivial irrep, $\mathbf J_{C'}=\lambda I$ and $\rho_t(W)(\mathbf J_C+S)\rho_t(W)^*=(\lambda+S)B(W)$. Multiplying the inverse estimate by $(\lambda+S)^{-p}$ and summing over the irrep decomposition, together with the trivial irrep where both Casimirs vanish, proves~\eqref{eq:transport} for every $S\ge S_{\mathrm{tr}}(q)$. Finally, since $\nu+1\le\beta+2\le(\kappa_d+2)q^2$,~\eqref{eq:transport-Fnu} gives $F_\nu\le C(\kappa_d+2)^{3/2}q^8$, so
	\begin{align}
		&S_{\mathrm{tr}}(q)
		=\left\lceil e^{4(C_*+12)}F_{\lceil\beta\rceil}^4\right\rceil
		\le C_2e^{4C_*}(\kappa_d+2)^6q^{32}
		\le C_{\mathrm{tr}}q^{32}.
		\label{eq:transport-polynomial-shift}
	\end{align}
	This defines $C_{\mathrm{tr}}$ and proves uniformity over all moment orders and bath dimensions.
\end{proof}

\section{Mixing of clustered star circuits}\label{sec:construction}

Every sampled circuit consists of independent repetitions of the same round of two-block interactions. The terminal local draw in one round produces a decaying function of the central block's Casimir. The next round transfers this bound to the full system, which contracts the representations of high intrinsic degree. The same interactions contract the low-degree representations by comparison with the nearest-neighbor chain Hamiltonian $H_{n,T_0}$ of Lemma~\ref{lem:path-low-degree}. We use these two estimates to choose one repetition count and obtain simultaneous gate and depth bounds. In Sections~\ref{sec:two-block-contraction} and~\ref{sec:round-contraction}, we first establish this mixing bound for the two-block interactions of Proposition~\ref{lem:endpoint} whenever the design order is at least exponential in $n$ ($t\ge d^{\alpha n}$). We then extend the upper bound to the entire range $t\ge\lceil n^\gamma\rceil$ in Section~\ref{sec:general-upper} and prove the matching universal lower bounds in Section~\ref{sec:lower-bound}. Fix $0<\alpha<2$, suppose $t\ge d^{\alpha n}$, and write $N=d^n$, $H=H_d(n,t)$, and $\Lambda=\log(2/\epsilon)$, where $0<\epsilon<1$. Set
\begin{align}
	&t_0=\min\{t,N^2\},
	\quad \delta_1=\frac1{64},
	\quad T_0=\lfloor t_0^{\delta_1}\rfloor.
	\label{eq:degree-cutoff}
\end{align}
The low-degree estimate uses
\begin{align}
	&\ell=\max\left\{2,\left\lceil\frac52\log_d(4T_0)\right\rceil\right\},
	\quad c_d(T_0)=\frac1{4\ell^2e^\ell(d^2+1)^\ell},
	\quad A_{T_0}=1/c_d(T_0).
	\label{eq:path-parameters}
\end{align}
Put $\eta_d=\frac{5[1+\log(d^2+1)]}{2\log d}<10$ and $A_{\mathrm{acc}}=(\log t_0)^2\allowbreak t_0^{\eta_d/32}$. For all sufficiently large $n$, the procedure below achieves the simultaneous bounds
\begin{align}
	&\begin{aligned}
		\mathrm{gates}(U)&\le C_{d,\alpha}\bigl(\min\{N^2,\,H/n\}+n(\log t_0)^2t_0^{\eta_d/32}\log(2/\epsilon)\bigr),\\
		\mathrm{depth}(U)&\le C_{d,\alpha}\bigl(\min\{N^2/n,\,H/n^2\}+(\log t_0)^2t_0^{\eta_d/32}\log(2/\epsilon)\bigr).
	\end{aligned}
	\label{eq:whole-register-bounds}
\end{align}
The constants and the lower threshold for $n$ depend only on $d$ and $\alpha$ and are independent of $\epsilon$. Throughout this section, $C_d,c_{d,\alpha},C_{d,\alpha}>0$ (and $C_{d,\gamma}>0$ in Section~\ref{sec:general-upper}) denote generic constants depending only on their subscripts.

\subsection{Contraction and smoothing of a two-block interaction}\label{sec:two-block-contraction}

Let $\mu_q=\nu_q*\kappa_q$ and $\mu_q^\vee$ be the single-block distributions from Proposition~\ref{lem:endpoint}. A random two-block interaction $W$ satisfies~\eqref{eq:endpoint-conclusion}, with $\beta=\kappa_dq^2\ge1$ and $C_*=C_{*,d}\ge0$. It has the form~\eqref{eq:attachment-chronology} and satisfies the simultaneous gate and depth bounds of Corollary~\ref{lem:endpoint-cost}.

For a subsystem $C$, recall the normalized Casimir $\mathbf J_C=(\dim C)^{-1}\sum_a d\rho_t(E_a)^2$ from~\eqref{eq:prelim-casimir} and~\eqref{eq:transport-Casimir-definition}. On an irrep of $\mathrm U(\mathcal H_C)$ occurring in $\rho_t$ with intrinsic degree $j$, its eigenvalue satisfies $j\le\lambda\le2j+2j^2/\dim C$ by~\eqref{eq:transport-degree}. If a two-block interaction $W$ acts on a $q$-dimensional block $A\subset C$ and a new $q$-dimensional block $B$, Proposition~\ref{lem:transport} gives
\begin{align}
	&\begin{aligned}
		&\mathbb E\,\rho_t(W)(\mathbf J_C+S)^{-p}\rho_t(W)^*
		\le e^{(C_*+5)p}(\mathbf J_{CB}+S)^{-p},\\
		&p=\beta/8,\quad S\ge S_{\mathrm{tr}}(q),
		\quad 1\le S_{\mathrm{tr}}(q)\le C_dq^{32}.
	\end{aligned}
	\label{eq:transport-used}
\end{align}
The estimate holds for every shift above this threshold and every moment order and bath dimension. Moreover, exchanging the two $q$-dimensional factors of $\mathbb C^q\otimes\mathbb C^q$ by the flip $F$ preserves the independent single-block distributions $\mu_q$ and permutes the diagonal center and phase coordinates. It therefore leaves the Schmidt-rank and sparse compression estimates in~\eqref{eq:endpoint-actual-preparation-bounds}, as well as the symmetric visible and hidden bounds on $E_q$ in Section~\ref{sec:endpoint-common-window}, unchanged. Applying the input cut, receiver, and final phase integration estimates of Section~\ref{sec:endpoint} to $FWF$ and $FYF$ proves~\eqref{eq:endpoint-conclusion} with $\Tr_1$ in place of $\Tr_2$. Thus~\eqref{eq:transport-used} holds symmetrically when $W$ couples any $q$-dimensional block $A\subset C$ in either factor position to a disjoint $q$-dimensional block $B$.

We first prove a gap of singular values for the smoothed single-block distribution. Write $B_\eta=\{V\in\mathrm U(q):\|V-I\|\le\eta\}$ and $a(\eta)=2\arcsin(\eta/2)$. The Weyl eigenangle formula~\cite{Goodman2009,Meckes2019} gives, for $0<\eta\le1/2$,
\begin{align}
	&\lambda_q(B_\eta)
	=\frac1{q!(2\pi)^q}\int_{[-a(\eta),a(\eta)]^q}
	\prod_{i<j}|e^{i\theta_i}-e^{i\theta_j}|^2\,d\theta.
	\label{eq:local-window-mass}
\end{align}
Scaling every angle by $0<\tau\le1$ contributes a Jacobian factor $\tau^q$, while each squared Vandermonde factor is at least $\tau^2$ times its original value because $|\sin(\tau x)|\ge\tau|\sin x|$ in this range. The measure of the scaled angular box is therefore at least $\tau^{q^2}\lambda_q(B_\eta)$. Put $v=\eta/(4q^2)$. Since $a'\le2$ and $a(\eta)\ge\eta$, the ratio $a(\eta-v)/a(\eta)$ is at least $1-1/(2q^2)$. Bernoulli's inequality consequently gives
\begin{align}
	&\lambda_q(B_{\eta-v})\ge\frac12\lambda_q(B_\eta),
	\quad \lambda_q(B_\eta\cap gB_\eta)\ge\frac12\lambda_q(B_\eta)
	\quad\text{for }\|g-I\|\le v,
	\label{eq:local-window-overlap}
\end{align}
where the second inequality uses $B_{\eta-v}\subset B_\eta\cap gB_\eta$ from the triangle inequality.

Let $\pi$ be any finite-dimensional unitary representation of $\mathrm U(q)$, let $P$ be its Haar projector, and let $T_\eta$ be the average over $B_\eta$. For a unit vector $x\perp\im P$, put $w=T_\eta x$ and $E=1-\|w\|^2$. The variance identity and~\eqref{eq:local-window-overlap} give
\begin{align}
	&\begin{aligned}
		&E=\frac1{\lambda_q(B_\eta)}\int_{B_\eta}\|\pi(V)x-w\|^2\,d\lambda_q(V),\\
		&\|\pi(g)w-w\|^2\le8E\quad\text{for }\|g-I\|\le v.
	\end{aligned}
	\label{eq:local-window-variance}
\end{align}
Indeed, integrating $\|\pi(g)w-w\|^2\le2\|w-\pi(g^{-1}V)x\|^2+2\|\pi(V)x-w\|^2$ over $B_\eta\cap gB_\eta$ bounds the right-hand side by $4\lambda_q(B_\eta)E$. Every unitary has a Hermitian logarithm of norm at most $\pi$ and is thus an $a$-th power of a unitary within distance $v$ of the identity, where $a=\lceil\pi/v\rceil\le13q^2/\eta$. Telescoping~\eqref{eq:local-window-variance} and averaging over Haar measure give $2\|w\|^2\le8a^2E$, whence
\begin{align}
	&\|T_\eta-P\|^2\le1-\frac{\eta^2}{10^3q^4}.
	\label{eq:local-window-gap}
\end{align}
This singular value estimate holds independently of degree and multiplicity.

The smooth kernel has radius $r_q=r_*/\sqrt q$ and inner radius $\eta_q=(1-\varepsilon_q)r_q$, where $\varepsilon_q=(10q^2)^{-1}$. Its cutoff $F_q$ equals one on $B_{\eta_q}$ and vanishes outside $B_{r_q}$. Applying the angular scaling comparison with $\varepsilon_q$ gives $\lambda_q(B_{\eta_q})\ge(4/5)\lambda_q(B_{r_q})$. Thus its normalizer satisfies $(4/5)\lambda_q(B_{r_q})\le z_q\le\lambda_q(B_{r_q})$, and $F_q/z_q$ dominates the normalized measure of the entire inner ball with weight at least $4/5$. Convexity of squared norms and~\eqref{eq:local-window-gap} give the common local gap
\begin{align}
	&\gamma_q=\frac{r_*^2}{2\cdot10^3q^5},
	\quad M_A=\int\pi(V)\,d\mu_q(V),
	\quad M_A^*M_A,\ M_AM_A^*\le P+(1-\gamma_q)(I-P).
	\label{eq:common-local-gap}
\end{align}
The kernel is invariant under conjugation, so its representation average commutes with every represented unitary. Convolution with the probability distribution $\nu_q$ preserves the gap of singular values, as does taking adjoints, so in particular,~\eqref{eq:common-local-gap} also holds for $\mu_q^\vee$.

We next pass from the two separate local averages to the full two-block interaction. In $\mathcal G=\mathrm U(q^2)$, let $\mathcal K$ be the image of $\mathrm U(q)\times\mathrm U(q)$ acting separately on the factors, and let $\mathcal T$ be the full diagonal torus. Every element of $\mathcal G$ is a word of length at most $5q^4$ in $\mathcal K\cup\mathcal T$. To see this, a two-level unitary between two basis indices sharing one coordinate is a three-factor word in $\mathcal K,\mathcal T,\mathcal K$: diagonalize its $2\times 2$ matrix using a unitary on the other factor and place its two eigenphases in a joint diagonal. For indices differing in both coordinates, interchange one with an intermediate index sharing a coordinate with each. This interchange is itself a three-factor word, so conjugation gives a word of length nine for the required two-level unitary. Successive two-level row operations reduce a $q^2$-dimensional unitary to a diagonal using at most $q^2(q^2-1)/2$ operations, proving the stated length bound.

Denote the Haar projections for $\mathcal G,\mathcal K,\mathcal T$ by $P_{\mathcal G},P_{\mathcal K},P_{\mathcal T}$. A factor $g\in\mathcal K$ satisfies $\|\pi(g)x-x\|\le2\|(I-P_{\mathcal K})x\|$, and the corresponding estimate holds for $\mathcal T$. Telescoping the bounded word and averaging the squared displacement over $\mathcal G$, where the Haar average of $\|\pi(g)x-x\|^2$ is $2\|(I-P_{\mathcal G})x\|^2$, gives
\begin{align}
	&\|(I-P_{\mathcal G})x\|^2
	\le50q^8\left(\|(I-P_{\mathcal K})x\|^2+\|(I-P_{\mathcal T})x\|^2\right).
	\label{eq:attachment-subgroup-comparison}
\end{align}
Let $T$ be the average of the two independent separate local draws. Their operators and Haar projectors commute across the two factors. On each joint eigenspace of these projectors outside their common image, at least one factor has the gap~\eqref{eq:common-local-gap}. Consequently $T^*T$ and $TT^*$ have the same gap $\gamma_q$ relative to $P_{\mathcal K}$.

Let $M_D$ be the average of the independent common diagonal arc distribution of half-width $0<\eta_D<\pi$, and put $\rho_D=1-(\sin\eta_D/\eta_D)^2>0$. On an integer torus weight $(a_x)$, its eigenvalue is a factor of unit modulus times $\prod_{x:a_x\ne0}\frac{\sin(a_x\eta_D)}{a_x\eta_D}$. For every nonzero integer $a$, $|\sin(a\eta_D)|\le|a|\sin\eta_D$, so every nonzero weight has modulus at most $\sin\eta_D/\eta_D$. Therefore $M_D^*M_D$ and $M_DM_D^*$ are bounded by $P_{\mathcal T}+(1-\rho_D)(I-P_{\mathcal T})$. For a unit vector $x\perp\im P_{\mathcal G}$, set $\alpha_{\mathcal K}=\|(I-P_{\mathcal K})x\|$, $\beta_{\mathcal T}=\|(I-P_{\mathcal T})Tx\|$, and $E=1-\|M_DTx\|^2$. The two gaps of singular values and the estimate $\|Tx-x\|\le2\alpha_{\mathcal K}$ give
\begin{align}
	&E\ge\gamma_q\alpha_{\mathcal K}^2+\rho_D\beta_{\mathcal T}^2,
	\quad \alpha_{\mathcal K}^2+\|(I-P_{\mathcal T})x\|^2
	\le\alpha_{\mathcal K}^2+(2\alpha_{\mathcal K}+\beta_{\mathcal T})^2
	\le E\left(\frac5{\gamma_q}+\frac1{\rho_D}\right).
	\label{eq:attachment-gap-loss}
\end{align}
Combining~\eqref{eq:attachment-subgroup-comparison} and~\eqref{eq:attachment-gap-loss} with $\gamma_q,\rho_D\le1$ gives $E\ge\gamma_q\rho_D/(300q^8)$. By~\eqref{eq:attachment-chronology}, the last factors of $W$ are the adjoint diagonal draw and then the adjoint separate local pair. Independence therefore factors the two-block interaction moment operator $M_W=\mathbb E\pi(W)$ as $T^*M_D^*R$, where $R$ is a contraction fixing $P_{\mathcal G}$. Taking adjoints in the preceding norm estimate proves
\begin{align}
	&\begin{aligned}
		&\delta_q=\frac{r_*^2\rho_D}{10^6q^{13}},
		\quad \|M_W-P_{\mathcal G}\|^2\le1-\delta_q,\\
		&M_W^*M_W,\ M_WM_W^*\le P_{\mathcal G}+(1-\delta_q)(I-P_{\mathcal G}).
	\end{aligned}
	\label{eq:attachment-singular-gap}
\end{align}
Every factor preserves the $\mathcal G$-invariant space and its orthogonal complement, so~\eqref{eq:attachment-singular-gap} applies to any representation of a larger system restricted to this active pair.

The same smooth kernel also supplies decay at large local Casimir eigenvalues. For a Hermitian Hilbert--Schmidt orthonormal basis $\{E_a\}$ of the $q$-dimensional block, define
\begin{align}
	&X_Ef(V)=\left.\frac{d}{dz}f(e^{izE}V)\right|_{z=0},
	\quad \mathscr L_q=-\frac1q\sum_a X_{E_a}^2.
	\label{eq:local-casimir-laplacian}
\end{align}
For the kernel~\eqref{eq:endpoint-smoothing-kernel}, the ordered product and chain rules together with~\eqref{eq:endpoint-cutoff-derivatives}--\eqref{eq:endpoint-kernel-support} give, on the support of $F_q$,
\begin{align}
	&|X_{E_{a_1}}\cdots X_{E_{a_v}}g_q|
	\le q(2\ell_q/r_q)^v,
	\quad \|X_{E_{a_1}}\cdots X_{E_{a_v}}F_q\|_\infty
	\le(Cq^4v^3/r_q)^v.
	\label{eq:smooth-local-derivatives}
\end{align}
For the first bound, differentiating the $2\ell_q$ factors contributes at most $(2\ell_q)^v$ terms, while each differentiated factor costs at most $r_q^{-1}$. In the second bound, the chain rule partitions the $v$ derivatives among derivatives of $g_q$, and the displayed cutoff estimate and at most $v^v$ such partitions give the stated bound. Since the derivatives of $F_q$ vanish outside $B_{r_q}$, the support bound and the lower bound for $z_q$ imply, for every integer $u\ge1$,
\begin{align}
	&\|\mathscr L_q^u(F_q/z_q)\|_1
	\le\frac54q^u(Cq^4(2u)^3/r_q)^{2u}
	\le(Cq^{10}u^6)^u.
	\label{eq:smooth-local-laplacian}
\end{align}
There are $q^{2u}$ terms in the iterated Laplacian and its normalization contributes $q^{-u}$. Convolution with a probability measure contracts the $L^1$ norm, and the bi-invariant Casimir derivatives can be applied to the smooth kernel in $\mu_q=\nu_q*\kappa_q$. These bounds also hold for the adjoint distribution $\mu_q^\vee$. Taking $u=\lceil p\rceil\le C_dq^2$ and integrating by parts bounds the norm of its moment operator on a local Casimir eigenspace of eigenvalue $\lambda>0$ by $\min\{1,(S_{\mathrm{sm}}/\lambda)^u\}$, where the smoothing shift is $S_{\mathrm{sm}}=C_dq^{22}$. Scalar functional calculus on these eigenspaces then gives, for the single-block moment operator $M_A$ acting on any $q$-dimensional block $C$,
\begin{align}
	&M_AM_A^*,\ M_A^*M_A\le2^pS^p(\mathbf J_C+S)^{-p}
	\quad\text{for every }S\ge S_{\mathrm{sm}},
	\label{eq:local-casimir-smoothing}
\end{align}
since $\min\{1,(S/\lambda)^{2u}\}\le2^p(S/(\lambda+S))^p$ for $u\ge p>0$.

\subsection{Round contraction and simultaneous resource bounds}\label{sec:round-contraction}

Choose the number and width of the blocks from the inputs by
\begin{align}
	&\begin{aligned}
		&N_0=\left\lceil\frac{10^4n}{\log_dt_0}\right\rceil,
		\quad m=\lfloor n/N_0\rfloor,
		\quad q=d^m,\\
		&b=N_0-1,
		\quad r=n-N_0m<N_0.
	\end{aligned}
	\label{eq:block-choice}
\end{align}
Since $\alpha n\le\log_dt_0\le2n$, we have $N_0=O_{\alpha}(1)$ and $m=\Theta_{\alpha}(n)$. For sufficiently large $n$, $r<N_0<m$, so the clustered star partition and final remainder visit of Section~\ref{sec:circuit-model} apply. Each round has $h$ two-block interactions, where $h=b$ if $r=0$ and $h=b+1$ if $r>0$.

On the mixed tensor product representation $\rho_t$, write $M_i=\mathbb E[\rho_t(W_i)]$ for the moment operator of the two-block interaction $W_i$ at visit $i$, $M=M_h\cdots M_1=\mathbb E[\rho_t(U_{\mathrm{round}})]$ for the moment operator of one round of the clustered star circuit, and $M_\pi=\mathbb E[\pi(U_{\mathrm{round}})]$ for the restriction of $M$ to each irrep $\pi\in\mathcal I_t$. The terminal local draw on $B_0$ is independent of all other factors, so $M=M_A^*R$ for a contraction $R$. With $S_{\mathrm{base}}=\max\{1,S_{\mathrm{sm}},S_{\mathrm{tr}}(q)\}\le C_dq^{32}$, Eq.~\eqref{eq:local-casimir-smoothing} gives $MM^*\le2^pS_{\mathrm{base}}^p(\mathbf J_{B_0}+S_{\mathrm{base}})^{-p}$. We now apply the moment operator $M$ of the next independent round to $MM^*$. For every positive $F$, variance gives $M_iFM_i^*\le\mathbb E\,\rho_t(W_i)F\rho_t(W_i)^*$, so applying~\eqref{eq:transport-used} successively through the visits to $B_1,\ldots,B_{b}$ shows that, with $C_i=B_0\cdots B_i$, the resulting positive operator satisfies
\begin{align}
	&M_i\cdots M_1(MM^*)M_1^*\cdots M_i^*
	\le2^pe^{pi(C_*+5)}S_{\mathrm{base}}^p(\mathbf J_{C_i}+S_{\mathrm{base}})^{-p},
	\quad 0\le i\le b.
	\label{eq:sweep-induction}
\end{align}

If $r>0$, put $C'_b=B_0\cdots B_{b-1}O$ and $f=(\dim P)^2\le q^2$ for the split $B_b=OP$ of Section~\ref{sec:circuit-model}. Embedding a Hilbert--Schmidt orthonormal basis of $C'_b$ into $C_b$ by tensoring with $I_P/\sqrt{\dim P}$ shows that $\mathbf J_{C_b}$ contains $f^{-1}\mathbf J_{C'_b}$ as part of its sum of squares. Since $\mathbf J_{C_b}$ commutes with all represented generators on $C'_b$, it commutes with $\mathbf J_{C'_b}$, and evaluating on their joint eigenspaces gives
\begin{align}
	&\mathbf J_{C'_b}\le f\mathbf J_{C_b},
	\quad [\mathbf J_{C'_b},\mathbf J_{C_b}]=0,
	\quad (\mathbf J_{C_b}+S_{\mathrm{base}})^{-p}
	\le f^p(\mathbf J_{C'_b}+fS_{\mathrm{base}})^{-p}.
	\label{eq:remainder-casimir-comparison}
\end{align}
Set $S_{\mathrm{rem}}=fS_{\mathrm{base}}\le C_dq^{34}$. The final two-block interaction acts on $B_0$ and $PR_0$ with bath $B_1\cdots B_{b-1}O$, so one more application of~\eqref{eq:transport-used} with shift $S_{\mathrm{rem}}$ reaches the full system. Whether or not the remainder is empty, the moment operator $M^2$ of two independent rounds of the clustered star circuit therefore satisfies, after $h$ Casimir transfer steps in the second round,
\begin{align}
	&M^2(M^2)^*\le2^pe^{ph(C_*+5)}S_*^p(\mathbf J_{\mathrm{full}}+S_*)^{-p},
	\quad S_*=
	\begin{cases}
		S_{\mathrm{base}},&r=0,\\
		S_{\mathrm{rem}},&r>0.
	\end{cases}
	\label{eq:two-round-casimir}
\end{align}

The binomial product formula gives, for an absolute constant $c>0$,
\begin{align}
	&H\ge t\log\left(1+\frac{N^2-1}{t}\right),
	\quad H\ge ct_0.
	\label{eq:cutoff-lower}
\end{align}
Indeed, the first bound is at least a constant times $t$ when $t\le N^2$, while for $t\ge N^2$ monotonicity in $t$ and evaluation at $t=N^2$ give a constant times $N^2$. In particular, $1\le T_0\le t$. The block allocation and the bound on $S_*$ ensure
\begin{align}
	&\log S_*\le\log C_d+\frac{\delta_1}{4}\log t_0,
	\quad q^2\le t_0^{2\cdot10^{-4}}.
	\label{eq:block-scale-bounds}
\end{align}
For sufficiently large $n$, $T_0\ge t_0^{\delta_1}/2$, so
\begin{align}
	&\begin{aligned}
		\Delta_n&:=\log(1+T_0/S_*)-h(C_*+5)-\log2\\
		&\ge\frac{3\delta_1}{4}\log t_0-\log(4C_d)-h(C_*+5)
		\ge c_{d,\alpha}n>0.
	\end{aligned}
	\label{eq:positive-contraction}
\end{align}
This lower bound is uniform over $t\ge d^{\alpha n}$ because $h$ is $O_\alpha(1)$ and $\log t_0\ge \alpha n\log d$. On an irrep $\pi\in\mathcal I_t$ of $\mathrm U(N)$ with $j(\pi)>T_0$, the Casimir eigenvalue exceeds $T_0$, and restricting~\eqref{eq:two-round-casimir} to $\pi$ gives
\begin{align}
	&\|M_\pi^2\|\le\exp[-\beta\Delta_n/16].
	\label{eq:sweep-contraction}
\end{align}

To bound the remaining representations of low intrinsic degree $1\le j(\pi)\le T_0$, let $P_i$ be the Haar projector on the two-block support of visit $i$ and put $Q_i=I-P_i$. These supports contain $B_0$ and cover every qudit. Comparing the nearest-neighbor chain Hamiltonian $H_{n,T_0}$ of Lemma~\ref{lem:path-low-degree} across the two-block visits~\cite{SUd-k-Design2023,LZL2411} gives
\begin{align}
	&H_{n,T_0}\le5(n-1)\sum_{i=1}^hQ_i.
	\label{eq:round-path-comparison}
\end{align}
A nearest-neighbor pair $(u,u+1)$ contained in one visit support has $I-P_{u,u+1}$ bounded by that support's $Q_i$. Otherwise, choose a central qudit, interchange it with $u$ using a unitary in $u$'s visit support, and conjugate $I-P_{u,u+1}$ into $(u+1)$'s visit support. The interchange displacement has norm at most $2\|Q_ix\|$, so the resulting norm on $(u,u+1)$ is at most $2\|Q_ix\|+\|Q_jx\|$, whose square is bounded by $5(\|Q_ix\|^2+\|Q_jx\|^2)$. Summing over $1\le u<n$ proves~\eqref{eq:round-path-comparison}.

By Lemma~\ref{lem:path-low-degree}, every nontrivial irrep $\pi\in\mathcal I_t$ with $j(\pi)\le T_0$ satisfies $H_{n,T_0}\ge c_d(T_0)I$. Its size hypothesis holds uniformly at a threshold independent of $\epsilon$, since
\begin{align}
	&2\ell\le5\delta_1\log_dt_0+O_d(1)
	\le10\delta_1n+O_d(1)<n.
	\label{eq:path-size-check}
\end{align}
Consequently $\sum_i\|Q_ix\|^2\ge[5(n-1)A_{T_0}]^{-1}$ for a unit vector in any such irrep. To compare this with the ordered round~\cite{HarrowLow2009,LZL2411}, put $x_0=x$, $x_i=M_ix_{i-1}$, $a_i=\|Q_ix_{i-1}\|$, and $E=1-\|M_\pi x\|^2$. Eq.~\eqref{eq:attachment-singular-gap} and Cauchy--Schwarz give
\begin{align}
	&\begin{aligned}
		&E\ge\delta_q\sum_{i=1}^ha_i^2,
		\quad \|x_i-x_{i-1}\|\le2a_i,\\
		&\sum_{i=1}^h\|Q_ix\|^2
		\le\sum_{i=1}^h\left(a_i+2\sum_{j<i}a_j\right)^2
		\le(2h^2-h)E/\delta_q,
	\end{aligned}
	\label{eq:round-ordered-loss}
\end{align}
since each square is bounded by $(4i-3)\sum_{j\le i}a_j^2$ and $\sum_{i=1}^h(4i-3)=2h^2-h$. Combining the two comparisons proves
\begin{align}
	&\|M_\pi\|\le e^{-\sigma},
	\quad \sigma=\frac{\delta_q}{20(n-1)h^2A_{T_0}},
	\quad 1\le j(\pi)\le T_0.
	\label{eq:ordinary-round-contraction}
\end{align}

Put $C_{\mathrm{low}}=T_0(4N^4)^{T_0}$ and choose
\begin{align}
	&\begin{aligned}\tau_{\mathrm{low}}&=\left\lceil\frac{\log C_{\mathrm{low}}+\Lambda}{\sigma}\right\rceil,\quad \tau_{\mathrm{high}}=\left\lceil\frac{16(2H+\Lambda)}{\beta\Delta_n}\right\rceil,\\ \tau&=\max\{\tau_{\mathrm{low}},\tau_{\mathrm{high}}\}.\end{aligned}
	\label{eq:repetitions}
\end{align}
Execute $2\tau$ independent rounds of the clustered star circuit, with fresh randomness at every visit. Since the rounds are independent, the full-circuit moment operator restricted to each irrep $\pi\in\mathcal I_t$ is $\mathcal M_\pi=M_\pi^{2\tau}$. On the nontrivial low-degree irreps with $1\le j(\pi)\le T_0$, we bound $\|\mathcal M_\pi\|\le\|M_\pi\|^{2\tau}$ via~\eqref{eq:ordinary-round-contraction}, and on the remaining irreps with $j(\pi)>T_0$, we group adjacent rounds into $\tau$ pairs and bound $\|\mathcal M_\pi\|\le\|M_\pi^2\|^\tau$ via~\eqref{eq:sweep-contraction}. Lemmas~\ref{lem:fourier-cp-comparison} and~\ref{lem:balanced-type-count} then give
\begin{align}
	&\|f-1\|_\infty
	\le C_{\mathrm{low}}e^{-2\tau\sigma}
	+e^{2H}e^{-\beta\Delta_n\tau/16}
	\le\epsilon/2+\epsilon/2=\epsilon,
	\label{eq:final-fourier-comparison}
\end{align}
which proves the two-sided CP criterion~\eqref{eq:design-criterion}.

Corollary~\ref{lem:endpoint-cost} compiles each two-block interaction on its $2m$ qudits. There are $h=O_{\alpha}(1)$ interactions per round and each interaction consists of $s=O_d(1)$ cells. Since $m=\Theta_{\alpha}(n)$, one round uses at most $C_{d,\alpha}q^2$ gates and $C_{d,\alpha}q^2/n$ depth. Since $\beta=\kappa_dq^2$ and $\Delta_n\ge c_{d,\alpha}n$, the ceiling defining $\tau_{\mathrm{high}}$ gives the budgets
\begin{align}
	&G_{\mathrm{high}}\le C_{d,\alpha}\left(q^2+\frac{H+\Lambda}{n}\right),
	\quad D_{\mathrm{high}}\le C_{d,\alpha}\left(q^2/n+\frac{H+\Lambda}{n^2}\right)
	\label{eq:sweep-total-cost}
\end{align}
for $2\tau_{\mathrm{high}}$ rounds.

With $\eta_d\in(5,10)$ as defined above, since $d^2<e(d^2+1)<d^4$ for $d\ge2$, the ceiling in $\ell$ changes only constants depending on $d$, and the inverse low-degree gap satisfies $A_{T_0}\asymp_d[\log(4T_0)]^2T_0^{\eta_d}$. Since $\log C_{\mathrm{low}}=O_d(nT_0)$ and $\sigma^{-1}=O_{d,\alpha}(nq^{13}A_{T_0})$, the ceiling defining $\tau_{\mathrm{low}}$ gives
\begin{align}
	&\begin{aligned}
		G_{\mathrm{low}}&\le C_{d,\alpha}\left(q^2+n^2q^{15}A_{T_0}T_0+nq^{15}A_{T_0}\Lambda\right),\\
		D_{\mathrm{low}}&\le C_{d,\alpha}\left(q^2/n+nq^{15}A_{T_0}T_0+q^{15}A_{T_0}\Lambda\right)
	\end{aligned}
	\label{eq:path-total-cost}
\end{align}
for $2\tau_{\mathrm{low}}$ rounds. Since $\tau$ is their maximum, the sum of the low- and high-degree budgets bounds the $2\tau$ rounds.

Since $T_0=\lfloor t_0^{1/64}\rfloor$, we have $A_{T_0}\allowbreak\asymp_d(\log t_0)^2\allowbreak t_0^{\eta_d/64}$, whereas $A_{\mathrm{acc}}=(\log t_0)^2\allowbreak t_0^{\eta_d/32}$. Eq.~\eqref{eq:block-choice} gives $q^{15}\le t_0^{15\cdot10^{-4}}$, and $15\cdot10^{-4}<\eta_d/64$, so $q^{15}A_{T_0}\le C_dA_{\mathrm{acc}}$. Moreover, since $(\eta_d+1)/64+15\cdot10^{-4}<11/64+15\cdot10^{-4}<3/16$, $\log t_0=O_d(n)$ and~\eqref{eq:cutoff-lower} imply
\begin{align}
	&n^2q^{15}A_{T_0}T_0
	\le C_dn^4t_0^{3/16}=o(H/n),
	\quad q^2=o(H/n),
	\label{eq:resource-absorption}
\end{align}
uniformly over $t\ge d^{\alpha n}$, because the ratio of the first bound to $H/n$ is at most $C_dn^5t_0^{-13/16}$ and $t_0\ge d^{\alpha n}$. Dividing by $n$ gives the corresponding depth estimates. Since $\Lambda=\log 2+\log(1/\epsilon)$ and $nA_{\mathrm{acc}}=o(H/n)$, Eqs.~\eqref{eq:sweep-total-cost} and~\eqref{eq:path-total-cost} yield $C_{d,\alpha}(H/n+nA_{\mathrm{acc}}\log(1/\epsilon))$ gates and $C_{d,\alpha}(H/n^2+A_{\mathrm{acc}}\log(1/\epsilon))$ depth.

For $t\ge N^2$, the same clustered star rounds also replace $H/n$ and $H/n^2$ by the $N^2$ and $N^2/n$ caps in~\eqref{eq:whole-register-bounds} directly. At $t_0=\min\{t,N^2\}=N^2$, the block allocation~\eqref{eq:block-choice} with $N_0=O(1)$ and the cutoff $T_0=\lfloor N^{1/32}\rfloor$ are independent of $t$, and~\eqref{eq:two-round-casimir} gives $\|M_\pi^2\|\le(KS_*/(j+S_*))^{p/2}$ with $K=2e^{h(C_*+5)}$ and $S_*\le C_dN^{1/128}$ on every irrep $\pi\in\mathcal I_t$ of intrinsic degree $j=j(\pi)\ge1$. Its highest weight is a nonincreasing integer $N$-tuple in $[-j,j]^N$ with $\sum_i\lambda_i=0$, giving at most $(2j+1)^N$ weights, and Weyl's dimension formula~\cite{Fulton1997,Goodman2009} bounds each squared dimension:
\begin{align}
	&\begin{aligned}
		& d_\pi^2 = \prod_{1\le u<v\le N}\left(1+\frac{\lambda_u-\lambda_v}{v-u}\right)^2\le(2j+1)^{N(N-1)},\\
		& \sum_{\pi:\,j(\pi)=j}d_\pi^2
		\le (2j+1)^{N^2}\le(3j)^{N^2}
		\quad(j\ge1).
	\end{aligned}
	\label{eq:weyl-degree-count}
\end{align}
With $\ell_n=\log(T_0/(KS_*))=\Theta_d(n)$ and $\tau_{\mathrm{all}}=\lceil 4N^2/p+2\Lambda/(p\ell_n)\rceil$, every $\tau\ge\tau_{\mathrm{all}}$ satisfies $p\tau/2\ge 2N^2+\Lambda/\ell_n$ and hence
\begin{align}
	&\sum_{\pi:\,j(\pi)>T_0}d_\pi^2\|M_\pi^{2\tau}\|
	\le\sum_{j>T_0}(3j)^{N^2}\left(\frac{KS_*}{j+S_*}\right)^{2N^2+\Lambda/\ell_n}
	\le e^{-\Lambda}\frac{T_0}{N^2-1}\left(\frac{3K^2S_*^2}{T_0}\right)^{N^2}
	\le\frac{\epsilon}{2}
	\label{eq:all-degree-tail-sum}
\end{align}
for all sufficiently large $n$. Since $2\tau_{\mathrm{all}}$ rounds use $O_{d,\alpha}(N^2+\Lambda/n)$ gates and $O_{d,\alpha}(N^2/n+\Lambda/n^2)$ depth, choosing $\tau=\max\{\tau_{\mathrm{low}},\min\{\tau_{\mathrm{high}},\tau_{\mathrm{all}}\}\}$ for $t\ge N^2$, together with $\tau=\max\{\tau_{\mathrm{low}},\tau_{\mathrm{high}}\}$ for $d^{\alpha n}\le t<N^2$, therefore establishes~\eqref{eq:whole-register-bounds} across all $t\ge d^{\alpha n}$ using only repeated rounds of the clustered star circuit.

For given $\epsilon$, and more generally when $\log(1/\epsilon)=O(\log n)$, the term $nA_{\mathrm{acc}}\log(1/\epsilon)$ is also $o(\min\{N^2,H/n\})$ because $t_0=\min\{t,N^2\}$ and $\eta_d/32<1$. Thus the simultaneous bounds are $O_{d,\alpha,\epsilon}(\min\{N^2,H/n\})$ gates and $O_{d,\alpha,\epsilon}(\min\{N^2/n,H/n^2\})$ depth. When we apply this construction in Section~\ref{sec:general-upper} to local subcircuits on $4\xi$ qudits at error $\delta_a=d^{-\xi}$, we use the explicit round budgets in~\eqref{eq:sweep-total-cost} and~\eqref{eq:path-total-cost}.

\subsection{General upper bound across all orders}\label{sec:general-upper}

To achieve the optimal bounds of Theorem~\ref{thm:main} across the entire range $t\ge\lceil n^\gamma\rceil$, we fix
\begin{align}
	&\ell_\gamma=\left\lceil5+\frac2\gamma\right\rceil,\qquad
	\alpha_0=\frac1{80\ell_\gamma},
	\label{eq:uniform-law-constants}
\end{align}
and treat the exponential and lower-order regimes in turn.

\paragraph{Exponential and higher orders ($t\ge d^{\alpha_0 n}$).} When $t\ge d^{\alpha_0 n}$, the clustered star circuit of Section~\ref{sec:round-contraction} with $\alpha=\alpha_0$ achieves~\eqref{eq:design-criterion} across $2\tau$ independent rounds using $O_{d,\gamma,\epsilon}(\min\{N^2,H/n\})$ gates and $O_{d,\gamma,\epsilon}(\min\{N^2/n,H/n^2\})$ depth by~\eqref{eq:whole-register-bounds} and~\eqref{eq:resource-absorption}. To compare these with~\eqref{eq:main-optimal}, the binomial product bounds and the binomial theorem give
\begin{align}
	&H_{d}(n,t)\asymp t\log(1+N^2/t)+N^2\log(1+t/N^2).
	\label{eq:entropy-comparison}
\end{align}
Indeed, with $M_0=N^2-1$, the two product formulas bound $H$ below by each of $t\log(1+M_0/t)$ and $M_0\log(1+t/M_0)$. Using probabilities $t/(t+M_0)$ and $M_0/(t+M_0)$ in the binomial theorem bounds $H$ above by their sum, and replacing $M_0$ by $N^2$ changes each term by at most an absolute factor.

For $d^{\alpha_0n}\le t\le N^4=d^{4n}$, the denominator $\log[2n(t+1)]$ is comparable to $n$, and $H=O_d(nN^2)$. For $t\ge N^4=d^{4n}$, Eq.~\eqref{eq:entropy-comparison} gives $H=\Theta_d(N^2\log t)$ and $\log[2n(t+1)]=\Theta_d(\log t)$. These estimates prove the uniform comparison
\begin{align}
	&\min\{N^2,H/n\}\asymp_{d,\gamma}\frac{H_{d}(n,t)}{\log[2n(t+1)]},
	\quad t\ge d^{\alpha_0n},
	\label{eq:whole-register-matching}
\end{align}
completing both upper bounds in~\eqref{eq:main-optimal} for $t\ge d^{\alpha_0 n}$. The finitely many smaller $n$ use exact Haar synthesis: for each given $n$, the positive entropy ratio is bounded away from zero for all $t\ge1$ and tends to $N^2-1$ as $t\to\infty$, so an enlarged constant covers the fallback uniformly in $t$.

For the explicit accuracy bound at $t=\lfloor d^{\alpha n}\rfloor$ with $0<\alpha<2$ and arbitrary $\epsilon\in(0,1)$, the clustered star circuit of Section~\ref{sec:round-contraction} has $t_0=t$ and block parameters $N_0,m$ in~\eqref{eq:block-choice} independent of $\epsilon$. Since $H_d(n,t)=\Theta_{d,\alpha}(nt)$ for sufficiently large $n$, Eq.~\eqref{eq:whole-register-bounds} gives the simultaneous bounds
\begin{align}
	&\begin{aligned}
		\mathrm{gates}(U)&\le C_{d,\alpha}\bigl(t+n(\log t)^2t^{\eta_d/32}\log(2/\epsilon)\bigr)\le C'_{d,\alpha}\bigl(t+nt^{5/16}\log(2/\epsilon)\bigr),\\
		\mathrm{depth}(U)&\le C_{d,\alpha}\bigl(t/n+(\log t)^2t^{\eta_d/32}\log(2/\epsilon)\bigr)\le C'_{d,\alpha}\bigl(t/n+t^{5/16}\log(2/\epsilon)\bigr),
	\end{aligned}
	\label{eq:main-upper}
\end{align}
where the second inequality uses $\eta_d=\frac{5[1+\log(d^2+1)]}{2\log d}<10$ so that $(\log t)^2t^{\eta_d/32}\le C_dt^{5/16}$. For given $\epsilon$, this gives $O_{d,\alpha,\epsilon}(t)$ gates and depth $O_{d,\alpha,\epsilon}(t/n).$

\paragraph{Polynomial and sub-exponential orders ($\lceil n^\gamma\rceil\le t<d^{\alpha_0 n}$).} Set $a=\lceil\frac12\log_dt\rceil$, $\xi=\ell_\gamma a=\Theta_{d,\gamma}(\log t)$, $T_a=d^{2a}\in[t,d^2t)$, and $\delta_a=d^{-\xi}$, so $\xi\le n/80$ for all sufficiently large $n$. On $4\xi$ qudits, $T_a=d^{(2/\ell_\gamma)\xi}$ is exponential in $4\xi$, $H_d(4\xi,T_a)=\Theta_{d,\gamma}(\xi T_a)$, and $\log(2/\delta_a)=O_d(\xi)$. Applying the construction of Section~\ref{sec:round-contraction} at order $T_a$ and error $\delta_a$, the round budgets~\eqref{eq:sweep-total-cost} and~\eqref{eq:path-total-cost} yield a local clustered star subcircuit $U_a$ that forms a $\delta_a$-approximate unitary $t$-design in CP order using $O_{d,\gamma}(T_a)=O_{d,\gamma}(t)$ gates and $O_{d,\gamma}(T_a/\xi)=O_{d,\gamma}(t/\log t)$ depth. The same bounds hold on $4\xi+r$ qudits for any remainder $0\le r<2\xi$.

We partition the $n$ qudits into $\kappa=\lfloor n/(2\xi)\rfloor$ contiguous intervals of width $2\xi$, with the last interval absorbing the remainder $r=n-2\kappa\xi<2\xi$, and apply $\kappa-1<n/(2\xi)$ independent local clustered star subcircuits $U_1,\ldots,U_{\kappa-1}$ in the double-layer-glued random circuit layout of Refs.~\cite{Schuster2024lowDepth,DuChengMa2026}. Each $U_{j}$ is drawn from the preceding local construction on the union of the $j$-th and $(j+1)$-th intervals, with the odd-$j$ subcircuits acting in parallel in the first layer and the even-$j$ subcircuits acting in parallel in the second layer. This two-layer circuit $V$ uses $O_{d,\gamma}(\kappa t)=O_{d,\gamma}(nt/\log t)$ gates and $O_{d,\gamma}(t/\xi)=O_{d,\gamma}(t/\log t)$ depth. The two-layer CP gluing bound of Refs.~\cite{Schuster2024lowDepth,DuChengMa2026} applies across the $\kappa-1<n/(2\xi)$ local subcircuits and $\kappa-2$ overlaps of width at least $2\xi\ge\xi$, with overlap parameter $u=t^2/d^\xi$. Since $n\le t^{1/\gamma}$ and $\ell_\gamma=\lceil 5+2/\gamma\rceil$, the CP error $e_V$ satisfies
\begin{align}
	&\log(1+e_V)
	\le (\kappa-1)\delta_a+4(\kappa-2)u
	\le\frac{2n}{\xi}(\delta_a+4u)
	\le\frac{10nt^2}{\xi d^\xi}
	\le\frac{10}{\xi}t^{1/\gamma+2-\ell_\gamma/2}
	\le\frac{10}{\xi\sqrt t},
	\label{eq:accumulated-gluing-error}
\end{align}
so one two-layer circuit has relative CP error $e_V\le\exp\bigl(10/(\xi\sqrt t)\bigr)-1\le t^{-1/2}$ for sufficiently large $n$. Since relative CP errors multiply under independent composition of moment operators, executing $k=\max\bigl\{1,\lceil 2\log(1/\epsilon)/\log t\rceil\bigr\}$ independent repetitions achieves relative CP error at most $e_V^k\le t^{-k/2}\le\epsilon$, and multiplying this two-layer cost by $k\le 1+2\log(2/\epsilon)/\log t$ gives the simultaneous bounds
\begin{align}
	&\begin{aligned}
		\mathrm{gates}(U)&\le C_{d,\gamma}\!\left(\frac{nt}{\log t}+\frac{nt}{(\log t)^2}\log(2/\epsilon)\right),\\
		\mathrm{depth}(U)&\le C_{d,\gamma}\!\left(\frac{t}{\log t}+\frac{t}{(\log t)^2}\log(2/\epsilon)\right),
	\end{aligned}
	\label{eq:poly-main-upper}
\end{align}
which recover $O_{d,\gamma,\epsilon}(nt/\log t)$ gates and $O_{d,\gamma,\epsilon}(t/\log t)$ depth for given $\epsilon$, matching~\eqref{eq:main-optimal} since $H_d(n,t)=\Theta_{d,\gamma}(nt)$ and $\log[2n(t+1)]=\Theta_\gamma(\log t)$.

\subsection{Universal lower bounds}\label{sec:lower-bound}

We now prove universal gate-count and depth lower bounds valid for all $n,t\ge1$, extending earlier $\varepsilon$-net bounds for $t\le d^{n/2}$~\cite{BHH16cmp,Cui2025depth} across the exponential and saturation regimes.

\begin{theorem}\label{thm:universal-lower-bound}
	Let $d\ge2$ and $n,t\ge1$ be integers and $0<\epsilon<1$. Every ensemble satisfying~\eqref{eq:design-criterion} with worst-case gate count $G$ and depth $\Delta$ obeys, for $n\ge2$,
	\begin{align}
		&G\ge\frac{H_d(n,t)}{\log\binom n2+\log\binom{d^4+t-1}{t}},
		\quad \Delta\ge\frac{H_d(n,t)}{n\left(\log\binom n2+\log\binom{d^4+t-1}{t}\right)}.
		\label{eq:dimension-explicit-lower}
	\end{align}
	Consequently, for every given $d\ge2$ there is a constant $c_d>0$ depending only on $d$ such that, for all $n,t\ge1$,
	\begin{align}
		&G\ge c_d\frac{H_{d}(n,t)}{\log[2n(t+1)]},
		\quad \Delta\ge c_d\frac{H_{d}(n,t)}{n\log[2n(t+1)]}.
		\label{eq:universal-lower}
	\end{align}
\end{theorem}

\begin{proof}
	The Choi operator $J(E_t)$ of the Haar moment operator $E_t$ averages rank-one operators formed from the vectorizations of $U^{\otimes t}$, so its support is their linear span. Schur--Weyl duality and the Cauchy identity~\cite{Fulton1997,Goodman2009,RoyScott2009} give its rank as
	\begin{align}
		&\rk J(E_t)=
		\sum_{\substack{\lambda\vdash t\\\ell(\lambda)\le N}}
		\bigl(\dim S_\lambda\mathbb C^N\bigr)^2
		=\binom{N^2+t-1}{t}=e^{H_{d}(n,t)}.
		\label{eq:haar-choi-rank}
	\end{align}
	The second equality follows by decomposing $\mathrm{Sym}^t(\mathbb C^N\otimes\mathbb C^N)$ using the simultaneous permutation invariants in the two Schur--Weyl decompositions. Since $1-\epsilon>0$, the lower CP comparison forces the ensemble's Choi support to contain this entire space.
	
	For $n\ge2$, pad each 1-qudit gate by an identity on a second qudit and pad each circuit to length $G$. There are at most $\binom n2^G$ ordered support sequences. For a given sequence, every coefficient of $U^{\otimes t}$ is homogeneous of degree $t$ in the $d^4$ entries of each gate, giving $\binom{d^4+t-1}{t}$ such monomials per gate. The attainable span along this architecture therefore has dimension at most $\binom{d^4+t-1}{t}^G$. Summing over architectures gives
	\begin{align}
		&H_{d}(n,t)\le G\left(\log\binom n2+
		\log\binom{d^4+t-1}{t}\right)
		\le c_d^{-1}G\log[2n(t+1)].
		\label{eq:architecture-span-lower}
	\end{align}
	This count permits arbitrary continuous gate choices and correlations. For $n=1$, use $d^2$ gate entries and a single support instead. A circuit of depth $\Delta$ has at most $n\Delta$ gate occurrences, proving the depth bound.
\end{proof}

The universal lower bounds in Theorem~\ref{thm:universal-lower-bound} together with~\eqref{eq:poly-main-upper} and~\eqref{eq:whole-register-matching} establish Theorem~\ref{thm:main}.

\subsection{Proofs of implications}\label{sec:implications-proofs}

We now prove Corollaries~\ref{cor:incompressibility} and~\ref{cor:tradeoff}. Both lower bounds compare the number of candidate states or circuits against the concentration of the single-copy Choi state $\ket{u}=(U\otimes I)\ket{\Omega_1}$ of $U\in\mathrm U(N)$, where $N=d^n$ and $\ket{\Omega_1}=N^{-1/2}\sum_{x\in[N]}\ket{x}\otimes\ket{x}$.

\begin{lemma}\label{lem:choi}
	For every integer $t\ge1$, the Choi operator $J(E_t)=\int(\ketbra{u}{u})^{\otimes t}\,dU$ of the Haar moment operator $E_t$ satisfies $\|J(E_t)\|\le e^t t!/N^{2t}\le(et/N^2)^t$. Consequently, if $\mu$ is an $\epsilon$-approximate unitary $t$-design satisfying~\eqref{eq:design-criterion}, then for any density matrix $\sigma$ on $\mathbb C^N\otimes\mathbb C^N$ and any $\tau\in(0,1)$,
	\begin{equation}
		\Pr_{U\sim\mu}\bigl[\langle u|\sigma|u\rangle\ge\tau\bigr]
		\le\tau^{-t}\Tr\bigl(\sigma^{\otimes t}J(\mathcal M_{\mu,t})\bigr)
		\le(1+\epsilon)\left(\frac{et}{\tau N^2}\right)^t.
		\label{eq:tail}
	\end{equation}
\end{lemma}

\begin{proof}
	Up to the canonical permutation of tensor factors identifying $(\mathbb C^N\otimes\mathbb C^N)^{\otimes t}$ with $(\mathbb C^N)^{\otimes t}\otimes(\mathbb C^N)^{\otimes t}$, we have $(\ketbra{u}{u})^{\otimes t}=(U^{\otimes t}\otimes I)|\Omega\rangle\!\langle\Omega|(U^{*\otimes t}\otimes I)$, where $\ket{u}^{\otimes t}$ is the normalized vectorization of $U^{\otimes t}$. Under Schur--Weyl duality $(\mathbb C^N)^{\otimes t}\cong\bigoplus_{\lambda\vdash t,\,\ell(\lambda)\le N}S_\lambda\mathbb C^N\otimes M_\lambda$ with $D_\lambda(N)=\dim S_\lambda\mathbb C^N$ and $f_\lambda=\dim M_\lambda$, Schur orthogonality gives covariance $I/D_\lambda(N)$ on $S_\lambda\mathbb C^N$, so the nonzero eigenvalues of $J(E_t)$ are
	\begin{equation}
		\frac{f_\lambda}{N^tD_\lambda(N)}
		=\frac{t!}{N^t\prod_{(i,j)\in\lambda}(N+j-i)}
		\label{eq:choi-eigenvalues}
	\end{equation}
	by the hook-length and hook-content formulas~\cite{Fulton1997,Goodman2009}. Each column of $\lambda$ of height $h\le N$ contributes at least $N(N-1)\cdots(N-h+1)\ge(N!)^{h/N}\ge(N/e)^h$, so the product in~\eqref{eq:choi-eigenvalues} is at least $(N/e)^t$. Using $t!\le t^t$ gives $\|J(E_t)\|\le(et/N^2)^t$. Finally, the CP inequality $\mathcal M_{\mu,t}\le_{\mathrm{CP}}(1+\epsilon)E_t$ gives $J(\mathcal M_{\mu,t})\le(1+\epsilon)J(E_t)$, and Markov's inequality applied to $\langle u|\sigma|u\rangle^t=\Tr(\sigma^{\otimes t}(\ketbra{u}{u})^{\otimes t})$ yields~\eqref{eq:tail}.
\end{proof}

\begin{proof}[Proof of Corollary~\ref{cor:incompressibility}]
	By Theorem~\ref{thm:main} and~\eqref{eq:exponential-optimal} at $\epsilon=1/4$, for $G=\lfloor d^{\alpha n}\rfloor$ with $0<\alpha<2$, there is an $\epsilon$-approximate unitary $t$-design $\mu$ of order $t=\Theta_{d,\alpha}(G)$ supported on circuits of at most $G$ continuous 1-qudit and 2-qudit gates and depth $O_{d,\alpha}(G/n)$. For any integer $g\ge1$ and $\delta\in(0,1)$, let $\mathcal C_{d,n,g}$ be the set of $n$-qudit unitaries implemented by at most $g$ continuous 1-qudit and 2-qudit gates without ancillas. Absorbing 1-qudit gates into 2-qudit gates for $n\ge2$, each of the $g$ gates acts on one of $\binom n2$ qudit pairs and belongs to $\mathrm U(d^2)$, which has real dimension $d^4$ and admits an operator-norm $(\delta/g)$-net of size at most $(C_dg/\delta)^{d^4}$. Replacing each gate of a circuit $U'\in\mathcal C_{d,n,g}$ by its nearest net element yields a finite net $\mathcal N_g\subset\mathcal C_{d,n,g}$ of size
	\begin{equation}
		|\mathcal N_g|\le\left(\binom n2\left(\frac{C_dg}{\delta}\right)^{d^4}\right)^g=d^{O_d(g\log_d(ng/\delta))}
		\label{eq:continuous-net-size}
	\end{equation}
	such that $\tfrac12\|\mathcal U'-\mathcal V\|_\diamond\le\|U'-V\|\le\delta$ for some $V\in\mathcal N_g$. Set $\delta=(1-\varepsilon)/2$. If $C_\varepsilon(U)\le g$, then some $U'\in\mathcal C_{d,n,g}$ satisfies $\tfrac12\|\mathcal U'-\mathcal U\|_\diamond\le\varepsilon$, so the nearest $V\in\mathcal N_g$ satisfies $\tfrac12\|\mathcal V-\mathcal U\|_\diamond\le\varepsilon+\delta=(1+\varepsilon)/2$. Its Choi state $\ket{v}=(V\otimes I)\ket{\Omega_1}$ therefore obeys $\sqrt{1-|\langle u|v\rangle|^2}\le\tfrac12\|\mathcal V-\mathcal U\|_\diamond$, giving $|\langle u|v\rangle|^2\ge(1-\varepsilon)/2=:\tau$. Applying Lemma~\ref{lem:choi} with $\sigma=\ketbra{v}{v}$ and taking a union bound over $V\in\mathcal N_g$ gives
	\begin{equation}
		\Pr_{U\sim\mu}\bigl[C_\varepsilon(U)\le g\bigr]
		\le|\mathcal N_g|\,(1+\epsilon)\left(\frac{et}{\tau d^{2n}}\right)^t
		=d^{O_{d,\varepsilon}(g\log_d(ng))-\Omega_{d,\alpha,\varepsilon}(nG)}.
		\label{eq:incompressibility-union}
	\end{equation}
	For $g\le G=\lfloor d^{\alpha n}\rfloor$, the factor $\log_d(ng)\le O_\alpha(n)$ in the net exponent matches the factor of $n$ in $\Omega(nt)=\Omega_{d,\alpha}(nG)$. Choosing $g=\lfloor c_{d,\alpha,\varepsilon}G\rfloor$ with $c_{d,\alpha,\varepsilon}>0$ sufficiently small gives $C_\varepsilon(U)\ge\Omega_{d,\alpha,\varepsilon}(G)$ and $\Delta_\varepsilon(U)\ge C_\varepsilon(U)/n=\Omega_{d,\alpha,\varepsilon}(G/n)$ with probability at least $1-d^{-\Omega_{d,\alpha,\varepsilon}(nG)}$, while the sampled circuit itself provides the matching upper bounds.
\end{proof}

\begin{proof}[Proof of Corollary~\ref{cor:tradeoff}]
	Consider all $L$-gate adaptive $\mathcal G$-circuits on $Q$ qubits acting on the input state $\ket{\Omega_1}$ (on the $n$ input qubits and $n$ reference qubits) together with $Q-n$ ancilla qubits initialized in $\ket 0$. Given a sequence of measurement outcomes and classical choices, refine each reset by a computational-basis measurement before resetting to $\ket 0$. A sequence of $j\le L$ gates from $\mathcal G=\{H,T,\mathrm{CNOT}\}$ has at most $(cQ^2)^j$ choices of gate types and qubit locations. On each of the $Q$ qubits, between consecutive gates and after the last gate, any nonzero sequence of computational-basis measurements and resets reduces up to a scalar to one of $\{I,\ketbra{0}{0},\ketbra{1}{1},\ketbra{0}{1}\}$. There are at most $2j$ such post-gate intervals and $n$ initial intervals on the input qubits, contributing at most $4^{2j+n}$ choices, together with $Q^n$ choices for the $n$ output qubits. Normalization and partial trace then uniquely determine the conditional output state on the $n$ output qubits and reference, so across all $L$-gate adaptive $\mathcal G$-circuits on $Q$ qubits and all measurement outcomes, the possible normalized conditional states belong to a set $\mathcal S_{Q,L}$ of size at most
	\begin{equation}
		|\mathcal S_{Q,L}|\le Q^n4^n\sum_{j=0}^L(CQ^2)^j=2^{O((L+n)\log Q)}.
		\label{eq:branch-count}
	\end{equation}
	If an adaptive $\mathcal G$-circuit implements a channel $\mathcal E$ with $\tfrac12\|\mathcal E-\mathcal U\|_\diamond\le\varepsilon$, then its Choi state $\rho_{\mathcal E}=(\mathcal E\otimes\mathcal I)(\ketbra{\Omega_1}{\Omega_1})$ satisfies $\langle u|\rho_{\mathcal E}|u\rangle\ge 1-\tfrac12\|\rho_{\mathcal E}-\ketbra{u}{u}\|_1\ge 1-\varepsilon$. Since $\rho_{\mathcal E}$ is a convex combination of conditional output states $\sigma_m\in\mathcal S_{Q,L}$ over the measurement outcomes $m$, at least one branch $m$ satisfies $\langle u|\sigma_m|u\rangle\ge 1-\varepsilon$. By Theorem~\ref{thm:main} at $d=2$ and $\epsilon=1/4$, there is an $\epsilon$-approximate unitary $t$-design $\mu$ supported on $\mathcal C_{n,G}$ of order $t=\Theta_\alpha(G)$, and Lemma~\ref{lem:choi} with $\tau=1-\varepsilon$ and $N=2^n$ bounds the probability that a fixed $\sigma\in\mathcal S_{Q,L}$ satisfies $\langle u|\sigma|u\rangle\ge 1-\varepsilon$ by $2^{-\Omega_{\alpha,\varepsilon}(nG)}$. Covering $\supp(\mu)\subset\mathcal C_{n,G}$ therefore requires $|\mathcal S_{Q,L}|\ge 2^{\Omega_{\alpha,\varepsilon}(nG)}$, which gives $(L+n)\log Q\ge\Omega_{\alpha,\varepsilon}(nG)$ and hence~\eqref{eq:lower} since $Q\le G=\lfloor 2^{\alpha n}\rfloor$. Setting $L=O(G)$ in~\eqref{eq:lower} gives $Q\ge 2^{\Omega_{\alpha,\varepsilon}(n)}=G^{\Omega_{\alpha,\varepsilon}(1)}$, which combines with the $L=O(G)$ compiler on $Q=G^{\Theta(1)}$ qubits of Ref.~\cite{compilation}.
\end{proof}

\section{Discussion}\label{section:discussion}

In this work, we have established the simultaneously optimal total gate count and circuit depth for approximate unitary $t$-designs in CP order across all orders $t\ge\lceil n^\gamma\rceil$, yielding tight exponential-regime bounds for quantum circuit incompressibility and adaptive circuit compilation. By introducing clustered star circuits and analyzing their high moments, we obtain these optimal scalings and open several directions for future work.

A first question is whether simpler correlated distributions suffice to reach optimal scaling, and whether the clustered star layout can be replaced by more general interaction graphs. Unstructured circuits of independent Haar-random two-qubit gates satisfy an $\Omega(nt)$ lower bound on gate count~\cite{Li2026unstructured}, so some circuit structure or gate correlation is needed for optimality. A second question is what optimal gate count and depth can be achieved with a discrete universal gate set. Standard gate-by-gate compilation of our continuous construction incurs a substantial overhead under multiplicative error, and our Casimir analysis relies directly on continuous gates. Resolving this question will need constructions and analytical methods specific to discrete gate sets. Moreover, recent work has established strong convergence of independent Haar unitaries in high-dimensional irreps of $\mathrm U(d^n)$~\cite{MageedelaSalle2026,CGVvH2026}. Implementing the full Haar measure requires $\Theta(d^{2n})$ gates, whereas approximate $t$-designs match its moments with far fewer gates. Our methods may provide a route to establishing strong convergence for quantum circuits and determining how few gates suffice.

\section*{Acknowledgments}

This work is supported in part by NSFC under Grant No.~12475023, the Dushi Program, and startup funding from YMSC.

The authors developed the key insights and strategies, building on their prior work on spectral gaps and convergence in random quantum circuits including~\cite{SUd-k-Design2023,SUd-k-Design2023Application,LZL2411,KLL2411}. Generative AI tools assisted with completing the proof details and aspects of the presentation. The authors take full responsibility for the content of the paper.

\printbibliography

@article{harrow2021separation,
	author = {Harrow, Aram W. and Kong, Linghang and Liu, Zi-Wen and Mehraban, Saeed and Shor, Peter W.},
	title = {{Separation of Out-Of-Time-Ordered Correlation and Entanglement}},
	journal = {PRX Quantum},
	volume = {2},
	number = {2},
	pages = {020339},
	year = {2021},
	doi = {10.1103/PRXQuantum.2.020339},
	eprint = {1906.02219},
	archivePrefix = {arXiv}
}

@article{kong2022near,
	author = {Kong, Linghang and Liu, Zi-Wen},
	title = {{Near-Optimal Covariant Quantum Error-Correcting Codes from Random Unitaries with Symmetries}},
	journal = {PRX Quantum},
	volume = {3},
	number = {2},
	pages = {020314},
	year = {2022},
	doi = {10.1103/PRXQuantum.3.020314},
	eprint = {2102.11835},
	archivePrefix = {arXiv}
}

@article{liu2021approximate,
	author = {Liu, Zi-Wen and Zhou, Sisi},
	title = {{Approximate symmetries and quantum error correction}},
	journal = {npj Quantum Information},
	volume = {9},
	pages = {119},
	year = {2023},
	doi = {10.1038/s41534-023-00788-4},
	eprint = {2111.06355},
	archivePrefix = {arXiv}
}

@article{Liu_2018,
	author = {Liu, Zi-Wen and Lloyd, Seth and Zhu, Elton and Zhu, Huangjun},
	title = {{Entanglement, quantum randomness, and complexity beyond scrambling}},
	journal = {Journal of High Energy Physics},
	volume = {2018},
	number = {7},
	pages = {41},
	year = {2018},
	doi = {10.1007/JHEP07(2018)041},
	eprint = {1703.08104},
	archivePrefix = {arXiv}
}

@article{PhysRevLett.120.130502,
	author = {Liu, Zi-Wen and Lloyd, Seth and Zhu, Elton Yechao and Zhu, Huangjun},
	title = {{Generalized Entanglement Entropies of Quantum Designs}},
	journal = {Physical Review Letters},
	volume = {120},
	number = {13},
	pages = {130502},
	year = {2018},
	doi = {10.1103/PhysRevLett.120.130502},
	eprint = {1709.04313},
	archivePrefix = {arXiv}
}

@article{Zhou2021newperspectives,
	author = {Zhou, Sisi and Liu, Zi-Wen and Jiang, Liang},
	title = {{New perspectives on covariant quantum error correction}},
	journal = {Quantum},
	volume = {5},
	pages = {521},
	year = {2021},
	doi = {10.22331/q-2021-08-09-521},
	eprint = {2005.11918},
	archivePrefix = {arXiv}
}

@article{SUd-k-Design2023,
	author = {Li, Zimu and Zheng, Han and Liu, Junyu and Jiang, Liang and Liu, Zi-Wen},
	title = {{Designs from Local Random Quantum Circuits with {$\mathrm{SU}(d)$} Symmetry}},
	journal = {PRX Quantum},
	volume = {5},
	number = {4},
	pages = {040349},
	year = {2024},
	doi = {10.1103/PRXQuantum.5.040349},
	eprint = {2309.08155},
	archivePrefix = {arXiv}
}

@article{SUd-k-Design2023Application,
	author = {Li, Zimu and Zheng, Han and Wang, Yunfei and Jiang, Liang and Liu, Zi-Wen and Liu, Junyu},
	title = {{SU(d)-symmetric random unitaries: quantum scrambling, error correction, and machine learning}},
	journal = {npj Quantum Information},
	volume = {11},
	pages = {158},
	year = {2025},
	doi = {10.1038/s41534-025-01045-6},
	eprint = {2309.16556},
	archivePrefix = {arXiv}
}

@article{zyczkowski2003volume,
	author = {{\.{Z}}yczkowski, Karol and Sommers, Hans-J{\"u}rgen},
	title = {{Hilbert--Schmidt volume of the set of mixed quantum states}},
	journal = {Journal of Physics A: Mathematical and General},
	volume = {36},
	number = {39},
	pages = {10115--10130},
	year = {2003},
	doi = {10.1088/0305-4470/36/39/310},
	eprint = {quant-ph/0302197},
	archivePrefix = {arXiv}
}

@article{cai2010singular,
	author = {Cai, Jian-Feng and Cand{\`e}s, Emmanuel J. and Shen, Zuowei},
	title = {{A Singular Value Thresholding Algorithm for Matrix Completion}},
	journal = {SIAM Journal on Optimization},
	volume = {20},
	number = {4},
	pages = {1956--1982},
	year = {2010},
	doi = {10.1137/080738970}
}

@misc{BaerHaah2026,
	author = {Baer, Tim and Haah, Jeongwan},
	title = {{Random unitary circuits with constant spectral gap}},
	howpublished = {arXiv:2607.20919},
	year = {2026},
	eprint = {2607.20919},
	archivePrefix = {arXiv},
	note = {Version 3, 1 November 2026}
}

@misc{knill1995approximationquantumcircuits,
	author = {Knill, Emanuel},
	title = {{Approximation by Quantum Circuits}},
	howpublished = {arXiv:quant-ph/9508006},
	year = {1995},
	eprint = {quant-ph/9508006},
	archivePrefix = {arXiv}
}

@article{BHH16prl,
	author = {Brand{\~a}o, Fernando G. S. L. and Harrow, Aram W. and Horodecki, Micha{\l}},
	title = {{Efficient Quantum Pseudorandomness}},
	journal = {Physical Review Letters},
	volume = {116},
	number = {17},
	pages = {170502},
	year = {2016},
	doi = {10.1103/PhysRevLett.116.170502},
	eprint = {1208.0692},
	archivePrefix = {arXiv},
	primaryClass = {quant-ph}
}

@article{BHH16cmp,
	author = {Brand{\~a}o, Fernando G. S. L. and Harrow, Aram W. and Horodecki, Micha{\l}},
	title = {{Local Random Quantum Circuits are Approximate Polynomial-Designs}},
	journal = {Communications in Mathematical Physics},
	volume = {346},
	number = {2},
	pages = {397--434},
	year = {2016},
	doi = {10.1007/s00220-016-2706-8},
	eprint = {1208.0692},
	archivePrefix = {arXiv}
}

@article{Haah2024Pauli,
	author = {Haah, Jeongwan and Liu, Yunchao and Tan, Xinyu},
	title = {{Efficient Approximate Unitary Designs from Random Pauli Rotations}},
	journal = {Communications in Mathematical Physics},
	volume = {406},
	number = {12},
	pages = {309},
	year = {2025},
	doi = {10.1007/s00220-025-05480-6},
	eprint = {2402.05239},
	archivePrefix = {arXiv}
}

@inproceedings{Haferkamp2024linear,
	author = {Chen, Chi-Fang and Haah, Jeongwan and Haferkamp, Jonas and Liu, Yunchao and Metger, Tony and Tan, Xinyu},
	title = {{Incompressibility and Spectral Gaps of Random Circuits}},
	booktitle = {2025 IEEE 66th Annual Symposium on Foundations of Computer Science (FOCS)},
	pages = {1304--1312},
	publisher = {IEEE},
	year = {2025},
	doi = {10.1109/FOCS63196.2025.00069},
	eprint = {2406.07478},
	archivePrefix = {arXiv}
}

@article{Schuster2024lowDepth,
	author = {Schuster, Thomas and Haferkamp, Jonas and Huang, Hsin-Yuan},
	title = {{Random unitaries in extremely low depth}},
	journal = {Science},
	volume = {389},
	number = {6755},
	pages = {92--96},
	year = {2025},
	doi = {10.1126/science.adv8590},
	eprint = {2407.07754},
	archivePrefix = {arXiv}
}

@book{Meckes2019,
	author = {Meckes, Elizabeth S.},
	title = {{The Random Matrix Theory of the Classical Compact Groups}},
	series = {Cambridge Tracts in Mathematics},
	volume = {212},
	publisher = {Cambridge University Press},
	year = {2019},
	doi = {10.1017/9781108303453},
	isbn = {9781108419529}
}

@book{bcss1998complexity,
	author = {Blum, Lenore and Cucker, Felipe and Shub, Michael and Smale, Steve},
	title = {{Complexity and Real Computation}},
	publisher = {Springer},
	address = {New York},
	year = {1998},
	doi = {10.1007/978-1-4612-0701-6}
}

@article{Bullock2005qudit,
	author = {Bullock, Stephen S. and O'Leary, Dianne P. and Brennen, Gavin K.},
	title = {{Asymptotically Optimal Quantum Circuits for {$d$}-Level Systems}},
	journal = {Physical Review Letters},
	volume = {94},
	number = {23},
	pages = {230502},
	year = {2005},
	doi = {10.1103/PhysRevLett.94.230502},
	eprint = {quant-ph/0410116},
	archivePrefix = {arXiv}
}

@misc{KLL2411,
	author = {Kong, Linghang and Li, Zimu and Liu, Zi-Wen},
	title = {{Convergence efficiency of quantum gates and circuits}},
	howpublished = {arXiv:2411.04898},
	year = {2024},
	eprint = {2411.04898},
	archivePrefix = {arXiv},
	primaryClass = {quant-ph}
}

@misc{LZL2411,
	author = {Li, Zimu and Zheng, Han and Liu, Zi-Wen},
	title = {{Efficient quantum pseudorandomness under conservation laws}},
	howpublished = {arXiv:2411.04893},
	year = {2024},
	eprint = {2411.04893},
	archivePrefix = {arXiv},
	note = {Version 2, 27 December 2024}
}

@misc{DuChengMa2026,
	author = {Du, Zhenyu and Cheng, Siyuan and Ma, Xiongfeng},
	title = {{Low-Depth Random Unitaries without Ancillae}},
	howpublished = {arXiv:2609.06528},
	year = {2026},
	eprint = {2609.06528},
	archivePrefix = {arXiv},
	primaryClass = {quant-ph},
	doi = {10.48550/arXiv.2609.06528},
	note = {Preprint, version 1}
}

@misc{LiuHelsen2026,
	author = {Liu, Guoding and Helsen, Jonas},
	title = {{(Almost) quadruply optimal unitary designs in 1D}},
	howpublished = {arXiv:2608.18650},
	year = {2026},
	eprint = {2608.18650},
	archivePrefix = {arXiv},
	primaryClass = {quant-ph},
	doi = {10.48550/arXiv.2608.18650},
	note = {Preprint, version 1}
}

@article{GaoRouze2022,
	author = {Gao, Li and Rouz{\'e}, Cambyse},
	title = {{Complete Entropic Inequalities for Quantum Markov Chains}},
	journal = {Archive for Rational Mechanics and Analysis},
	volume = {245},
	number = {1},
	pages = {183--238},
	year = {2022},
	doi = {10.1007/s00205-022-01785-1},
	eprint = {2102.04146},
	archivePrefix = {arXiv}
}

@article{Sun2023depth,
	author = {Sun, Xiaoming and Tian, Guojing and Yang, Shuai and Yuan, Pei and Zhang, Shengyu},
	title = {{Asymptotically Optimal Circuit Depth for Quantum State Preparation and General Unitary Synthesis}},
	journal = {IEEE Transactions on Computer-Aided Design of Integrated Circuits and Systems},
	volume = {42},
	number = {10},
	pages = {3301--3314},
	year = {2023},
	doi = {10.1109/TCAD.2023.3244885},
	eprint = {2108.06150},
	archivePrefix = {arXiv}
}

@article{Yuan2024connectivity,
	author = {Yuan, Pei and Allcock, Jonathan and Zhang, Shengyu},
	title = {{Does Qubit Connectivity Impact Quantum Circuit Complexity?}},
	journal = {IEEE Transactions on Computer-Aided Design of Integrated Circuits and Systems},
	volume = {43},
	number = {2},
	pages = {520--533},
	year = {2024},
	doi = {10.1109/TCAD.2023.3311734},
	eprint = {2211.05413},
	archivePrefix = {arXiv},
	primaryClass = {quant-ph}
}

@misc{Cui2025depth,
	author = {Cui, Laura and Schuster, Thomas and Brand{\~a}o, Fernando and Huang, Hsin-Yuan},
	title = {{Unitary designs in nearly optimal depth}},
	year = {2025},
	eprint = {2507.06216},
	archivePrefix = {arXiv},
	primaryClass = {quant-ph},
	doi = {10.48550/arXiv.2507.06216},
	note = {Preprint, version 2, 19 July 2025}
}

@article{HarrowLow2009,
	author = {Harrow, Aram W. and Low, Richard A.},
	title = {{Random Quantum Circuits are Approximate 2-designs}},
	journal = {Communications in Mathematical Physics},
	volume = {291},
	number = {1},
	pages = {257--302},
	year = {2009},
	doi = {10.1007/s00220-009-0873-6},
	eprint = {0802.1919},
	archivePrefix = {arXiv},
	primaryClass = {quant-ph}
}

@article{Znidaric2008,
	author = {{\v Z}nidari{\v c}, Marko},
	title = {{Exact convergence times for generation of random bipartite entanglement}},
	journal = {Physical Review A},
	volume = {78},
	number = {3},
	pages = {032324},
	year = {2008},
	doi = {10.1103/PhysRevA.78.032324},
	eprint = {0809.0554},
	archivePrefix = {arXiv},
	primaryClass = {quant-ph}
}

@article{BrownViola2010,
	author = {Brown, Winton G. and Viola, Lorenza},
	title = {{Convergence Rates for Arbitrary Statistical Moments of Random Quantum Circuits}},
	journal = {Physical Review Letters},
	volume = {104},
	number = {25},
	pages = {250501},
	year = {2010},
	doi = {10.1103/PhysRevLett.104.250501},
	eprint = {0910.0913},
	archivePrefix = {arXiv},
	primaryClass = {quant-ph}
}

@article{HaferkampHunterJones2021,
	author = {Haferkamp, Jonas and Hunter-Jones, Nicholas},
	title = {{Improved spectral gaps for random quantum circuits: Large local dimensions and all-to-all interactions}},
	journal = {Physical Review A},
	volume = {104},
	number = {2},
	pages = {022417},
	year = {2021},
	doi = {10.1103/PhysRevA.104.022417},
	eprint = {2012.05259},
	archivePrefix = {arXiv},
	primaryClass = {quant-ph}
}

@misc{Xu2026diagonal,
	author = {Xu, Chengzhuo and Chen, Xiao and Liu, Zhihao and Li, Zhigang},
	title = {{Asymptotically Optimal Circuit Depth for Diagonal Unitary Synthesis and Compilation on Two-Dimensional Grids}},
	howpublished = {arXiv:2606.17589},
	year = {2026},
	eprint = {2606.17589},
	archivePrefix = {arXiv},
	primaryClass = {quant-ph},
	doi = {10.48550/arXiv.2606.17589},
	note = {Preprint, version 1, 16 June 2026}
}

@article{HarrowMehraban2023,
	author = {Harrow, Aram W. and Mehraban, Saeed},
	title = {{Approximate Unitary $t$-Designs by Short Random Quantum Circuits Using Nearest-Neighbor and Long-Range Gates}},
	journal = {Communications in Mathematical Physics},
	volume = {401},
	number = {2},
	pages = {1531--1626},
	year = {2023},
	doi = {10.1007/s00220-023-04675-z},
	eprint = {1809.06957},
	archivePrefix = {arXiv},
	primaryClass = {quant-ph}
}

@book{Goodman2009,
	author = {Goodman, Roe and Wallach, Nolan R.},
	title = {{Symmetry, Representations, and Invariants}},
	publisher = {Springer New York},
	year = {2009},
	doi = {10.1007/978-0-387-79852-3},
	url = {https://doi.org/10.1007/978-0-387-79852-3}
}

@book{Fulton1997,
	author = {Fulton, William},
	title = {{Young Tableaux: With Applications to Representation Theory and Geometry}},
	publisher = {Cambridge University Press},
	address = {Cambridge},
	year = {1997},
	isbn = {9780511626241}
}

@book{watrous_2018,
	author = {Watrous, John},
	title = {{The Theory of Quantum Information}},
	publisher = {Cambridge University Press},
	address = {Cambridge},
	year = {2018},
	doi = {10.1017/9781316848142}
}

@article{BrownSusskind2018,
	author = {Brown, Adam R. and Susskind, Leonard},
	title = {{Second law of quantum complexity}},
	journal = {Physical Review D},
	volume = {97},
	number = {8},
	pages = {086015},
	year = {2018},
	doi = {10.1103/PhysRevD.97.086015},
	eprint = {1701.01107},
	archivePrefix = {arXiv},
	primaryClass = {hep-th}
}

@article{Brandao2021complexity,
	author = {Brand{\~a}o, Fernando G. S. L. and Chemissany, Wissam and Hunter-Jones, Nicholas and Kueng, Richard and Preskill, John},
	title = {{Models of quantum complexity growth}},
	journal = {PRX Quantum},
	volume = {2},
	number = {3},
	pages = {030316},
	year = {2021},
	doi = {10.1103/PRXQuantum.2.030316},
	eprint = {1912.04297},
	archivePrefix = {arXiv},
	primaryClass = {hep-th}
}

@article{Haferkamp2022,
	author = {Haferkamp, Jonas},
	title = {{Random quantum circuits are approximate unitary $t$-designs in depth $O(nt^{5+o(1)})$}},
	journal = {Quantum},
	volume = {6},
	pages = {795},
	year = {2022},
	doi = {10.22331/q-2022-09-08-795},
	eprint = {2203.16571},
	archivePrefix = {arXiv},
	primaryClass = {quant-ph}
}

@misc{Li2026,
	author = {Li, Zhi},
	title = {{One Gate at a Time: Complexity Growth in Random Quantum Circuits}},
	howpublished = {arXiv:2609.17457},
	year = {2026},
	eprint = {2609.17457},
	archivePrefix = {arXiv},
	primaryClass = {quant-ph},
	doi = {10.48550/arXiv.2609.17457},
	note = {Preprint, version 1}
}

@article{RossSelinger2016,
	author = {Ross, Neil J. and Selinger, Peter},
	title = {{Optimal ancilla-free Clifford+$T$ approximation of $z$-rotations}},
	journal = {Quantum Information and Computation},
	volume = {16},
	number = {11--12},
	pages = {901--953},
	year = {2016},
	doi = {10.26421/QIC16.11-12-1},
	eprint = {1403.2975},
	archivePrefix = {arXiv},
	primaryClass = {quant-ph}
}

@misc{compilation,
	author = {Zhang, Chenyi and Tan, Xinyu and Kothari, Robin and Gosset, David and Gidney, Craig},
	title = {{Quantum circuit compilation with constant overhead}},
	howpublished = {arXiv:2609.39092},
	year = {2026},
	eprint = {2609.39092},
	archivePrefix = {arXiv},
	primaryClass = {quant-ph},
	doi = {10.48550/arXiv.2609.39092},
	note = {Preprint, version 1}
}

@article{CaputoLiggettRichthammer2010,
	author       = {Caputo, Pietro and Liggett, Thomas M. and Richthammer, Thomas},
	title        = {Proof of {Aldous'} spectral gap conjecture},
	journal      = {Journal of the American Mathematical Society},
	volume       = {23},
	number       = {3},
	pages        = {831--851},
	year         = {2010},
	doi          = {10.1090/S0894-0347-10-00659-4},
	eprint       = {0906.1238},
	archivePrefix = {arXiv},
	primaryClass = {math.PR}
}

@article{Nahum2017entanglement,
	author = {Nahum, Adam and Ruhman, Jonathan and Vijay, Sagar and Haah, Jeongwan},
	title = {{Quantum Entanglement Growth under Random Unitary Dynamics}},
	journal = {Physical Review X},
	volume = {7},
	number = {3},
	pages = {031016},
	year = {2017},
	doi = {10.1103/PhysRevX.7.031016},
	eprint = {1608.06950},
	archivePrefix = {arXiv},
	primaryClass = {cond-mat.stat-mech}
}

@article{Nahum2018operator,
	author = {Nahum, Adam and Vijay, Sagar and Haah, Jeongwan},
	title = {{Operator Spreading in Random Unitary Circuits}},
	journal = {Physical Review X},
	volume = {8},
	number = {2},
	pages = {021016},
	year = {2018},
	doi = {10.1103/PhysRevX.8.021016},
	eprint = {1705.08975},
	archivePrefix = {arXiv},
	primaryClass = {cond-mat.str-el}
}

@article{vonKeyserlingk2018operator,
	author = {von Keyserlingk, Curt W. and Rakovszky, Tibor and Pollmann, Frank and Sondhi, Shivaji L.},
	title = {{Operator Hydrodynamics, OTOCs, and Entanglement Growth in Systems without Conservation Laws}},
	journal = {Physical Review X},
	volume = {8},
	number = {2},
	pages = {021013},
	year = {2018},
	doi = {10.1103/PhysRevX.8.021013},
	eprint = {1705.08910},
	archivePrefix = {arXiv},
	primaryClass = {cond-mat.str-el}
}

@article{Fisher2023random,
	author = {Fisher, Matthew P. A. and Khemani, Vedika and Nahum, Adam and Vijay, Sagar},
	title = {{Random Quantum Circuits}},
	journal = {Annual Review of Condensed Matter Physics},
	volume = {14},
	pages = {335--379},
	year = {2023},
	doi = {10.1146/annurev-conmatphys-031720-030658},
	eprint = {2207.14280},
	archivePrefix = {arXiv},
	primaryClass = {quant-ph}
}

@article{HaydenPreskill2007,
	author = {Hayden, Patrick and Preskill, John},
	title = {{Black holes as mirrors: quantum information in random subsystems}},
	journal = {Journal of High Energy Physics},
	volume = {2007},
	number = {09},
	pages = {120},
	year = {2007},
	doi = {10.1088/1126-6708/2007/09/120},
	eprint = {0708.4025},
	archivePrefix = {arXiv},
	primaryClass = {hep-th}
}

@article{RobertsYoshida2017,
	author = {Roberts, Daniel A. and Yoshida, Beni},
	title = {{Chaos and complexity by design}},
	journal = {Journal of High Energy Physics},
	volume = {2017},
	number = {04},
	pages = {121},
	year = {2017},
	doi = {10.1007/JHEP04(2017)121},
	eprint = {1610.04903},
	archivePrefix = {arXiv},
	primaryClass = {quant-ph}
}

@article{Hayden2008decoupling,
	author = {Hayden, Patrick and Horodecki, Micha{\l} and Winter, Andreas and Yard, Jon},
	title = {{A Decoupling Approach to the Quantum Capacity}},
	journal = {Open Systems \& Information Dynamics},
	volume = {15},
	number = {01},
	pages = {7--19},
	year = {2008},
	doi = {10.1142/S1230161208000043},
	eprint = {quant-ph/0702005},
	archivePrefix = {arXiv}
}

@article{Dankert2009exact,
	author = {Dankert, Christoph and Cleve, Richard and Emerson, Joseph and Livine, Etera},
	title = {{Exact and approximate unitary 2-designs and their application to fidelity estimation}},
	journal = {Physical Review A},
	volume = {80},
	number = {1},
	pages = {012304},
	year = {2009},
	doi = {10.1103/PhysRevA.80.012304},
	eprint = {quant-ph/0606161},
	archivePrefix = {arXiv}
}

@article{Magesan2011scalable,
	author = {Magesan, Easwar and Gambetta, Jay M. and Emerson, Joseph},
	title = {{Scalable and Robust Randomized Benchmarking of Quantum Processes}},
	journal = {Physical Review Letters},
	volume = {106},
	number = {18},
	pages = {180504},
	year = {2011},
	doi = {10.1103/PhysRevLett.106.180504},
	eprint = {1009.3639},
	archivePrefix = {arXiv},
	primaryClass = {quant-ph}
}

@article{Huang2020predicting,
	author = {Huang, Hsin-Yuan and Kueng, Richard and Preskill, John},
	title = {{Predicting many properties of a quantum system from very few measurements}},
	journal = {Nature Physics},
	volume = {16},
	number = {10},
	pages = {1050--1057},
	year = {2020},
	doi = {10.1038/s41567-020-0932-7},
	eprint = {2002.08953},
	archivePrefix = {arXiv},
	primaryClass = {quant-ph}
}

@article{Elben2023randomized,
	author = {Elben, Andreas and Flammia, Steven T. and Huang, Hsin-Yuan and Kueng, Richard and Preskill, John and Vermersch, Beno{\^i}t and Zoller, Peter},
	title = {{The randomized measurement toolbox}},
	journal = {Nature Reviews Physics},
	volume = {5},
	number = {1},
	pages = {9--24},
	year = {2023},
	doi = {10.1038/s41586-022-00545-6},
	eprint = {2203.11374},
	archivePrefix = {arXiv},
	primaryClass = {quant-ph}
}

@inproceedings{BrownFawzi2013short,
	author = {Brown, William and Fawzi, Omar},
	title = {{Short random circuits define good quantum error correcting codes}},
	booktitle = {Proceedings of the 2013 IEEE International Symposium on Information Theory (ISIT)},
	pages = {346--350},
	year = {2013},
	doi = {10.1109/ISIT.2013.6620245},
	eprint = {1210.6644},
	archivePrefix = {arXiv},
	primaryClass = {quant-ph}
}

@article{Boixo2018characterizing,
	author = {Boixo, Sergio and Isakov, Sergei V. and Smelyanskiy, Vadim N. and Babbush, Ryan and Ding, Nan and Jiang, Zhang and Bremner, Michael J. and Martinis, John M. and Neven, Hartmut},
	title = {{Characterizing quantum supremacy in near-term devices}},
	journal = {Nature Physics},
	volume = {14},
	number = {6},
	pages = {595--600},
	year = {2018},
	doi = {10.1038/s41567-018-0124-x},
	eprint = {1608.00263},
	archivePrefix = {arXiv},
	primaryClass = {quant-ph}
}

@article{Haferkamp2022linear,
	author = {Haferkamp, Jonas and Faist, Philippe and Kothari, Naga B. T. and Eisert, Jens},
	title = {{Linear growth of quantum circuit complexity}},
	journal = {Nature Physics},
	volume = {18},
	number = {5},
	pages = {528--532},
	year = {2022},
	doi = {10.1038/s41567-022-01539-6},
	eprint = {2106.05305},
	archivePrefix = {arXiv},
	primaryClass = {quant-ph}
}

@article{Suzuki2026more,
	author = {Suzuki, Ryotaro and Katsura, Hosho and Mitsuhashi, Yosuke and Soejima, Tomohiro and Eisert, Jens and Yoshioka, Nobuyuki},
	title = {{More global randomness from less-random local gates}},
	journal = {Physical Review A},
	volume = {114},
	number = {2},
	pages = {022424},
	year = {2026},
	doi = {10.1103/9tnv-2559},
	eprint = {2410.24127},
	archivePrefix = {arXiv},
	primaryClass = {quant-ph}
}

@misc{LiangZhu2026matching,
	author = {Liang, Yanying and Zhu, Haoran},
	title = {{Spectral gaps of ironed two-qubit gadgets matching the iSWAP gap}},
	howpublished = {arXiv:2607.28521},
	year = {2026},
	eprint = {2607.28521},
	archivePrefix = {arXiv},
	primaryClass = {quant-ph}
}

@misc{LiangZhu2026iSWAP,
	author = {Liang, Yanying and Zhu, Haoran},
	title = {{iSWAP maximises the second-moment spectral gap in random quantum circuits}},
	howpublished = {arXiv:2607.29551},
	year = {2026},
	eprint = {2607.29551},
	archivePrefix = {arXiv},
	primaryClass = {quant-ph}
}

@article{SekinoSusskind2008,
	author = {Sekino, Yasuhiro and Susskind, Leonard},
	title = {{Fast scramblers}},
	journal = {Journal of High Energy Physics},
	volume = {2008},
	number = {10},
	pages = {065},
	year = {2008},
	doi = {10.1088/1126-6708/2008/10/065},
	eprint = {0808.2096},
	archivePrefix = {arXiv},
	primaryClass = {hep-th}
}

@article{Khemani2018operator,
	author = {Khemani, Vedika and Vishwanath, Ashvin and Huse, David A.},
	title = {{Operator Spreading and the Emergence of Dissipative Hydrodynamics under Unitary Evolution with Conservation Laws}},
	journal = {Physical Review X},
	volume = {8},
	number = {3},
	pages = {031057},
	year = {2018},
	doi = {10.1103/PhysRevX.8.031057},
	eprint = {1710.09835},
	archivePrefix = {arXiv},
	primaryClass = {cond-mat.stat-mech}
}

@article{Chan2018solution,
	author = {Chan, Amos and De Luca, Andrea and Chalker, J. T.},
	title = {{Solution of a Minimal Model for Many-Body Quantum Chaos}},
	journal = {Physical Review X},
	volume = {8},
	number = {4},
	pages = {041019},
	year = {2018},
	doi = {10.1103/PhysRevX.8.041019},
	eprint = {1712.06836},
	archivePrefix = {arXiv},
	primaryClass = {cond-mat.stat-mech}
}

@article{Hayden2004randomizing,
	author = {Hayden, Patrick and Leung, Debbie and Shor, Peter W. and Winter, Andreas},
	title = {{Randomizing Quantum States: Constructions and Applications}},
	journal = {Communications in Mathematical Physics},
	volume = {250},
	number = {2},
	pages = {371--391},
	year = {2004},
	doi = {10.1007/s00220-004-1087-6},
	eprint = {quant-ph/0307104},
	archivePrefix = {arXiv}
}

@article{Dupuis2014one,
	author = {Dupuis, Fr{\'e}d{\'e}ric and Berta, Mario and Wullschleger, J{\"u}rg and Renner, Renato},
	title = {{One-Shot Decoupling}},
	journal = {Communications in Mathematical Physics},
	volume = {328},
	number = {1},
	pages = {251--284},
	year = {2014},
	doi = {10.1007/s00220-014-1990-4},
	eprint = {1012.6044},
	archivePrefix = {arXiv},
	primaryClass = {quant-ph}
}

@article{Emerson2005scalable,
	author = {Emerson, Joseph and Alicki, Robert and {\.Z}yczkowski, Karol},
	title = {{Scalable noise estimation with random unitary operators}},
	journal = {Journal of Optics B: Quantum and Semiclassical Optics},
	volume = {7},
	number = {10},
	pages = {S347--S352},
	year = {2005},
	doi = {10.1088/1464-4266/7/10/021},
	eprint = {quant-ph/0503243},
	archivePrefix = {arXiv}
}

@article{Gullans2021quantum,
	author = {Gullans, Michael J. and Krastanov, Stefan and Huse, David A. and Jiang, Liang and Flammia, Steven T.},
	title = {{Quantum Coding with Low-Depth Random Circuits}},
	journal = {Physical Review X},
	volume = {11},
	number = {3},
	pages = {031066},
	year = {2021},
	doi = {10.1103/PhysRevX.11.031066},
	eprint = {2010.09775},
	archivePrefix = {arXiv},
	primaryClass = {quant-ph}
}

@article{Arute2019quantum,
	author = {Arute, Frank and Arya, Kunal and Babbush, Ryan and Bacon, Dave and Bardin, Joseph C. and Barends, Rami and Biswas, Rupak and Boixo, Sergio and Brand{\~a}o, Fernando G. S. L. and Buell, David A. and others},
	title = {{Quantum supremacy using a programmable superconducting processor}},
	journal = {Nature},
	volume = {574},
	number = {7779},
	pages = {505--510},
	year = {2019},
	doi = {10.1038/s41586-019-1666-5}
}

@article{Bouland2019complexity,
	author = {Bouland, Adam and Fefferman, Bill and Nirkhe, Chinmay and Vazirani, Umesh},
	title = {{On the complexity and verification of quantum random circuit sampling}},
	journal = {Nature Physics},
	volume = {15},
	number = {2},
	pages = {159--163},
	year = {2019},
	doi = {10.1038/s41567-018-0318-2},
	eprint = {1803.04402},
	archivePrefix = {arXiv},
	primaryClass = {quant-ph}
}

@article{Gross2007evenly,
	author = {Gross, David and Audenaert, Koenraad and Eisert, Jens},
	title = {{Evenly distributed unitaries: On the structure of unitary designs}},
	journal = {Journal of Mathematical Physics},
	volume = {48},
	number = {5},
	pages = {052104},
	year = {2007},
	doi = {10.1063/1.2716992},
	eprint = {quant-ph/0611002},
	archivePrefix = {arXiv}
}

@article{Oliveira2007generic,
	author = {Oliveira, Roberto and Dahlsten, Oscar C. O. and Plenio, Martin B.},
	title = {{Generic Entanglement Can Be Generated Efficiently}},
	journal = {Physical Review Letters},
	volume = {98},
	number = {13},
	pages = {130502},
	year = {2007},
	doi = {10.1103/PhysRevLett.98.130502},
	eprint = {quant-ph/0605126},
	archivePrefix = {arXiv}
}

@misc{HunterJones2019unitary,
	author = {Hunter-Jones, Nicholas},
	title = {{Unitary designs from statistical mechanics in random quantum circuits}},
	howpublished = {arXiv:1905.12053},
	year = {2019},
	eprint = {1905.12053},
	archivePrefix = {arXiv},
	primaryClass = {quant-ph}
}

@article{Hosur2016chaos,
	author = {Hosur, Pavan and Qi, Xiao-Liang and Roberts, Daniel A. and Yoshida, Beni},
	title = {{Chaos in quantum channels}},
	journal = {Journal of High Energy Physics},
	volume = {2016},
	number = {02},
	pages = {004},
	year = {2016},
	doi = {10.1007/JHEP02(2016)004},
	eprint = {1511.04021},
	archivePrefix = {arXiv},
	primaryClass = {hep-th}
}

@article{Cotler2017chaos,
	author = {Cotler, Jordan and Hunter-Jones, Nicholas and Liu, Junyu and Yoshida, Beni},
	title = {{Chaos, complexity, and random matrices}},
	journal = {Journal of High Energy Physics},
	volume = {2017},
	number = {11},
	pages = {048},
	year = {2017},
	doi = {10.1007/JHEP11(2017)048},
	eprint = {1706.05400},
	archivePrefix = {arXiv},
	primaryClass = {hep-th}
}

@article{Emerson2003pseudo,
	author = {Emerson, Joseph and Weinstein, Yaakov S. and Saraceno, Marcos and Lloyd, Seth and Cory, David G.},
	title = {{Pseudo-Random Unitary Operators for Quantum Information Processing}},
	journal = {Science},
	volume = {302},
	number = {5653},
	pages = {2098--2100},
	year = {2003},
	doi = {10.1126/science.1090790},
	eprint = {quant-ph/0211035},
	archivePrefix = {arXiv}
}

@misc{MageedelaSalle2026,
	author = {Magee, Michael and de la Salle, Mikael},
	title = {{Strong asymptotic freeness of Haar unitaries in quasi-exponential dimensional representations}},
	howpublished = {arXiv:2409.03626},
	year = {2024},
	eprint = {2409.03626},
	archivePrefix = {arXiv},
	primaryClass = {math.OA}
}

@misc{CGVvH2026,
	author = {Chen, Chi-Fang and Garza-Vargas, Jorge and van Handel, Ramon},
	title = {{Strong convergence in high-dimensional representations and around the outlier barrier}},
	howpublished = {arXiv:2412.00593},
	year = {2024},
	eprint = {2412.00593},
	archivePrefix = {arXiv},
	primaryClass = {math.PR}
}

@article{You_2018,
	title = {Entanglement features of random Hamiltonian dynamics},
	author = {You, Yi-Zhuang and Gu, Yingfei},
	journal = {Physical Review B},
	volume = {98},
	number = {1},
	pages = {014309},
	year = {2018},
	doi = {10.1103/PhysRevB.98.014309},
	url = {https://doi.org/10.1103/PhysRevB.98.014309}
}

@article{Kuo2020,
	title = {Markovian entanglement dynamics under locally scrambled quantum evolution},
	author = {Kuo, Wei-Ting and Akhtar, A. A. and Arovas, Daniel P. and You, Yi-Zhuang},
	journal = {Physical Review B},
	volume = {101},
	number = {22},
	pages = {224202},
	year = {2020},
	doi = {10.1103/PhysRevB.101.224202},
	url = {https://doi.org/10.1103/PhysRevB.101.224202}
}

@article{Huang2019OTOC,
	title = {Finite-Size Scaling of Out-of-Time-Ordered Correlators at Late Times},
	author = {Huang, Yichen and Brand{\~a}o, Fernando G. S. L. and Zhang, Yong-Liang},
	journal = {Physical Review Letters},
	volume = {123},
	number = {1},
	pages = {010601},
	year = {2019},
	doi = {10.1103/PhysRevLett.123.010601},
	url = {https://doi.org/10.1103/PhysRevLett.123.010601}
}

@article{Huang20,
	title = {Dynamics of R{\'e}nyi entanglement entropy in diffusive qudit systems},
	author = {Huang, Yichen},
	journal = {IOP SciNotes},
	volume = {1},
	number = {3},
	pages = {035205},
	year = {2020},
	doi = {10.1088/2633-1357/abd1e2},
	url = {https://doi.org/10.1088/2633-1357/abd1e2}
}

@article{Huang22,
	title = {Entanglement Dynamics From Random Product States: Deviation From Maximal Entanglement},
	author = {Huang, Yichen},
	journal = {IEEE Transactions on Information Theory},
	volume = {68},
	number = {5},
	pages = {3200--3207},
	year = {2022},
	doi = {10.1109/TIT.2022.3140469},
	url = {https://doi.org/10.1109/TIT.2022.3140469}
}

@article{Liu2024Mpemba,
	title = {Symmetry Restoration and Quantum Mpemba Effect in Symmetric Random Circuits},
	author = {Liu, Shuo and Zhang, Hao-Kai and Yin, Shuai and Zhang, Shi-Xin},
	journal = {Physical Review Letters},
	volume = {133},
	number = {14},
	pages = {140405},
	year = {2024},
	doi = {10.1103/PhysRevLett.133.140405},
	url = {https://doi.org/10.1103/PhysRevLett.133.140405}
}

@article{chang2024deep,
	title = {Deep Thermalization under Charge-Conserving Quantum Dynamics},
	author = {Chang, Rui-An and Shrotriya, Harshank and Ho, Wen Wei and Ippoliti, Matteo},
	journal = {PRX Quantum},
	volume = {6},
	number = {2},
	pages = {020343},
	year = {2025},
	doi = {10.1103/PRXQuantum.6.020343},
	url = {https://doi.org/10.1103/PRXQuantum.6.020343}
}

@misc{Li2026unstructured,
	author = {Li, Zhi},
	title = {{Unstructured Random Circuits Form Unitary Designs Quickly}},
	howpublished = {arXiv:2612.28380},
	year = {2026},
	eprint = {2612.28380},
	archivePrefix = {arXiv},
	primaryClass = {quant-ph},
	doi = {10.48550/arXiv.2612.28380}
}

@misc{Liu2026nonClifford,
	author = {Liu, Guoding},
	title = {{Unitary Designs with Optimal Non-Clifford Resources and Depth}},
	howpublished = {arXiv:2612.37065},
	year = {2026},
	eprint = {2612.37065},
	archivePrefix = {arXiv},
	primaryClass = {quant-ph},
	doi = {10.48550/arXiv.2612.37065}
}

@misc{Yang2025qudit,
	author = {Yang, Shuai and Xu, Lihao and Tian, Guojing and Sun, Xiaoming},
	title = {{Quantum circuit synthesis with qudit phase gadget method}},
	howpublished = {arXiv:2504.12710},
	year = {2025},
	eprint = {2504.12710},
	archivePrefix = {arXiv},
	primaryClass = {quant-ph},
	doi = {10.48550/arXiv.2504.12710}
}

@article{RoyScott2009,
	author = {Roy, Aidan and Scott, A. J.},
	title = {{Unitary designs and codes}},
	journal = {Designs, Codes and Cryptography},
	volume = {53},
	number = {1},
	pages = {13--31},
	year = {2009},
	doi = {10.1007/s10623-009-9290-2},
	eprint = {0809.3813},
	archivePrefix = {arXiv}
}

\end{document}